\documentclass[aps,pra,reprint,amsmath,amssymb,superscriptaddress]{revtex4-2}
\usepackage{amsmath,amssymb,amsthm,bm}
\usepackage{booktabs}
\usepackage{graphicx}
\usepackage{hyperref}
\usepackage{xcolor}
\usepackage{microtype}

\usepackage{orcidlink}

\newtheorem{lemma}{Lemma}
\newtheorem{theorem}{Theorem}  
\theoremstyle{definition}
\newtheorem{definition}{Definition}  
\newtheorem{remark}{Remark}  
\newtheorem{corollary}{Corollary}

\newcommand{\Tr}{\operatorname{Tr}}
\newcommand{\id}{\mathbb I}
\newcommand{\Psucc}{\mathcal P}
\newcommand{\Rdec}{\mathcal R_{10}}
\newcommand{\ket}[1]{|#1\rangle}
\newcommand{\bra}[1]{\langle#1|}
\newcommand{\proj}[1]{|#1\rangle\!\langle#1|}

\begin{document}
\title{Spectral Packing and Algorithmic Alignment for Mixed Quantum Registers}

\author{Massimiliano F. Sacchi\,\orcidlink{0000-0002-8909-2196}}
	\email[Massimiliano F. Sacchi: ]{massimiliano.sacchi@cnr.it}
	\affiliation{CNR-Istituto di Fotonica e Nanotecnologie, Piazza Leonardo da Vinci 32, I-20133, Milano, Italy}
	\affiliation{Dipartimento di Fisica, Universit\`a degli Studi di
          Pavia, Via Agostino Bassi 6, I-27100, Pavia, Italy}

\author{Chiara Macchiavello\,\orcidlink{0000-0002-2955-8759}}
	\email[Chiara Macchiavello: ]{chiara.macchiavello@unipv.it}
	\affiliation{Dipartimento di Fisica, Universit\`a degli Studi di Pavia, Via Agostino Bassi 6, I-27100, Pavia, Italy}
	\affiliation{INFN Sezione di Pavia, Via Agostino Bassi 6, I-27100, Pavia, Italy}


\begin{abstract}
Realistic quantum registers are mixed, and unitary operations cannot
change their global spectrum. We establish which global unitary,
followed by discarding some qubits, best prepares an $N$-qubit
register in an arbitrary mixed state for a given quantum
algorithm. For every prior-averaged success criterion we derive the 
optimum and show that it always factorizes into two stages: an
algorithm-independent spectral packing, which depends only on the
spectrum of the initial state, and an algorithmic alignment, which
depends only on the structure of the success operator of the
algorithm. When qubits can be discarded, packing raises the order of
the failure probability in the input error: for identical qubits, the
exponent is fixed by the number of complete shells of the input
spectrum that fit into the leading eigenspace of the success operator. We
derive a criterion to certify when alignment is trivial, so
that purification is the right procedure, as for the case of the
phase-oracle versions of standard algorithms. Otherwise, alignment
provides gains that range from bounded corrections, for Boolean
oracles with a mixed ancilla, to gains that grow with the size of the
problem. We show that in Simon's algorithm an optimal alignment can be
chosen to use the ancilla register as an internal entropy sink for the
data register. Above a specific value of the input purity, a
computational-basis permutation optimizer returns an ideal Simon
sample for every hidden string except with a probability that vanishes
exponentially with the number of qubits. We prove that for
deterministic worst-case criteria the optimal procedure is not always
guaranteed by factorization: in a two-query discrimination task,
direct preprocessing strictly outperforms any purification procedure
followed by alignment.
\end{abstract}
\maketitle

\section{Introduction}
\label{sec:introduction}
Reliable initialization is itself a computational
resource. Circuit-model algorithms are normally specified for pure
fiducial inputs, but a realistic register is mixed, and unitary
control cannot change its global spectrum. The conventional response
is to purify the selected qubits, thus transferring entropy to other
degrees of freedom. Covariant purification protocols for mixed qubits
were derived in Ref.~\cite{cem99}. In a thermodynamic framework,
purification connects Landauer's information principle and reversible
computation~\cite{Landauer1961,Bennett1973} with passivity and work
extraction from quantum
states~\cite{PuszWoronowicz1978,Lenard1978,Allahverdyan2004}. It also
underlies reversible and heat-bath algorithmic cooling, developed
first for spin ensembles and subsequently as a general
quantum-information
primitive~\cite{SchulmanVazirani1999,Boykin2002,Fernandez2004,Baugh2005,SchulmanMorWeinstein2007,Elias2011,RaeisiMosca2015,RodriguezBriones2016,RodriguezBriones2017,Ryan2008,Atia2016}. Optimal
cooling protocols have also been studied in the heat-bath setting,
where reset and thermalization operations allow entropy to leave the
controlled register~\cite{AlhambraLostaglioPerry2019}.

Recent work has renewed the relevance of closed-system dynamic cooling
for contemporary low-temperature quantum processors. 
Single-target bounds, work costs, circuit constructions, noise
effects, and a small-scale experimental demonstration were analyzed in
Ref.~\cite{Oftelie2024}. The many-target problem was solved in
Ref.~\cite{Reda2026}: a passive rearrangement minimizes total target
energy, while a complex-Hadamard operation within fixed-Hamming-weight
sectors equalizes the local target temperatures without changing the
cooling curve. A complementary direction investigates whether
thermodynamic variables themselves can implement computational
queries, as in the recent thermal formulations of Deutsch--Jozsa and
restricted Bernstein--Vazirani problems~\cite{Xuereb2026}.

Cooling, however, is designed without reference to the computation
that follows and therefore it is not necessarily the best strategy to
maximize the success probability of a given algorithm.  A quantum
algorithm together with its success criterion defines a decision
problem, and the purified register can be viewed as an input to it. An
algorithm rewards directions in Hilbert space according to a success
effect, not according to target energy as in the case of the cooling
protocols mentioned above, and the optimal retained state can
therefore be purer, equally pure but differently oriented, or
deliberately more mixed than an optimally purified state. The
appropriate question to address is consequently
\begin{quote}
Given $N$ qubits initially in an arbitrary mixed state and an algorithm acting on
$M\leq N$ qubits, which global unitary, followed by discarding $N-M$
qubits, optimizes the chosen algorithmic figure of merit?
\end{quote}
We answer this question by introducing a procedure that we call
\emph{spectral packing and algorithmic alignment}. In this paper we
pull back the downstream circuit and its success measurement to a
single success operator on the algorithmic register, and optimize the
preprocessing against that operator. Our framework is completely
general: the input may be an arbitrary mixed state, and no reference
to a Hamiltonian, a temperature, or a notion of passivity is needed.

\begin{figure*}[t]
\centering
\includegraphics[width=0.94\textwidth]{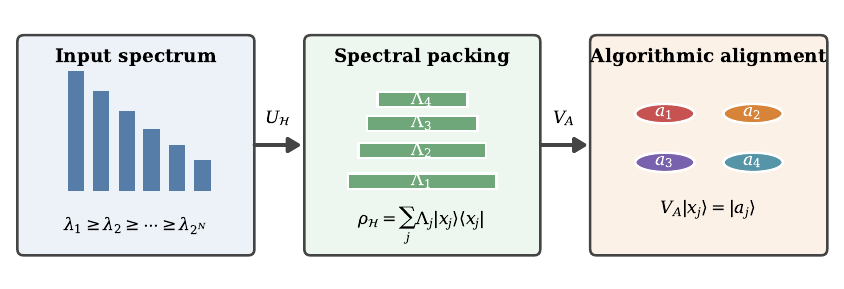}
\caption{Spectral structure of $N$-qubit processing for a linear
  prior average. A Hamming-optimal rearrangement $U_{\mathcal H}$
  groups the ordered input eigenvalues into blocks of dimension
  $d_E=2^{N-M}$, producing retained populations $\Lambda_j$. A
  target-only unitary $V_A$ on $M$ qubits then aligns these
  populations with the ordered eigenspaces of the average success
  operator.}
\label{fig:factorization-schematic}
\end{figure*}

For a linear prior average, this problem has a complete spectral
solution, summarized schematically in
Fig.~\ref{fig:factorization-schematic}.  We show that the optimal
procedure can always be attained in two stages. An
algorithm-independent spectral packing first groups the ordered input
eigenvalues into blocks and places the largest ones on the retained
strings of lowest Hamming weight. An algorithmic alignment,
represented by a unitary on the retained qubits alone, then assigns
these block populations to the ordered eigenspaces of the success
operator. To our knowledge, this is the first general factorization of
input-state preprocessing into these two stages. For thermal qubits
with a common energy gap the packing stage coincides with optimal
many-target dynamic cooling~\cite{Reda2026}, and the factorization
identifies what must be supplemented to cooling to make it
task optimal, namely an additional unitary transformation acting only
on the target qubits.  The resulting optimal circuit depends on the
input only through its eigenbasis and eigenvalue ordering, so that for
identical input qubits one fixed unitary is optimal for any value of
the input purity. The packing stage carries the benefit of
purification measured on the algorithm itself: when qubits can be
discarded, the failure probability is suppressed to higher order in
the input error, with an exponent fixed by the number of complete
shells of the input spectrum that fit into the leading success
eigenspace. We show that in the Deutsch and Grover examples, the
failure decreases from first order in the input error for the bare
input to second order for independent purifiers and to third order for
global spectral packing.

The factorization raises an immediate question: when does the
alignment stage actually matter? We answer this by providing an exact
criterion.  We prove that alignment is trivial when the success
operator is diagonal in the computational basis with values that do
not increase with the Hamming weight, and, for nondegenerate packed
populations, only then; when this condition is satisfied, purification
alone is the right procedure. This is the case, for example, for the
phase-oracle versions of the
Bernstein--Vazirani~\cite{BernsteinVazirani1997},
Deutsch--Jozsa~\cite{DeutschJozsa1992}, and Grover~\cite{Grover1997}
algorithms. Whenever the above criterion fails, alignment provides a
gain.  We illustrate this with several examples.  With a Boolean
oracle and a mixed oracle ancilla, we show that alignment supplies a
gain at leading order in the input error. In Simon's
algorithm~\cite{Simon1997} the gain grows with the size of the
problem, and alignment alone, without discarding any qubit, raises the
order of the failure probability. An optimal alignment can use the ancilla register as an
internal entropy sink for the data register, so that each run returns
an ideal sample except with a probability that vanishes exponentially
with the number of qubits below an entropy threshold. 

Establishing when the optimal procedure can be factorized is equally
important.  As an example we consider deterministic worst-case
objectives, since they are not represented by one fixed average
observable. Least-favorable-prior and minimax methods have a long role
in quantum statistical decision theory, quantum-state discrimination,
and quantum-channel
discrimination~\cite{Helstrom1976,Chefles2000,DArianoSacchiKahn2005,DArianoSacchiPauli2005,Tanaka2014,Quadeer2019,QuantumDecision2025}. We
show that a maximally mixed retained state can outperform every pure
state preparation when several incompatible success tests must be
served uniformly, and we embed this context in a two-query
discrimination task among four black-box transformations, where direct
preprocessing strictly outperforms purification followed by
alignment. Genuinely nonlinear instance-wise utilities likewise depend
on the full vector of instance successes; risk-sensitive quantum
decision criteria provide a recent related
perspective~\cite{ZhuSimeone2026}.

Task-dependent preprocessing has also been studied in other
settings. In quantum metrology, optimized controls have been applied
after parameter encoding but before a noisy measurement, using
estimation precision as the operational
objective~\cite{ZhouMichalakisGefen2023}. Our setting differs in
timing and figure of merit: preprocessing acts on imperfect inputs
before a fixed oracle algorithm and is optimized against its
pulled-back success operator. Initial-state resources have also been
analyzed in terms of multipartite entanglement for several quantum
algorithms~\cite{ent-algo} and in the probabilistic
Bernstein--Vazirani algorithm, where coherence, entanglement, and
mixed-state purity constrain the attainable success
probability~\cite{NaseriEtAl2022}. For Grover search, the dynamics and
optimal success from arbitrary pure initial amplitude distributions
have been characterized explicitly~\cite{BihamEtAl1999}, while
probabilistic search with nonuniform a priori information provides an
example in which the initial state and diffusion-reflection axis are
optimized jointly~\cite{HuangPang2023}. A complementary task-level
perspective formulates oracle problems as communication protocols and
optimizes the mutual information between the hidden oracle property
and the algorithmic output under a fixed query
budget~\cite{TeeniEtAl2026}. Finally, recent implementations of
Simon's algorithm on noisy cloud hardware have emphasized gate errors,
device connectivity, and transpilation~\cite{RobertsonSimonNISQ2024};
here we address instead the initialization of mixed registers before
the oracle operation.

The paper is organized as follows. First, we formulate downstream
algorithmic success as the objective for unitary-and-discarding
preprocessing of a fixed input spectrum and derive the optimum
for every linear prior average (Sec.~\ref{sec:formulation}). Second,
we prove the packing--alignment factorization, the independence of the
optimal circuit from the eigenvalues themselves, and an exact
criterion for trivial alignment (Sec.~\ref{sec:factorization}). We
then derive two scaling laws for identical input qubits: a
shell-capacity theorem, which fixes the order of the failure
probability for high input purity, and an entropy-threshold theorem,
which fixes its behavior as the register grows at fixed input purity
(Sec.~\ref{sec:shells}). Third, we classify the alignment gain in
standard algorithms, ranging from phase oracles, where it vanishes, to
Simon's algorithm, where it grows with the size of the problem, and
quantify the  loss caused by restricting the packing
representative to equal one-qubit marginals
(Sec.~\ref{sec:representative-restrictions}). Finally, we locate a
sharp boundary of the factorization property for deterministic minimax
and nonlinear objectives (Sec.~\ref{sec:minimax}) and embed the
tetrahedral separation in a two-query discrimination task with an
analytic gap relative to every Hamming-optimal preparation
(Sec.~\ref{sec:two-query-realization}). Section~\ref{sec:hierarchy}
discusses the results presented and their limitations, and
Appendices~\ref{app:deutsch}--\ref{app:two-query-oracle} contain the
complete derivations for the Deutsch, Deutsch--Jozsa,
Bernstein--Vazirani, Simon, and Grover examples and for the two-query
task.

\section{Formulation and spectral optimum}
\label{sec:formulation}
This section formulates the preprocessing problem and solves it for
a linear prior average. The solution fixes the optimal value;
Sec.~\ref{sec:factorization} then shows how the optimum is realized
constructively.
\subsection{Input resource, retained register, and algorithmic success operators}
Let $\rho_N$ be the initial state of $N$ qubits, which we call the
input resource. No assumption is made on its form. The special case
of identical input qubits, which underlies all explicit examples, is
introduced in Sec.~\ref{sec:identical-inputs}. An arbitrary global
unitary $U$ acts on $\rho_N$. We retain an
$M$-qubit subsystem $S$ and discard a set $E$ of $N-M$ qubits:
\begin{equation}
 \rho_S(U)
 =
 \Tr_E\!
 \left[U\rho_N  U^\dagger\right].
 \label{eq:retained-state}
\end{equation}
The discarded dimension is
\begin{equation}
 d_E=2^{N-M}.
 \label{eq:environment-dimension}
\end{equation}
Let us assume that the remaining $M$ qubits are processed by a quantum
algorithm and let $f\in\chi$ label an unknown instance of the
algorithm, where $\chi$ is the finite instance set. The complete ideal
algorithmic circuit on $S$ is $W_f$, and successful outputs are
selected by a positive operator $0\leq\Pi_f\leq\id_S$. Usually $\Pi_f$
is a projector. If only a subsystem $R\subseteq S$ is measured and the
complementary algorithmic subsystem $S\setminus R$ is ignored, then
throughout this paper the full success effect is described by 
\begin{equation}
 \Pi_f=\Pi_{f,R}\otimes\id_{S\setminus R}.
 \label{eq:unmeasured-identity-factor}
\end{equation}
The identity factor must be included before pulling the measurement
backward through the circuit. It is conceptually distinct from the
identity on the set $E$: unmeasured qubits in
$S\setminus R$ participate in the algorithm and are ignored only at
readout, whereas $E$ is discarded before the algorithm begins. Pulling
the full success effect backward through the ideal circuit gives
\begin{equation}
 A_f=W_f^\dagger\Pi_fW_f.
 \label{eq:pulled-back-operator}
\end{equation}
For preprocessing $U$, the success probability is
\begin{align}
 \Psucc_f(U)
 &=\Tr_S[A_f\rho_S(U)]
 \nonumber\\
 &=\Tr_{SE}\!
 \left[
 (A_f\otimes\id_E)
 U\rho_N U^\dagger
 \right].
 \label{eq:instance-success}
\end{align}

For a prior $\pi(f)$, we define
\begin{equation}
 \overline A=\sum_f\pi(f)A_f.
 \label{eq:average-success-operator}
\end{equation}
The average-success probability is 
\begin{equation}
 \overline\Psucc_{N\to M}^{\star}
 =
 \max_U
 \Tr\!
 \left[
 (\overline A\otimes\id_E)
 U\rho_NU^\dagger
 \right].
 \label{eq:general-task-problem}
\end{equation}
The unitary must be chosen independently of the unknown instance $f$:
allowing $U$ to depend on $f$ would permit the preprocessing itself to
encode information about the answer.

A corresponding worst-case objective is
\begin{equation}
  \Psucc_{\rm wc,\, N\to M}^
    {\star}
   =
 \max_U\min_f\Psucc_f(U),
 \label{eq:worst-case-problem}
\end{equation}
where the smallest of the probabilities of successful output is
maximized.  The average problem is exactly solvable. The minimax
problem is generally more difficult. Throughout, an overbar denotes
averaging over an explicitly stated prior, the superscript $\star$
denotes optimization over the stated strategy class, and the subscript
``$\mathrm{wc}$'' denotes deterministic worst-case performance.

In the following, superscripts identify the preparation strategy
rather than the optimization criterion: ``$\mathrm{bare}$'' denotes
the unprocessed input; ``$\mathrm{par}$'' denotes independent
single-target purifiers (``$\mathrm{par+align}$'' when followed by the
best target-only alignment); $\mathcal H$ denotes a specified
Hamming-optimal representative; ``$\mathrm{dir}$'' denotes
unrestricted direct optimization, so that $\overline\Psucc^{\rm
  dir}=\overline\Psucc^{\star}$ for a linear average;
``$\mathrm{best}\ \mathcal H\mathrm{+align}$'' denotes the best member
of the complete Hamming-optimal manifold of
Definition~\ref{def:passive-manifold} followed by the best target-only
alignment; ``$\mathrm{sym}$'' denotes the Hamming-symmetric
representative, obtained from a Hamming-optimal one by a Fourier
transformation within each Hamming-weight sector, so that all retained
qubits have the same one-qubit marginal, fed to the algorithm without
any alignment, and ``$\mathrm{sym+align}$'' the same representative
followed by the best target-only alignment. In the Deutsch example of
Appendix~\ref{app:deutsch}, where the Fourier transformation is
constructed explicitly, the symmetric representative is denoted by
$F$, whereas $\mathrm{+CNOT}$ denotes the specific alignment used there,
and in the Grover example the superscript $12\to4$ denotes the
Hamming-symmetric representative used without alignment.

\subsection{Spectral optimum}
\label{sec:average-theorem}

Let the eigenvalues of $\overline A$ be ordered as
\begin{equation}
 a_1\geq a_2\geq\cdots\geq a_{2^M},
 \label{eq:algorithmic-eigenvalues}
\end{equation}
and let the ordered eigenvalues of the $N$-qubit input resource
$\rho_N$ be
\begin{equation}
 \lambda_1\geq\lambda_2\geq\cdots\geq\lambda_{2^N}.
 \label{eq:thermal-eigenvalues}
\end{equation}
With this notation, the unrestricted average problem in
Eq.~\eqref{eq:general-task-problem} has a closed-form solution: its
optimal value is obtained by pairing the ordered algorithmic
eigenvalues $a_j$ with consecutive blocks of $d_E$ ordered input 
eigenvalues.
\begin{theorem}[Task-oriented spectral processing]
\label{thm:task-spectral}
For the unrestricted average objective in Eq.~\eqref{eq:general-task-problem},
\begin{equation}
 \overline\Psucc_{N\to M}^{\star}
 =
 \sum_{j=1}^{2^M}
 a_j
 \sum_{\ell=(j-1)d_E+1}^{jd_E}
 \lambda_\ell.
 \label{eq:task-spectral-optimum}
\end{equation}
An optimal global unitary assigns the $d_E$ largest input eigenvalues to the eigendirection of $\overline A$ with eigenvalue $a_1$, the next $d_E$ eigenvalues to the eigendirection with eigenvalue $a_2$, and so forth.
\end{theorem}

\begin{proof}
The operator $\overline A\otimes\id_E$ has eigenvalues
\begin{equation}
 \underbrace{a_1,\ldots,a_1}_{d_E},
 \underbrace{a_2,\ldots,a_2}_{d_E},
 \ldots,
 \underbrace{a_{2^M},\ldots,a_{2^M}}_{d_E}.
\end{equation}
The von Neumann trace inequality for Hermitian matrices implies that
the maximum over the unitary orbit of $\rho_N$ is obtained by matching
the two spectra in the same
order~\cite{Bhatia1997,HornJohnson2013,Grigorieff1991}. Grouping the
repeated algorithmic eigenvalues gives
Eq.~\eqref{eq:task-spectral-optimum}.
\end{proof}

Define the packed block populations
\begin{equation}
 \Lambda_j^{(N,M)}
 =
 \sum_{\ell=(j-1)d_E+1}^{jd_E}\lambda_\ell,
 \label{eq:compressed-blocks}
\end{equation}
for $j=1,\ldots,2^M$. Then
\begin{equation}
 \overline\Psucc_{N\to M}^{\star}
 =
 \sum_{j=1}^{2^M}a_j\Lambda_j^{(N,M)}.
 \label{eq:compressed-dot-product}
\end{equation}
The quantities $\Lambda_j^{(N,M)}$ are the eigenvalues of the optimally
ordered $M$-qubit state obtainable from the
global input spectrum by unitary processing and discarding $E$.  The term ``spectral packing'' refers to the formation of these block sums, and ``algorithmic alignment'' to their assignment to the ordered success eigenspaces. The block sums follow from the
unitary-orbit spectrum and the trace inequality; the algorithmic
content enters through the pulled-back operator $\overline A$ and the
interpretation of its ordered eigenspaces as computationally valuable
directions.

\begin{remark}[Nonuniqueness]
The optimizer is generally nonunique. Degeneracies of $\rho_N$,
degeneracies of $\overline A$, and arbitrary unitary changes of basis
within the discarded subsystem all generate families of optimal global
unitaries. These different representatives can have different work
costs, circuit complexities, correlations, and worst-case performance
even when their average success is the same. In particular, equality
of optimal linear-average values does not imply equality of retained
states, of the success probabilities of the individual instances, of
one-qubit marginals, of correlations, or of implementation costs.
\end{remark}

\section{Packing--alignment factorization}
\label{sec:factorization}
Theorem~\ref{thm:task-spectral} gives the optimal value and one
optimal assignment of eigenvalues to eigendirections. We now show that
the optimal unitary can always be built in two stages with distinct
roles: a packing stage that does not depend on the algorithm, and an
alignment stage that does not depend on the input spectrum.

\subsection{Hamming-optimal packing}
\label{sec:hamming-packing}
We use the Hamming weight of the retained computational strings as a
canonical ordering of the target basis. It is represented by the
operator
\begin{equation}
 K_M=\sum_{k=1}^{M}\proj{1}_k.
 \label{eq:target-excitation}
\end{equation}
A global unitary $U$ is called \emph{Hamming optimal} if it minimizes
the mean Hamming weight of the retained register,
$\Tr[(K_M\otimes\id_E)U\rho_NU^\dagger]$, over all global
unitaries. Since $\langle K_M\rangle$ is the sum of the excited-state
populations of the $M$ retained qubits, a Hamming-optimal unitary
maximizes their total polarization: it is the best purification of
the retained register toward $\ket{0}^{\otimes M}$.

Let $\{\ket{x_j}\}_{j=1}^{2^M}$ be the target computational basis
ordered by nondecreasing Hamming weight, with arbitrary ordering
inside degenerate Hamming-weight sectors. Each block of discarded-qubit states has
dimension $d_E=2^{N-M}$, as in
Eq.~\eqref{eq:environment-dimension}. Assign the ordered global
eigenvalues $\lambda_{(j-1)d_E+1},\ldots,\lambda_{jd_E}$ to the block
associated with $\ket{x_j}$. This rearrangement is Hamming optimal, as
shown below, because it places the largest populations on the strings
of lowest Hamming weight. It provides the reduced target state
\begin{equation}
 \rho_{\mathcal H}
 =
 \sum_{j=1}^{2^M}
 \Lambda_j^{(N,M)}\proj{x_j},
 \label{eq:passive-block-state}
\end{equation}
where the ordered block sums $\Lambda_j^{(N,M)}$ are defined in
Eq.~\eqref{eq:compressed-blocks}.

\begin{definition}[Hamming-optimal manifold]
\label{def:passive-manifold}
The Hamming-optimal manifold is the set of all processed global states
$U\rho_NU^\dagger$ produced by Hamming-optimal unitaries.  Individual
members may contain coherences and entanglement between the retained
and the discarded qubits within a fixed target Hamming-weight
sector. Every member is nevertheless block diagonal with respect to
the decomposition of the retained register into Hamming-weight
sectors, that is, it commutes with $K_M\otimes\id_E$, and its
restriction to the sectors of weight at most $w$ carries, for every
$w$, the maximal population compatible with the input spectrum. The
qualifier ``best'' in ``best $\mathcal H$+align'' refers to
optimization over this complete manifold.
\end{definition}

To justify the structural statement in
Definition~\ref{def:passive-manifold}, let $\Pi_w$ project onto target
Hamming weight $w$ and define the cumulative projectors
$Q_w=\sum_{v=0}^{w}\Pi_v$. Since
\begin{equation}
 K_M=M\id-\sum_{w=0}^{M-1}Q_w,
 \label{eq:hamming-cumulative-decomposition}
\end{equation}
minimizing $\langle K_M\rangle$ is equivalent to maximizing the sum
of the cumulative populations
$\Tr[(Q_w\otimes\id_E)U\rho_NU^\dagger]$. For each $w$, the Ky Fan maximum principle
(Lemma~\ref{lem:ky-fan} in Appendix~\ref{app:two-query-oracle}) bounds
this population by the sum of the largest input eigenvalues, as many
as the rank of $Q_w\otimes\id_E$:
\begin{equation}
 \Tr[(Q_w\otimes\id_E)U\rho_NU^\dagger]
 \leq\sum_{\ell=1}^{\operatorname{rank}(Q_w)\,d_E}\lambda_\ell .
 \label{eq:cumulative-ky-fan}
\end{equation}
Write the right-hand side of Eq.~\eqref{eq:cumulative-ky-fan} as
$B_w$. The consecutive Hamming assignment of
Eq.~\eqref{eq:passive-block-state} above saturates all these bounds
simultaneously, because it places the largest eigenvalues on the
strings of lowest Hamming weight. It therefore attains the lower bound
$M-\sum_{w=0}^{M-1}B_w$ for the mean Hamming weight. If another state
is Hamming optimal, then
\begin{equation}
 \sum_{w=0}^{M-1}
 \left\{B_w-
 \Tr[(Q_w\otimes\id_E)U\rho_NU^\dagger]\right\}=0.
 \label{eq:cumulative-deficits}
\end{equation}
Every term in this sum is nonnegative by
Eq.~\eqref{eq:cumulative-ky-fan}; hence every deficit vanishes and every
cumulative Ky Fan bound is saturated separately. The equality condition
makes each cumulative Hamming subspace invariant. Taking differences of
consecutive cumulative projectors then shows that the state is block
diagonal in the individual target Hamming-weight sectors. This proves
the characterization used in Definition~\ref{def:passive-manifold}.

The purification and alignment objectives use different
information. The mean Hamming weight of the retained register depends
only on the $M+1$ sector totals
$T_w=\sum_{j:\,|x_j|=w}\Lambda_j^{(N,M)}$, where $|x|$ denotes the
Hamming weight, that is, the number of ones, of the string
$x$. Algorithmic alignment, in contrast, acts on individual
eigendirections and therefore requires all $2^M$ block populations
$\Lambda_j^{(N,M)}$.

\subsection{Algorithmic alignment and the factorization theorem}
\label{sec:alignment-theorem}
The packing stage makes no reference to the algorithm. The algorithm
enters through a single unitary acting on the retained register alone.
Let $\{\ket{a_j}\}$ be an eigenbasis of the prior-averaged success
operator $\overline A$, ordered so that $a_1\geq\cdots\geq a_{2^M}$,
and choose a target-only unitary $V_A$ on the $M$ retained qubits
satisfying
\begin{equation}
 V_A\ket{x_j}=\ket{a_j}.
 \label{eq:alignment-unitary}
\end{equation}

\begin{theorem}[Packing--alignment factorization]
\label{thm:factorization}
Let $\rho_N$ be an arbitrary initial state with ordered eigenvalues
$\lambda_1\geq\lambda_2\geq\cdots$, let $M\leq N$, and assume
unrestricted unitary control on the $N$ qubits. Let $U_{\mathcal H}$ be
a Hamming-optimal unitary that fills the target strings in
order of nondecreasing Hamming weight with consecutive blocks of $d_E$
ordered eigenvalues, so that the retained state is
Eq.~\eqref{eq:passive-block-state}. Then, for every Hermitian
linear-average success operator $\overline A$ on the retained
register, the unrestricted task optimum is attained by
\begin{equation}
 U_\star=(V_A\otimes\id_E)U_{\mathcal H}.
 \label{eq:factorized-optimal-unitary}
\end{equation}
Consequently,
\begin{equation}
 \overline\Psucc_{N\to M}^{\rm dir}
 =
 \overline\Psucc_{N\to M}^{{\rm best}\ \mathcal H{\rm +align}}.
 \label{eq:factorization-equality}
\end{equation}
\end{theorem}

\begin{proof}
Equation~\eqref{eq:passive-block-state} has ordered eigenvalues $\Lambda_j^{(N,M)}$. After applying $V_A$,
\begin{equation}
 V_A\rho_{\mathcal H}V_A^\dagger
 =
 \sum_{j=1}^{2^M}\Lambda_j^{(N,M)}\proj{a_j}.
\end{equation}
Therefore,
\begin{equation}
 \Tr\!\left[
 \overline A V_A\rho_{\mathcal H}V_A^\dagger
 \right]
 =
 \sum_{j=1}^{2^M} a_j\Lambda_j^{(N,M)},
\end{equation}
which equals the unrestricted spectral optimum in Eq.~\eqref{eq:compressed-dot-product}.
\end{proof}

\begin{remark}[Role of the Hamming ordering and relation to cooling]
The intermediate state $\rho_{\mathcal H}$ is Hamming optimal. The aligned
final state does not need to remain Hamming optimal, because $V_A$ may mix
Hamming-weight sectors. Thus factorization is a constructive
decomposition of the optimal unitary, not the statement that the final
algorithmic input is the most purified state. The Hamming ordering
itself is a convention: the proof only uses that the packed blocks
are placed on an ordered orthonormal target basis, and any other fixed
basis would serve equally well after a redefinition of $V_A$. Its
merit is that the packing stage is independent of the algorithm
and has a direct operational meaning. It is defined without reference to any Hamiltonian. If the retained qubits have identical local Hamiltonians
proportional to $\proj{1}$, then $K_M$ is the target energy in units
of the gap, the Hamming-optimal states are the passive,
Hamming-weight-minimizing states, and the packing stage coincides with
optimal many-target dynamic cooling~\cite{Reda2026}.
\end{remark}

\begin{theorem}[Trivial alignment]
\label{thm:trivial-alignment}
(i) Suppose that $\overline A$ is diagonal in the computational basis,
$\overline A=\sum_xa(x)\proj{x}$, with $a(x)\geq a(x')$ whenever
$|x|<|x'|$. Order the target strings inside each Hamming-weight sector
by nonincreasing $a(x)$. Then the corresponding diagonal Hamming-optimal
representative $\rho_{\mathcal H}$ of
Eq.~\eqref{eq:passive-block-state} is task optimal without alignment,
$\Tr(\overline A\rho_{\mathcal H})=\overline\Psucc_{N\to M}^{\star}$.

(ii) Conversely, let $\rho_{\mathcal H}=\sum_j\Lambda_j\proj{x_j}$ be a
diagonal Hamming-optimal representative with
$\Lambda_1>\Lambda_2>\cdots>\Lambda_{2^M}$. If
$\Tr(\overline A\rho_{\mathcal H})=\overline\Psucc_{N\to M}^{\star}$,
then $\overline A$ is diagonal in the basis $\{\ket{x_j}\}$ with
nonincreasing eigenvalues along this ordering.
\end{theorem}

\begin{proof}
(i) With the stated ordering, $\{\ket{x_j}\}$ is an ordered eigenbasis
of $\overline A$, so that $V_A=\id$ in
Theorem~\ref{thm:factorization}. (ii) Let
$d_j=\bra{x_j}\overline A\ket{x_j}$ and let $a_j$ be the ordered
eigenvalues of $\overline A$. Summation by parts gives
\begin{equation}
 \Tr(\overline A\rho_{\mathcal H})
 =\sum_{k=1}^{2^M}(\Lambda_k-\Lambda_{k+1})\sum_{j=1}^{k}d_j,
\end{equation}
with $\Lambda_{2^M+1}=0$, and the same expression with $d_j$ replaced
by $a_j$ equals $\overline\Psucc_{N\to M}^{\star}$ by
Theorem~\ref{thm:task-spectral}. By the Ky Fan maximum principle
(Lemma~\ref{lem:ky-fan} in Appendix~\ref{app:two-query-oracle}),
$\sum_{j\leq k}d_j\leq\sum_{j\leq k}a_j$ for every $k$. Since all
coefficients $\Lambda_k-\Lambda_{k+1}$ with $k<2^M$ are positive,
equality forces $\sum_{j\leq k}d_j=\sum_{j\leq k}a_j$ for every $k$.
The equality case of the Ky Fan principle then makes each
$\operatorname{span}\{\ket{x_1},\ldots,\ket{x_k}\}$ an invariant
subspace of $\overline A$, so that every $\ket{x_k}$ is an eigenvector
with eigenvalue $d_k=a_k$.
\end{proof}

The converse in part (ii) requires a nondegenerate packed spectrum.
When packed populations are degenerate, optimality fixes the
corresponding invariant subspaces but not a unique eigenbasis within
them.
Theorem~\ref{thm:trivial-alignment} applies, for instance, to a
rank-one objective with $\ket{\psi}=\ket{0}^{\otimes M}$, to
purification itself (Sec.~\ref{sec:cooling-objective}), and to the
phase-oracle versions of standard algorithms
(Sec.~\ref{sec:class-trivial}). A nontrivial alignment therefore
requires a mismatch between the eigenstructure of $\overline A$ and
the Hamming ordering. The mismatch can be of two kinds. Either
$\overline A$ is diagonal in the computational basis but its
eigenvalues are not ordered by Hamming weight, or its eigenbasis is
not the computational
basis. The first kind is studied in
Sec.~\ref{sec:representative-restrictions}; the second arises for
worst-case criteria (Secs.~\ref{sec:tetrahedral-minimax} and
\ref{sec:two-query-realization}), where alignment is indispensable.

\begin{corollary}[No unrestricted linear-average task gap]
If the benchmark includes the complete Hamming-optimal manifold and
unrestricted target-only alignment, then the linear-average gap
vanishes identically:
\begin{equation}
 \Delta_{\mathcal H}
 \equiv
 \overline\Psucc_{N\to M}^{\rm dir}
 -\overline\Psucc_{N\to M}^{{\rm best}\ \mathcal H{\rm +align}}
 =0.
 \label{eq:task-gap-definition}
\end{equation}
We denote by $\Delta_{\mathcal H}$ the gap relative to the complete
Hamming-optimal manifold, and write
\begin{equation}
 \Delta_{\rm sym}
 \equiv
 \overline\Psucc^{\rm dir}
 -\overline\Psucc^{\rm sym+align}
 \geq0
 \label{eq:equalT-gap-definition}
\end{equation}
for the gap relative to the Hamming-symmetric representative, in which
all target strings of equal Hamming weight carry equal populations, so
that all retained qubits have the same one-qubit marginal. This
representative is the natural output of a task-agnostic purifier that
treats all retained qubits alike, and we use it only as a benchmark. A
superscript names the algorithm when needed. A positive gap can arise
only after imposing additional restrictions, such as a fixed canonical
packing representative, Hamming-weight-preserving alignment, bounded
circuit depth, or a nonlinear or minimax objective.
\end{corollary}

The two-bit Deutsch--Jozsa example in Appendix~\ref{app:deutsch-m3}
illustrates this distinction.  Direct task optimization beats the
Hamming-symmetric representative but not an asymmetric representative
chosen from the complete Hamming-optimal manifold.

\begin{corollary}[Dependence on the input only through spectral order]
\label{cor:order-only}
For a linear-average task, the optimal unitary in
Eq.~\eqref{eq:factorized-optimal-unitary} depends on $\rho_N$ only
through its eigenbasis and the ordering of its eigenvalues, and not on
the eigenvalues themselves. Consequently, if a family of input states
shares a common eigenbasis and a common eigenvalue ordering, a single
unitary is optimal for every member of the family and for every
convex mixture of its members.
\end{corollary}

\begin{proof}
Neither $U_{\mathcal H}$ nor $V_A$ uses the numerical eigenvalues.
Moreover, convex combinations preserve a common eigenbasis and common
ordering because
$\sum_kc_k\lambda_\ell^{(k)}\geq
\sum_kc_k\lambda_{\ell+1}^{(k)}$.
\end{proof}

\subsection{Identical input qubits}
\label{sec:identical-inputs}
All explicit examples in this work use $N$ identical input qubits,
each in the state
\begin{equation}
 \tau_P=(1-P)\proj{0}+P\proj{1},
 \qquad 0\leq P\leq\frac12,
\end{equation}
so that the input resource is
\begin{equation}
 \rho_N(P)=\tau_P^{\otimes N}.
 \label{eq:thermal-resource}
\end{equation}
The excited-state population $P$ is the only parameter, and $P=0$ is
the ideal pure input. For thermal qubits with energy gap $\omega$ at
inverse temperature $\beta$ one has $P=(1+e^{\beta\omega})^{-1}$, so
that small $P$ corresponds to low temperature; no thermal
interpretation is needed in what follows.

The ordered eigenvalues of $\rho_N(P)$ are obtained from the shell values
\begin{equation}
 q_w(P)=(1-P)^{N-w}P^w,
 \qquad \text{multiplicity }\binom{N}{w},
 \label{eq:shell-list-early}
\end{equation}
arranged by increasing Hamming weight $w$ for $P<1/2$.  If
\begin{equation}
 D_t(N)=\sum_{w=0}^{t}\binom Nw,
 \label{eq:cumulative-shell-dimension}
\end{equation}
then $\lambda_\ell=q_t$ whenever $D_{t-1}(N)<\ell\leq D_t(N)$, with
$D_{-1}(N)=0$. Each packed block population
$\Lambda_j^{(N,M)}$ is then obtained by intersecting the index
interval $[(j-1)d_E+1,jd_E]$ with these cumulative shell
intervals. Equivalently,
\begin{align}
 \Lambda_j^{(N,M)}
 &=\sum_{w=0}^{N} n_{j,w}\,q_w(P),
 \nonumber\\
 n_{j,w}
 &=\left|\bigl((j-1)d_E,jd_E\bigr]\cap
          \bigl(D_{w-1}(N),D_w (N)\bigr]\right|,
 \label{eq:compressed-block-shell-form}
\end{align}
where $|\cdot|$ denotes the number of integer indices in the
intersection.  Formula~\eqref{eq:compressed-block-shell-form} is a
compact closed expression; in the case studies of the paper it reduces
to the explicit shell sums displayed there.

For identical input qubits, Corollary~\ref{cor:order-only} has a
direct operational meaning. The state $\tau_P^{\otimes N}$ is diagonal
in the computational basis for every $P$, and its shell values
$q_w(P)$ decrease strictly with $w$ for $0<P<1/2$, with degeneracies
only inside a shell, which are independent of $P$. Hence a single
preprocessing unitary $U_\star$ is optimal simultaneously for all
$0\leq P<1/2$: no knowledge of $P$ is required, and the same unitary
remains optimal for any distribution of populations,
$\int\tau_P^{\otimes N}\,d\mu(P)$ with $\mu$ supported in $[0,1/2)$,
  for instance when $P$ fluctuates or drifts between repetitions of
  the circuit. Only the attained success probabilities depend on $P$;
  the optimal circuit does not. All explicit preprocessing
  constructions in this work share this property.

Corollary~\ref{cor:order-only} is limited in three respects. First, for qubits with
different excitation probabilities $P_i$ the input remains diagonal
in the computational basis, but the ordering of the eigenvalues
$\prod_iP_i^{x_i}(1-P_i)^{1-x_i}$ depends on the $P_i$: for example,
one excitation of a more mixed qubit can be more or less probable
than two excitations of less mixed ones. The optimal unitary is then piecewise
constant in parameter space and changes only where two eigenvalues
cross, so only coarse knowledge of the biases is needed. Moreover, an
ordering that is slightly wrong exchanges only nearly equal
eigenvalues: exchanging $\lambda_\ell$ and $\lambda_{\ell'}$ between
algorithmic eigenvalues $a$ and $a'$ changes the success by
$|(a-a')(\lambda_\ell-\lambda_{\ell'})|$, which is small near a
crossing. Second, for inputs whose eigenbasis depends on the
parameters, such as correlated or coherent states, the unitary must
track the eigenbasis. Third, deterministic minimax and nonlinear
optima can depend on the eigenvalues themselves, for instance through
a least-favorable prior that varies with $P$, so the corollary is
specific to linear averages. In the minimax examples of
Secs.~\ref{sec:minimax} and \ref{sec:two-query-realization} the
optimal constructions are nevertheless also independent of $P$.

\subsection{Alignment without packing at $N=M$}
\label{sec:limits}
The remaining subsections isolate the two stages in three limiting
cases. The first shows that alignment is useful on its own. When no
qubit is discarded, $ d_E=1$, and
Theorem~\ref{thm:task-spectral} reduces to
\begin{equation}
 \overline\Psucc_{N\to N}^{\star}
 =
 \sum_{j=1}^{2^N}a_j\lambda_j.
 \label{eq:fixed-spectrum-limit}
\end{equation}
The preunitary cannot change entropy, purity, or eigenvalues. It only
aligns the fixed mixed-state spectrum with the algorithmic success
observable.

The one-bit Deutsch task gives the smallest explicit illustration of
this limit.  For an equal prior over the constant and balanced promise
classes, the pulled-back average success operator has spectrum
\begin{equation}
 1,\qquad \frac12,\qquad \frac12,\qquad 0,
 \label{eq:deutsch-fixed-spectrum-task}
\end{equation}
as derived in Appendix~\ref{app:deutsch}.  The two-qubit input $\tau_P\otimes\tau_P$
has ordered eigenvalues
\begin{equation}
 (1-P)^2,\qquad P(1-P),\qquad P(1-P),\qquad P^2.
\end{equation}
With no preprocessing, the average Deutsch success is
\begin{equation}
 \overline\Psucc_{\rm D}^{\rm bare}
 =1-\frac32P+P^2.
 \label{eq:deutsch-N2-bare}
\end{equation}
Since $N=M=2$, no entropy can be discarded. Moreover, the product
input is already Hamming optimal, so its mean Hamming weight cannot
be reduced by any unitary.
Nevertheless, spectral alignment assigns the two degenerate
single-excitation populations to the two eigenvalue-$1/2$ directions
of the task operator and the smallest population $P^2$ to its null
direction.  Equation~\eqref{eq:fixed-spectrum-limit} therefore gives
\begin{equation}
  \overline\Psucc_{\rm D}^{\star}
 =(1-P)^2+P(1-P)=1-P.
 \label{eq:deutsch-N2-opt}
\end{equation}
A CNOT from the data qubit to the oracle ancilla realizes this
reassignment by exchanging the populations of $\ket{10}$ and
$\ket{11}$.  The resulting gain,
\begin{equation}
 \overline\Psucc_{\rm D}^{\star}
 -\overline\Psucc_{\rm D}^{\rm bare}
 =\frac12P(1-2P),
 \label{eq:deutsch-N2-gain}
\end{equation}
is entirely due to eigenbasis alignment.  Indeed, the CNOT raises the
ancilla excitation probability from $P$ to $2P(1-P)$ for
$0<P<1/2$.  This example therefore shows already at $N=M$ that
task-optimal spectral processing may improve computational success by
making part of the retained register more mixed rather than purer.
A much stronger instance of alignment without packing is provided by
Simon's algorithm in Sec.~\ref{sec:simon-main}, where for $N=M$
alignment raises the exponent of the failure probability as a
function of $P$ and makes it
vanish exponentially with the size of the problem.

\subsection{Purification and dynamic cooling as figures of merit}
\label{sec:cooling-objective}
The second limiting case recovers ordinary purification as the task
whose success operator is diagonal in the Hamming ordering, so that
no alignment is needed (Theorem~\ref{thm:trivial-alignment}).

Purification of the retained register toward $\ket{0}^{\otimes M}$,
and in particular ordinary dynamic cooling of qubits with a common
energy gap, minimizes the mean Hamming weight
\begin{equation}
 \Tr[(K_M\otimes\id_E)U\rho_NU^\dagger].
\end{equation}
Equivalently, it maximizes an affine decreasing function of $K_M$, for example
\begin{equation}
 \overline A_{\rm cool}=\id_S-\frac{1}{M}K_M.
 \label{eq:cooling-success-observable}
\end{equation}
Thus cooling is one member of the task-oriented family. Recent dynamic-cooling work has determined one-target
cooling curves and studied work, circuits, hardware noise, and an
experimental implementation~\cite{Oftelie2024}. Moreover, the
corresponding many-target cooling problem has been solved in
Ref.~\cite{Reda2026}, where a passive spectral rearrangement
minimizes the total target energy and a subsequent within-sector
equalization can impose identical one-qubit marginals. The present
formulation retains the same spectral-packing stage but replaces
the Hamming-weight ordering of the final target directions by an
algorithm-specific ordering.

\subsection{Rank-one ideal-input preparation}
The third limiting case is a single rank-one projector as a success operator, for which
only the first packed block matters.

Suppose the sole figure of merit is fidelity with one desired $M$-qubit pure state $\ket{\psi}$:
\begin{equation}
 \overline A=\proj{\psi}.
\end{equation}
Then the largest eigenvalue of $\overline A\otimes\id_E$ has
multiplicity $d_E$, and the optimal fidelity is 
\begin{equation}
 F_{N\to M}^{\star}
 =
 \sum_{j=1}^{d_E}\lambda_j.
 \label{eq:rank-one-fidelity}
\end{equation}
The orientation of $\ket{\psi}$ is irrelevant. One may first pack the
largest $d_E$ populations into $\ket{0}^{\otimes M}$ and then rotate
$\ket{0}^{\otimes M}$ to $\ket{\psi}$. Hence direct task optimization
does not improve upon optimal packing followed by a target rotation
for a single rank-one objective.

\section{Shell-capacity reliability and entropy threshold for identical input qubits}
\label{sec:shells}
The factorization expresses the optimal value through the packed
block populations $\Lambda_j$. For identical input qubits these are
sums over shells, and their behavior at small $P$ follows from a
counting argument: what matters is how many complete shells fit into
the blocks assigned to the leading success eigenspace. At fixed $P$ and growing size, the relevant comparison is instead
between the entropy of the input and the dimension of that
eigenspace.

\subsection{Shell-capacity theorem}
\label{sec:shell-theorem}
The eigenvalues of $\rho_N(P)$ are given in Eq.~\eqref{eq:shell-list-early},
for $w=0,\ldots,N$. For $P<1/2$,
\begin{equation}
 q_0>q_1>\cdots>q_N.
\end{equation}
Recalling the definition in Eq.~\eqref{eq:cumulative-shell-dimension},
one can prove the following. 
\begin{theorem}[Rank-$r$ success objective]
\label{thm:rank-r}
If $\overline A$ is a rank-$r$ projector, then
\begin{equation}
 \overline\Psucc_{N\to M}^{\star}
 =
 \sum_{j=1}^{r2^{N-M}}\lambda_j.
 \label{eq:rank-r-optimum}
\end{equation}
If
\begin{equation}
 D_t(N)\leq r2^{N-M}<D_{t+1}(N),
 \label{eq:shell-capacity-condition}
\end{equation}
then the optimized failure satisfies
\begin{equation}
 1-\overline\Psucc_{N\to M}^{\star}
 =
 C P^{t+1}+O(P^{t+2}),
 \label{eq:shell-failure-scaling}
\end{equation}
where
\begin{equation}
 C
 =
 D_{t+1}(N)-r2^{N-M}.
 \label{eq:partial-shell-coefficient}
\end{equation}
When the capacity ends exactly after shell $t$, $r2^{N-M}=D_t(N)$,
the entire next shell is omitted and
Eq.~\eqref{eq:partial-shell-coefficient} gives
$C=\binom{N}{t+1}$.
\end{theorem}

\begin{proof}
The global success projector has rank $r2^{N-M}$. The spectral optimum places the corresponding number of largest input eigenvalues inside it. Condition~\eqref{eq:shell-capacity-condition} includes every shell through weight $t$ and at most part of shell $t+1$. Each omitted weight-$(t+1)$ eigenvalue is
\begin{equation}
 P^{t+1}(1-P)^{N-t-1}
 =P^{t+1}+O(P^{t+2}).
\end{equation}
The number omitted is Eq.~\eqref{eq:partial-shell-coefficient}.
\end{proof}

The exponent statement extends to success operators that are not
projectors. Let $a_{\max}$ be the largest eigenvalue of $\overline A$,
with multiplicity $g$. By Theorem~\ref{thm:task-spectral}, the optimum
$\overline\Psucc_{N\to M}^{\star}$ assigns the $g2^{N-M}$ largest input
eigenvalues to $a_{\max}$ and every other eigenvalue $\lambda_\ell$ to
some smaller algorithmic eigenvalue $a_{j(\ell)}$. Since
$\sum_\ell\lambda_\ell=1$, the loss relative to the ideal value
$a_{\max}$ is
\begin{equation}
 a_{\max}-\overline\Psucc_{N\to M}^{\star}
 =\sum_{\ell>g2^{N-M}}\bigl(a_{\max}-a_{j(\ell)}\bigr)\lambda_\ell .
 \label{eq:general-loss}
\end{equation}
If $D_t(N)\leq g2^{N-M}<D_{t+1}(N)$, every omitted eigenvalue has
Hamming weight at least $t+1$ and is therefore $O(P^{t+1})$, while the
first omitted one belongs to shell $t+1$ and receives an algorithmic
eigenvalue strictly smaller than $a_{\max}$, unless $\overline A$ is a
multiple of the identity. Therefore
\begin{equation}
 a_{\max}-\overline\Psucc_{N\to M}^{\star}=O(P^{t+1}),
 \label{eq:rank-r-exponent-general}
\end{equation}
with a nonvanishing coefficient of $P^{t+1}$. 
The coefficient, however, is in general not $C$, because each omitted
eigenvalue is weighted by the gap between $a_{\max}$ and the
algorithmic eigenvalue that receives it.

Define the decimal reliability
\begin{equation}
 \Rdec=-\log_{10}(1-\Psucc).
 \label{eq:decimal-reliability}
\end{equation}
If the failure scales as $CP^\alpha$, then
\begin{equation}
 \Rdec
 =
 \alpha\log_{10}\frac1P
 -\log_{10}C
 +o(1).
 \label{eq:reliability-slope}
\end{equation}
Thus an additional accommodated shell increases the asymptotic reliability slope by one.
\begin{figure*}[t]
\centering
\includegraphics[width=\textwidth]{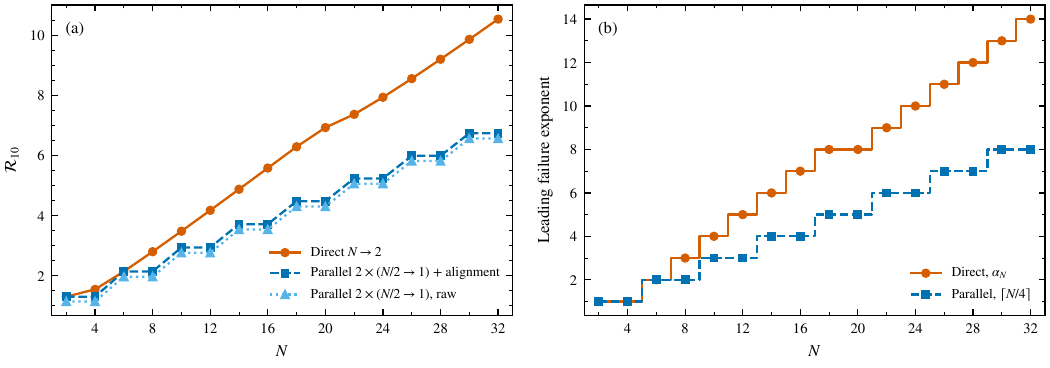}
\caption{General-$N$ Deutsch reliability for even resource size
  $N=2,4,\ldots,32$. (a) Decimal reliability at $P=0.05$ for direct optimal
  $N\to2$ preprocessing, two independent $N/2\to1$ purifiers
  followed by optimal target alignment, and the raw parallel product
  preparation. (b) Leading small-$P$ failure exponents. The
  direct exponent $\alpha_N$ follows shell filling, while both
  parallel strategies have exponent $\lceil N/4\rceil$. Equality of
  the direct and aligned values occurs at $N=2$ and $N=6$; $N=8$ is
  the first exponent separation.}
\label{fig:deutsch-generalN-reliability}
\end{figure*}
\subsection{Operational hierarchy}
The shell criterion gives an immediate interpretation of the
algorithmic examples developed in the appendices. Bare
initialization generally leaves a first-order contribution,
independent single-target purifiers can raise the order to $P^2$,
and a sufficiently large global success subspace can accommodate two
complete excited shells and produce a $P^3$ correction. For the explicit $8\to2$ Deutsch comparison,
\begin{align}
 & 1-\overline\Psucc_{\rm D}^{\rm bare}
 =\frac32P+O(P^2), \\
 & 1-\overline\Psucc_{\rm D}^{\rm par}
 =\frac92P^2+O(P^3), \\
 &1-\overline\Psucc_{\rm D}^{\rm dir}
 =\frac{29}{2}P^3+O(P^4).
 \label{eq:main-deutsch-shell-hierarchy}
\end{align}
The cubic order follows from Theorem~\ref{thm:rank-r} and
Eq.~\eqref{eq:rank-r-exponent-general}: the largest eigenvalue
$a_{\max}=1$ of $\overline A_{\rm D}$ is nondegenerate, $g=1$, and
$D_2(8)=37\leq2^{6}=64<93=D_3(8)$. Thus the global advantage is a
shell-capacity effect rather than a new target-alignment
effect. Figure~\ref{fig:deutsch-generalN-reliability} shows how this
effect grows with the resource: the failure exponent of direct $N\to2$
preprocessing increases with every accommodated shell, whereas two
parallel $N/2\to1$ purifiers gain only one order for every four
additional qubits. Appendix~\ref{app:deutsch} gives the complete
comparison.  It also shows that imposing equal one-qubit marginals
before task-specific alignment can lower the raw Deutsch average,
even though the Hamming-symmetric representative is useful for
constructing a minimax equalizer.

Shell capacity also separates input-induced from intrinsic
algorithmic errors. Standard two-iteration Grover search on 3
data qubits (8 items) plus 1 oracle ancilla ($M=4$) has
\begin{equation}
 1-\Psucc_{\rm G}=\epsilon_{\rm G}+O(P^k),
 \qquad
 \epsilon_{\rm G}=\frac7{128},
 \label{eq:main-grover-intrinsic-shell}
\end{equation}
where $\epsilon_{\rm G}$ is the intrinsic error of two ideal Grover
iterations and $k=1,2,3$ for bare, parallel, and global/direct
preprocessing, respectively. Packing changes the input-induced correction
but cannot remove the finite-iteration floor. Exact phase
matching~\cite{Long2001}, implemented with a fractional Boolean query,
removes the first term and exposes the shell exponents themselves.
Both protocols are treated in Appendix~\ref{app:grover-12-4}.

\subsection{Entropy threshold}
\label{sec:entropy-threshold}
For a fixed shell, Theorem~\ref{thm:rank-r} describes the limit
$P\to0$ at fixed $N$. The complementary question is how the failure
behaves when $N$ grows at fixed $P$. It is answered by comparing
the entropy of the input with the dimension of the leading success
eigenspace. Let
\begin{equation}
 h(p)=-p\log_2p-(1-p)\log_2(1-p)
\end{equation}
be the binary entropy and
$D(a\Vert b)=a\ln\frac ab+(1-a)\ln\frac{1-a}{1-b}$ the binary relative
entropy.

\begin{theorem}[Entropy threshold]
\label{thm:entropy-threshold}
Let $\rho_N=\tau_P^{\otimes N}$ and $1\leq K\leq2^N$, and let
$p_K\in[0,1/2]$ be defined by $h(p_K)=(\log_2K)/N$. If $P<p_K$, then
\begin{equation}
 1-\sum_{\ell=1}^{K}\lambda_\ell
 \leq e^{-N\,D(p_K\Vert P)}.
 \label{eq:entropy-threshold-bound}
\end{equation}
Conversely, along any sequence $K_N$ with $N\to\infty$ and
$(\log_2 K_N )/N\to\kappa<h(P)$, one has $\sum_{\ell=1}^{K_N}\lambda_\ell\to0$.
\end{theorem}

\begin{proof}
Let $t^*=\lfloor Np_K\rfloor\leq N/2$. The standard estimate
$D_t(N)\leq2^{Nh(t/N)}$ for
$t\leq N/2$~\cite{MacWilliamsSloane1977,CoverThomas2006}, together with the
monotonicity of $h$ on $[0,1/2]$, gives
$D_{t^*}(N)\leq2^{Nh(p_K)}=K$, so that all strings of Hamming weight at
most $t^*$ are among the $K$ largest. The probability omitted from the $K$ largest eigenvalues, which is the
left-hand side of Eq.~\eqref{eq:entropy-threshold-bound}, is therefore
at most the probability that the Hamming weight $w$ of a string drawn
from $\rho_N$, which is binomially distributed, exceeds $t^*$. Since
$w$ is an integer, $w>t^*$ implies $w\geq t^*+1>Np_K$, and for $P<p_K$
the Chernoff bound~\cite{Chernoff1952,CoverThomas2006} gives
\begin{equation}
 1-\sum_{\ell=1}^{K}\lambda_\ell
 \leq\Pr[w>t^*]
 \leq\Pr[w\geq Np_K]
 \leq e^{-N\,D(p_K\Vert P)}.
\end{equation}
The converse is the strong converse of the noiseless coding
theorem~\cite{CoverThomas2006,NielsenChuang2010}: $K_N =2^{N\kappa+o(N)}$
strings carry a vanishing fraction of the probability when
$\kappa<h(P)$.
\end{proof}

The theorem bounds the loss of any linear task. Let $a_{\min}$ be the
smallest eigenvalue of $\overline A$. Every gap in
Eq.~\eqref{eq:general-loss} is at most $a_{\max}-a_{\min}$, and the sum
runs over the eigenvalues omitted from the $K=g2^{N-M}$ largest, so
that
\begin{equation}
 a_{\max}-\overline\Psucc_{N\to M}^{\star}
 \leq(a_{\max}-a_{\min})\Bigl(1-\sum_{\ell=1}^{g2^{N-M}}\lambda_\ell\Bigr).
 \label{eq:entropy-threshold-failure}
\end{equation}
For an algorithm that succeeds with certainty on an ideal input,
$a_{\max}=1$ and the left-hand side is the failure probability
$1-\overline\Psucc_{N\to M}^{\star}$. By
Theorem~\ref{thm:entropy-threshold} with $K=g2^{N-M}$, this loss
vanishes exponentially with the size whenever
$h(P)<(\log_2g+N-M)/N$. Two regimes are relevant. For a fixed
algorithmic register and growing resource, $M$ and $g$ fixed and
$N\to\infty$, the ratio tends to $1$, so that every $P<1/2$ is
eventually below threshold. For an algorithm whose leading eigenspace
grows with the size of the register, the ratio can remain below one even for
$N=M$, where no qubit is discarded; this is the case of Simon's
algorithm in Sec.~\ref{sec:simon-main}, with
$(\log_2g)/M=1/2$.

\section{Classes of alignment gain}
\label{sec:representative-restrictions}
The shell analysis concerns the unrestricted optimum. We now ask what
alignment contributes in standard algorithms, and what is lost when
the packing stage is confined to one canonical representative.
Theorem~\ref{thm:trivial-alignment} sorts the examples into three
classes: trivial alignment, when the success operator is Hamming
ordered (Sec.~\ref{sec:class-trivial}); a bounded gain, when a mixed
oracle ancilla gives the incorrect branch the value of a random guess
(Sec.~\ref{sec:class-bounded}), where we also quantify the cost of a
restricted representative; and a gain that grows with the size of the
problem, when an unmeasured register is irrelevant to success
(Sec.~\ref{sec:simon-main}).  For $n$-bit strings $u$ and $v$ we write
$u\oplus v$ for the bitwise sum modulo $2$ and $u\cdot
v=\sum_ku_kv_k\pmod 2$ for their parity product.

\subsection{Trivial alignment: phase oracles}
\label{sec:class-trivial}
When the oracle is a phase oracle, no oracle ancilla is needed and the
pulled-back success operators of the standard algorithms are Hamming
ordered. For Bernstein--Vazirani with $n$ data qubits, the circuit
$H^{\otimes n}O_s^{\rm ph}H^{\otimes n}$, with the phase oracle
$O_s^{\rm ph}\ket{x}=(-1)^{s\cdot x}\ket{x}$, maps the input $\ket{x}$
to $\ket{x\oplus s}$, so that every hidden string has the same effect
and (Appendix~\ref{sec:bv-phase})
\begin{equation}
 \overline A_{\rm BV}^{\rm phase}=\proj{0}^{\otimes n}.
 \label{eq:bv-phase}
\end{equation}
For two-bit Deutsch--Jozsa, all balanced functions are affine, and the
uniform prior over the eight promised functions and the class-balanced
prior give (Appendix~\ref{sec:dj-phase})
\begin{align}
 \overline A_{\rm DJ,\,fun}^{\rm phase}
 &=\frac12\left(\id+\proj{00}\right),
 \\
\overline A_{\rm DJ,\,class}^{\rm phase}
 &=\frac13\left(\id+2\proj{00}\right).
 \label{eq:dj-phase}
\end{align}
By Theorem~\ref{thm:trivial-alignment} Hamming-optimal packing alone
is task optimal: purification is the right figure of merit, and for $N=M$ the bare input is already optimal. For
Bernstein--Vazirani, Theorem~\ref{thm:rank-r} with $r=1$ then gives
the exact failure.

\subsection{Bounded gain: a mixed oracle ancilla}
\label{sec:class-bounded}
With a Boolean oracle and a mixed oracle ancilla, the ancillary input
$\ket{1}_A$ selects an incorrect branch in which the oracle acts
trivially. For $n$-bit Bernstein--Vazirani this branch returns the data
input unchanged, which is correct for exactly one hidden string, and
the uniform-prior average, derived in Appendix~\ref{sec:bv-boolean-n},
becomes
\begin{equation}
 \overline A_{\rm BV}
 =\proj{0}^{\otimes n}_D\otimes\proj{0}_A
 +2^{-n}\,\id_D\otimes\proj{1}_A,
 \label{eq:bv-n-average}
\end{equation}
with spectrum
\begin{equation}
 \operatorname{spec}(\overline A_{\rm BV})
 =\left\{1,\left(2^{-n}\right)^{\times2^n},0^{\times(2^n-1)}\right\}.
 \label{eq:main-bv-spectrum-n}
\end{equation}
This operator is diagonal but
not Hamming ordered: the single-excitation strings with an excited
data qubit have value zero, whereas the less probable strings of the
incorrect ancillary branch retain the value $2^{-n}$ of a random
guess. For $N=M=n+1$, the bare input gives
$\overline\Psucc_{\rm BV}^{\rm bare}=(1-P)^{n+1}+2^{-n}P$, whereas
Theorem~\ref{thm:task-spectral} gives
$\overline\Psucc_{\rm BV}^{\rm dir}=(1-P)^{n+1}+2^{-n}\sum_{\ell=2}^{2^n+1}\lambda_\ell$. The alignment gain
is therefore
\begin{equation}
 \Delta_{\rm align}^{{\rm BV},n}
 =2^{-n}\Bigl(\sum_{\ell=2}^{2^n+1}\lambda_\ell-P\Bigr)
 =\frac{n}{2^n}\,P+O(P^2),
 \label{eq:bv-n-gain}
\end{equation}
which reduces to the Deutsch gain $P(1-2P)/2$ of
Eq.~\eqref{eq:deutsch-N2-gain} for $n=1$. The gain is of
leading order in $P$, but it is bounded by the value of the random
guess and decreases with $n$.

\begin{figure}[t]
\centering
\includegraphics[width=\linewidth]{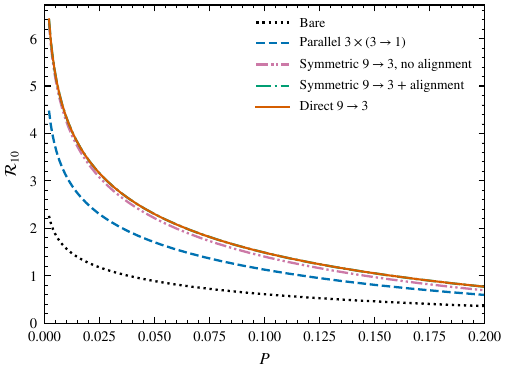}
\caption{Decimal reliability for two-bit Bernstein--Vazirani with a
  mixed oracle ancilla and a $9\to3$ resource. Bare input, three
  parallel $3\to1$ purifiers (see Appendix~\ref{app:bv-9-3}; quadratic
  failure), the Hamming-symmetric representative without alignment,
  the same representative plus alignment, and direct preprocessing,
  which coincides with the best Hamming-optimal representative plus
  alignment. The three global strategies give cubic failure; the
  aligned symmetric and direct curves are indistinguishable on this
  scale.
}
\label{fig:bv9-reliability}
\end{figure}

\paragraph{Packing and the representative restriction.}
With packing, the factorization theorem compares direct
preprocessing with the \emph{complete} Hamming-optimal manifold
followed by unrestricted alignment. A fixed canonical representative
can be strictly weaker: requiring equal one-qubit marginals imposes
degeneracies tied to target Hamming weight and can dilute a spectrally
valuable block over several equivalent target strings. The two-bit
case on a $9\to3$ resource makes both effects quantitative. For $n=2$ the operator of
Eq.~\eqref{eq:bv-n-average} has spectrum
\begin{equation}
\left\{1,\left(\frac14\right)^{\times4},0^{\times3}\right\}.
 \label{eq:main-bv-spectrum}
\end{equation}
The value-one direction is the all-zero data input in the correct
phase-kickback branch. The four value-$1/4$ directions are the inputs
whose oracle ancilla starts in the incorrect branch: there the data
register is returned unchanged and is correct for exactly one of the
four secret strings. The multiplicity pattern $1,4,3$ therefore does not match
the three-qubit target Hamming multiplicities $1,3,3,1$. With a
$9\to3$ input resource and block size $2^{9-3}=64$, let
$\Lambda_j$ denote the packed block populations. The unrestricted
spectral optimum is
\begin{equation}
 \overline\Psucc_{\rm BV}^{\rm dir}
 =\Lambda_1+\frac14\sum_{j=2}^{5}\Lambda_j
 =t_0+\frac14\left(3t_1+64q_5\right),
 \label{eq:main-bv-direct}
\end{equation}
where $q_w=(1-P)^{9-w}P^w$ and $t_0,t_1,t_2$ are the Hamming-symmetric
string populations of Eq.~\eqref{eq:m3-cooled-string-probabilities}.
The same value is attained by an asymmetric Hamming-optimal
representative followed by alignment. By contrast, the
Hamming-symmetric representative can supply only
three weight-one strings to the four value-$1/4$ directions, and the
fourth must be one of the three degenerate weight-two strings of
population $t_2$:
\begin{equation}
 \overline\Psucc_{\rm BV}^{\rm sym+align}
 =t_0+\frac14\left(3t_1+t_2\right).
 \label{eq:main-bv-equalT}
\end{equation}
Without task-dependent alignment, the same Hamming-symmetric
representative is weaker already at leading order. Since
$\overline A_{\rm BV}$ is diagonal in the computational basis, the
within-sector Fourier coherences do not contribute, and the four
value-$1/4$ directions, which have ancillary bit one, carry the
populations $t_1,t_2,t_2,t_3$:
\begin{equation}
 \overline\Psucc_{\rm BV}^{\rm sym}
 =t_0+\frac14\left(t_1+2t_2+t_3\right).
 \label{eq:main-bv-sym-unaligned}
\end{equation}
The example therefore separates two gains,
\begin{align}
 \Delta_{\rm align}^{\rm BV}
 &\equiv
 \overline\Psucc_{\rm BV}^{\rm sym+align}
 -\overline\Psucc_{\rm BV}^{\rm sym}
 =\frac14\left(2t_1-t_2-t_3\right)
 \nonumber\\
 &=11P^3+O(P^4),
 \label{eq:main-bv-alignment-gain}\\
 \Delta_{\rm sym}^{\rm BV}
 &\equiv
 \overline\Psucc_{\rm BV}^{\rm dir}
 -\overline\Psucc_{\rm BV}^{\rm sym+align}
 \nonumber\\
 &=\frac{11}{2}P^5(1-P)^3(1-2P),
 \label{eq:main-bv-gap}
\end{align}
both positive for $0<P<1/2$; the second is derived in
Eq.~\eqref{eq:bv9-equalT-gap} of Appendix~\ref{app:bv-9-3}. Alignment
lowers the leading cubic failure coefficient from $121/2$ to $99/2$,
whereas the restriction to the symmetric representative costs only a
fifth-order contribution. The complete hierarchy is
\begin{equation}
 \overline\Psucc_{\rm BV}^{\rm dir}
 =\overline\Psucc_{\rm BV}^{{\rm best}\ \mathcal H{\rm +align}}
 >\overline\Psucc_{\rm BV}^{\rm sym+align}
 >\overline\Psucc_{\rm BV}^{\rm sym}
 \label{eq:main-bv-complete-hierarchy}
\end{equation}
for $0<P<1/2$. Most of the improvement over the raw symmetric
preparation thus comes from algorithmic alignment
(Fig.~\ref{fig:bv9-reliability} and Table~\ref{tab:bv9-numerics}),
while the equality on the left shows that Hamming-weight minimization
itself, over the complete Hamming-optimal manifold of
Definition~\ref{def:passive-manifold}, does not create a task gap.
Appendix~\ref{app:bv-9-3} derives the pulled-back effects, the shell
expressions, and the asymmetric Hamming-optimal representative that attains
the direct value.
\paragraph{Multiplicity and prior dependence.}
The loss caused by the symmetric representative originates from a
mismatch between the multiplicities of the success eigenvalues and
those of the target Hamming-weight sectors. The same mismatch appears
in the $9\to3$ Deutsch--Jozsa example of
Appendix~\ref{app:deutsch-m3}, but there the relevant multiplicities
depend on the prior. A prior uniform over all promised functions gives
the pattern $1,3,3,1$, matching the target Hamming sectors and
producing no restriction-induced gap. A class-balanced prior gives the
pattern $1,4,3$, the same pattern that the Bernstein--Vazirani
operator in Eq.~\eqref{eq:main-bv-spectrum} has under a uniform
prior. These examples show that compatibility must be
tested against both the downstream prior and the allowed
class of packing representatives. They still concern one linear prior
average, for which the complete Hamming-optimal manifold remains
sufficient.

\subsection{Scaling gain: Simon's algorithm}
\label{sec:simon-main}
In the Bernstein--Vazirani example the alignment gain is of leading
order in $P$, but it is bounded by the value of a random guess. Simon's
algorithm~\cite{Simon1997} shows that alignment can do much more: with
no additional qubits, it raises the order of the failure probability,
and its advantage grows with the size of the problem.

The algorithm uses $n$ data qubits and an $n$-qubit ancilla register
(often called the output register, since it receives the function
value $f(u)$), so that $M=2n$. The oracle computes
$O_f\ket{u}\ket{y}=\ket{u}\ket{y\oplus f(u)}$ for a function with
$f(u)=f(u')$ if and only if $u'\in\{u,u\oplus s\}$, with hidden string
$s\neq0$. One run applies Hadamard gates to the data register before
and after the oracle and measures the data register. For the
single-run linear objective, an outcome $z$ is scored as successful
when it is consistent with the hidden string, $z\cdot s=0$. By itself
this criterion measures consistency rather than informativeness, since
it includes the outcome $z=0$; we show below that, for the alignment
used here, the consistent outcomes are distributed as in the
ideal algorithm. As shown in Appendix~\ref{app:simon}, the pulled-back
success effect is 
\begin{equation}
 A_s=\sum_{x:\,x\cdot s=0}\proj{x}_D\otimes\id_A,
 \label{eq:main-simon-effect}
\end{equation}
so that the probability of satisfying $z\cdot s=0$ depends only on the
reduced data state: the corresponding pulled-back effect acts as the
identity on the ancilla. The complete distribution within the
consistent subspace can nevertheless depend on coherences involving the
ancilla. The average over the $2^n-1$ nonzero hidden strings is
\begin{align}
 \overline A_{\rm S}
 &=\bigl[P_0+c_n(\id_D-P_0)\bigr]\otimes\id_A,
  \\
 c_n&=\frac{2^{n-1}-1}{2^n-1},
 \label{eq:main-simon-average}
\end{align}
with $P_0=\proj{0}^{\otimes n}_D$. The operator $\overline A_{\rm S}$
is diagonal in the computational basis, but it is not Hamming ordered
in the sense of Theorem~\ref{thm:trivial-alignment}. We call the data
register \emph{clean} when it is in the all-zero string
$\ket{0}^{\otimes n}_D$, that is, when its Hamming weight is zero. A
string with a clean data register has the maximal value $1$, however
many excitations the ancilla register carries, whereas a string with a
single excitation in the data register has the smaller value
$c_n$. The leading eigenspace, spanned by all strings with a clean data
register, has dimension $2^n$, and the bare input fills it poorly,
because a single data excitation already removes a string from it.

For $N=M=2n$ identical input qubits, no qubit is discarded, the
Hamming-optimal packing is trivial, and the Hamming-symmetric
representative coincides with the bare input. The bare success
depends only on the probability $(1-P)^n$ that the data register is
clean,
\begin{align}
 1-\overline\Psucc_{\rm S}^{\rm bare}
 &=(1-c_n)\bigl[1-(1-P)^n\bigr]
 \nonumber\\
 &=(1-c_n)\,nP+O(P^2).
 \label{eq:main-simon-bare}
\end{align}
The optimal alignment places the $2^n$ largest eigenvalues of the
$2n$-qubit input on the strings with a clean data register, that is,
it uses the ancilla register of the algorithm as an internal entropy
sink. Although $\overline A_{\rm S}$ is not a projector, it is an affine
function of one. With the rank-$2^n$ projector $\Pi=P_0\otimes\id_A$,
\begin{align}
 \overline A_{\rm S}&=c_n\id+(1-c_n)\Pi,
 \\
 \Tr(\overline A_{\rm S}\rho)&=c_n+(1-c_n)\Tr(\Pi\rho)
 \label{eq:main-simon-affine}
\end{align}
for every state $\rho$. Since $1-c_n>0$, maximizing the Simon success
is the same problem as maximizing the success $\Tr(\Pi\rho)$ of the
projector $\Pi$, with the same optimal unitary, and the failures are
related by $1-\overline\Psucc_{\rm S}=(1-c_n)[1-\Tr(\Pi\rho)]$.
Theorem~\ref{thm:rank-r}, applied to $\Pi$ with $r=2^n$ and $N=M=2n$,
therefore gives, for $D_t(2n)\leq2^n<D_{t+1}(2n)$,
\begin{align}
 1-\overline\Psucc_{\rm S}^{\rm dir}
 &=(1-c_n)\Bigl[1-\sum_{\ell=1}^{2^n}\lambda_\ell\Bigr]
 \nonumber\\
 &=(1-c_n)\bigl[D_{t+1}(2n)-2^n\bigr]P^{t+1}+O(P^{t+2}).
 \label{eq:main-simon-aligned}
\end{align}
For $n=2$ one has $t=0$, and the failure coefficient improves from
$4/3$ to $2/3$. For $n=3$ one has $D_1(6)=7\leq8<22=D_2(6)$, so that
$t=1$, and the failure improves from $\frac{12}{7}P$ to $8P^2$. As $n$
grows, more complete shells fit into the $2^n$-dimensional leading
eigenspace, so that the exponent $t+1$ increases; its growth is
derived below, Eq.~\eqref{eq:main-simon-slope}, once the entropy
threshold has been introduced. If additional qubits
are available, $N>2n$, the leading eigenspace receives the $2^{N-n}$
largest input eigenvalues, and Eq.~\eqref{eq:main-simon-aligned} holds
with $D_t(N)\leq2^{N-n}<D_{t+1}(N)$ and coefficient
$(1-c_n)[D_{t+1}(N)-2^{N-n}]$. Representative values are listed in
Table~\ref{tab:simon}.

\begin{table}[t]
\centering
\small
\begin{tabular}{cccccc}
\toprule
 & & \multicolumn{2}{c}{$P=0.01$} & \multicolumn{2}{c}{$P=0.05$}\\
$n$ & $t+1$ & bare & aligned & bare & aligned\\
\midrule
$3$  & $2$  & $1.7\times10^{-2}$ & $7.8\times10^{-4}$  & $8.2\times10^{-2}$ & $1.8\times10^{-2}$\\
$10$ & $3$  & $4.8\times10^{-2}$ & $1.6\times10^{-4}$  & $0.20$ & $1.7\times10^{-2}$\\
$20$ & $6$  & $9.1\times10^{-2}$ & $1.3\times10^{-6}$  & $0.32$ & $6.5\times10^{-3}$\\
$40$ & $10$ & $0.17$ & $2.3\times10^{-9}$  & $0.44$ & $2.1\times10^{-3}$\\
\bottomrule
\end{tabular}
\caption{Per-run probability of an inconsistent sample, averaged
over the hidden string, in Simon's algorithm with
$N=M=2n$ identical input qubits, for the bare input and after optimal
alignment, together with the small-$P$ failure exponent $t+1$ of the
aligned input.}
\label{tab:simon}
\end{table}

The scaling with $n$ at fixed $P$ follows from
Theorem~\ref{thm:entropy-threshold} with $N=2n$ and $K=2^n$, for which
$(\log_2K)/N=1/2$. The threshold is
\begin{equation}
 P<P^*=h^{-1}\!\left(\tfrac12\right)\simeq0.110.
 \label{eq:main-simon-threshold}
\end{equation}
Below it the aligned failure vanishes exponentially with $n$, for each
hidden string, as shown in Eq.~\eqref{eq:main-simon-eps} below; the
average over the hidden string carries the additional factor $1-c_n$.
The bare failure in Eq.~\eqref{eq:main-simon-bare}, in contrast, tends
to $1-c_n\to1/2$ for every $P>0$, so that the average probability of
an inconsistent sample approaches $1/2$ as the problem size grows.
Above the threshold the alignment still improves the success at every
finite $n$, but it can no longer rescue the algorithm asymptotically.

The threshold has a simple information-theoretic meaning. The $2n$
input qubits carry an entropy of $2nh(P)$ bits, and by the noiseless
coding theorem~\cite{CoverThomas2006} essentially all of their
probability is concentrated on about $2^{2nh(P)}$ typical strings. The
useful subspace of strings with a clean data register contains $2^n$
strings, since the $n$ ancilla qubits are free. The typical strings
fit into it, so that alignment can store all the entropy in the
ancilla register and leave the data register clean when
$2nh(P)<n$, that is, when $P<P^*$.

\begin{figure}[t]
\centering
\includegraphics[width=\linewidth]{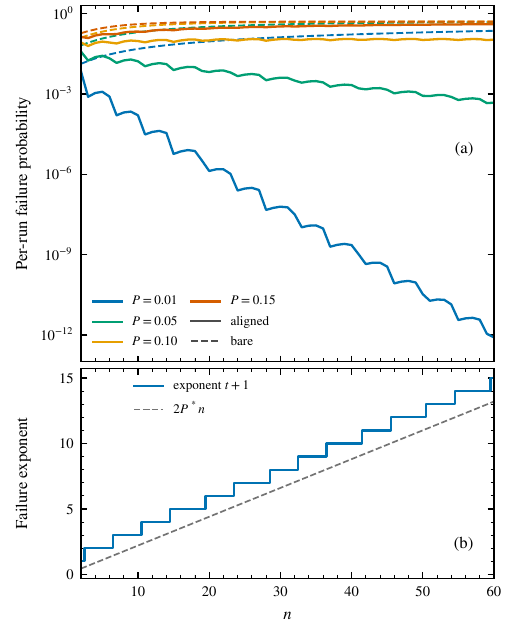}
\caption{Simon's algorithm with $N=M=2n$ identical input qubits.
(a) Per-run probability of an inconsistent sample, $z\cdot s=1$,
averaged over the hidden string, for the
bare input (dashed) and after optimal alignment (solid), as a function
of the number $n$ of data qubits. For $P$ below the threshold
$P^*\simeq0.110$ the aligned failure decreases exponentially with $n$,
while the bare failure tends to $1/2$; the steps reflect the filling
of successive shells. (b) Small-$P$ failure exponent $t+1$ of the
aligned input, Eq.~\eqref{eq:main-simon-aligned}, compared with the
asymptotic slope $2P^*n$. The bare exponent is $1$ for every $n$.}
\label{fig:simon-scaling}
\end{figure}

The same counting fixes how the small-$P$ exponent grows with $n$.
With $t^*=\lfloor2nP^*\rfloor$, the estimate used in the proof of
Theorem~\ref{thm:entropy-threshold} gives
\begin{equation}
  D_{t^*}(2n)\leq2^{2nh(t^*/2n)}\leq2^{2nh(P^*)}=2^n,
\end{equation}
so that all shells up to weight $t^*$ fit into the leading eigenspace,
$t\geq t^*$, and $t+1>2P^*n$. Conversely, since~\cite{CoverThomas2006}
\begin{equation}
  D_t(2n)\geq\binom{2n}{t}\geq2^{2nh(t/2n)}/(2n+1),
\end{equation}  
the condition $D_t(2n)\leq2^n$ implies
\begin{equation}
  h(t/2n)\leq\frac12+\log_2(2n+1)/(2n).
\end{equation}
As $h$ increases on
$[0,\frac12]$ with $h(P^*)=\frac12$, this allows $t/2n$ to exceed
$P^*$ only by $O(\log n/n)$. Hence
\begin{equation}
 t+1=2P^*n+O(\log n)\simeq0.22\,n,
 \label{eq:main-simon-slope}
\end{equation}
which is the linear growth shown in Fig.~\ref{fig:simon-scaling}(b)
and in the second column of Table~\ref{tab:simon}.

The consistency criterion does not distinguish informative equations
from the trivial outcome $z=0$, and the optimum of the linear
objective is not unique (Appendix~\ref{sec:simon-distribution}). We choose an
average-optimal permutation of the computational basis, so that the
aligned input is diagonal in that basis, and for such inputs the
complete outcome distribution is known exactly (Appendix~\ref{app:simon}): for the input $\ket{x}_D\ket{y}_A$
the outcome $z$ is uniformly distributed over the $2^{n-1}$ strings
with $z\cdot s=x\cdot s$, independently of $y$. Each run therefore
returns, with probability $1-\epsilon_s$, a uniformly distributed
element of the solution space $\{z:z\cdot s=0\}$, as in the
ideal algorithm, and with probability $\epsilon_s$ a uniformly
distributed inconsistent string, where for every hidden string
\begin{equation}
 \epsilon_s\leq1-\sum_{\ell=1}^{2^n}\lambda_\ell
 \leq e^{-2n\,D(P^*\Vert P)},
 \label{eq:main-simon-eps}
\end{equation}
the last inequality holding for $P<P^*$ by
Theorem~\ref{thm:entropy-threshold}; see also
Theorem~\ref{thm:simon-uniform-guarantee} in
Appendix~\ref{app:simon}. The bound holds for each
hidden string and not only on average. After $R$ independent runs all
outcomes are ideal samples with probability at least
$1-R\epsilon_s$, so that below threshold the hidden string is
reconstructed by the standard classical
postprocessing~\cite{Simon1997,Mermin2007,KayeLaflammeMosca2007} with
the same success probability as in the ideal algorithm, up to a
correction bounded by $R\epsilon_s$, which remains exponentially small
for any polynomial number of runs. For the bare input, in contrast,
$\epsilon_s=[1-(1-2P)^{|s|}]/2$, which approaches $1/2$ for hidden
strings of large Hamming weight.

Three features distinguish this example. Because $N=M$, there is no spectral packing or entropy discard: the global spectrum is fixed,
and the gain is entirely due to its algorithmic reorientation. Second,
a task-agnostic purifier could not find it, since it has no reason to
treat the data and ancilla registers differently; it is the success
operator of the algorithm that identifies the ancilla register as an
entropy sink. Finally, the alignment unitary is a permutation of the
computational basis that does not depend on $P$, in accordance with
Corollary~\ref{cor:order-only}.

All examples of this section concern one linear prior average. We now
turn to objectives that cannot, in general, be represented by one
fixed average success operator.

\section{Beyond one linear average}
\label{sec:minimax}
Up to this point the figure of merit has been a single prior
average. We now consider the two natural objectives that are not of
this form, the deterministic worst case and nonlinear instance-wise
utilities, and show where the factorization theorem stops.

The deterministic worst-case objective is
\begin{equation}
 \Psucc_{\rm wc}^{\star}
 =
 \max_U\min_f
 \Tr\!\left[
 (A_f\otimes\id_E)U\rho_NU^\dagger
 \right].
 \label{eq:deterministic-minimax}
\end{equation}
For a probability distribution $\pi$ over instances, its Bayes-optimal
spectral value is
\begin{equation}
 \Phi(\pi)
 =
 \max_U\Tr[(A_\pi\otimes\id_E)U\rho_NU^\dagger],
 \label{eq:bayes-value-prior}
\end{equation}
where $ A_\pi=\sum_f\pi_fA_f $. Every $\Phi(\pi)$ factorizes by
Theorem~\ref{thm:factorization}. Since
\begin{equation}
 \min_f x_f=\min_{\pi\in\Delta}\sum_f\pi_fx_f,
\end{equation}
where
$\Delta=\{\pi\in\mathbb R^{|\chi|}:\pi_f\geq0,\ \sum_f\pi_f=1\}$ is the
probability simplex over the instance set $\chi$,
weak minimax duality~\cite{BoydVandenberghe2004} gives
\begin{equation}
 \Psucc_{\rm wc}^{\star}
 \leq
 \min_{\pi\in\Delta}\Phi(\pi).
 \label{eq:minimax-spectral-upper-bound}
\end{equation}
The right-hand side is computable by spectral alignment for every
trial prior. Equality requires a deterministic saddle point
$(U^\star,\pi^\star)$: $U^\star$ must be Bayes optimal for a
least-favorable prior $\pi^\star$, satisfy
$\Psucc_f(U^\star)\geq\Psucc_{\rm wc}^\star$ for every $f$, and
attain equality for every $f\in\operatorname{supp}\pi^\star$.
Such a deterministic saddle point need not exist.
If randomized preprocessing is allowed, one chooses a distribution
$\mu$ over global unitaries and evaluates the success averaged over
that classical randomness. The strategy set becomes convex and
compact. For finitely many instances the payoff depends on $\mu$ only
through the success vector $(\mathbb E_{U\sim\mu}\Psucc_f(U))_f$, 
which ranges over the convex hull of the compact set
$\{(\Psucc_f(U))_f:U\in\mathrm U(2^N)\}\subset\mathbb R^{|\chi |}$,
where $\chi $ is the instance set. The finite-dimensional minimax
theorem~\cite{Sion1958,Berger1985} therefore yields
\begin{equation}
 \max_{\mu}\min_f
 \mathbb E_{U\sim\mu}\Psucc_f(U)
 =
 \min_{\pi\in\Delta}\Phi(\pi).
 \label{eq:randomized-minimax-equality}
\end{equation}
Thus the least-favorable-prior spectral value is exact for randomized
preprocessing. Moreover, an optimal randomized strategy only needs to mix unitaries
that are Bayes optimal for a least-favorable prior $\pi^\star$. Each
of these factorizes as spectral packing followed by alignment
(Theorem~\ref{thm:factorization}). Deterministic minimax breakdown is therefore a nonconvexity
effect: one packing--alignment orientation may not serve
all instances simultaneously. Least-favorable priors and minimax/Bayes
duality are standard themes in quantum decision
theory~\cite{Helstrom1976,Chefles2000,DArianoSacchiKahn2005,DArianoSacchiPauli2005,Tanaka2014,Quadeer2019,QuantumDecision2025}.

\subsection{A strict separation for tetrahedral tests}
\label{sec:tetrahedral-minimax}
We now exhibit a strict separation using four rank-one tests whose
Bloch vectors form a regular tetrahedron and therefore favor mutually
incompatible directions.  Take $N=2$ and retain $M=1$ qubit. Let the four
instances have rank-one success operators
\begin{equation}
 A_i=\frac12(\id+\bm n_i\cdot\bm\sigma),
 \qquad i=1,\ldots,4,
 \label{eq:tetrahedral-projectors}
\end{equation}
where the unit Bloch vectors form a regular tetrahedron,
\begin{equation}
 \bm n_i\cdot\bm n_j=-\frac13
 \qquad(i\neq j),
 \qquad
 \sum_i\bm n_i=0.
 \label{eq:tetrahedral-relations}
\end{equation}
For the uniform prior,
\begin{equation}
 \overline A=\frac14\sum_iA_i=\frac12\id,
\end{equation}
so every state of the retained qubit has linear average success
$1/2$. The average objective therefore does not distinguish between
preprocessing strategies.

A Hamming-optimal $2\to1$ representative has reduced spectrum
$(1-P,P)$. Indeed, the ground-target subspace
$\ket{0}_S\otimes\mathcal H_E$ has dimension two, and
Hamming-weight minimization assigns to it the two largest global eigenvalues,
$(1-P)^2$ and $P(1-P)$, giving ground population $1-P$. Saturation of
the corresponding Ky Fan bound (Lemma~\ref{lem:ky-fan} in
Appendix~\ref{app:two-query-oracle}) removes the cross terms between
the ground and excited target sectors, so every Hamming-optimal
retained state has eigenvalues $(1-P,P)$ and hence Bloch radius
$r=1-2P$. This Hamming-weight-minimizing $2\to1$ transformation is
trivial: the two largest eigenvalues of $\tau_P^{\otimes2}$ sum to
$1-P$, so the retained excitation probability cannot be reduced below
$P$~\cite{Oftelie2024}. Target-only alignment can rotate but cannot
reduce this radius. For a retained state with Bloch vector $r\bm u$,
\begin{equation}
 \Psucc_i=\frac12(1+r\bm n_i\cdot\bm u).
\end{equation}
The regular tetrahedron obeys
\begin{equation}
 \max_{\|\bm u\|=1}\min_i\bm n_i\cdot\bm u=-\frac13,
\end{equation}
attained by choosing $\bm u$ along one tetrahedral vertex. Therefore the best packing-first deterministic worst-case value is
\begin{equation}
 \Psucc_{\rm wc}^{{\rm best}\ \mathcal H{\rm +align}}
 =
 \frac12-\frac{1-2P}{6}.
 \label{eq:tetrahedral-cooling-minimax}
\end{equation}

Direct global preprocessing may instead map the four eigenvectors of
$\tau_P^{\otimes2}$ to the Bell basis. Every Bell-diagonal state has a
maximally mixed one-qubit marginal, independently of its
eigenvalues. After discarding one qubit,
\begin{equation}
 \rho_S=\frac12\id,
\end{equation}
and hence
\begin{equation}
 \Psucc_{\rm wc}^{\rm dir}=\frac12.
 \label{eq:tetrahedral-direct-minimax}
\end{equation}
Thus, for every $0\leq P<1/2$,
\begin{equation}
 \Psucc_{\rm wc}^{\rm dir}
 -
 \Psucc_{\rm wc}^{{\rm best}\ \mathcal H{\rm +align}}
 =
 \frac{1-2P}{6}>0.
 \label{eq:tetrahedral-minimax-gap}
\end{equation}
The direct optimizer deliberately produces a maximally mixed retained
qubit because uniform robustness across the four instances is more
valuable than purity.

The tetrahedral example proves that the
unrestricted linear-average factorization does not extend to
deterministic minimax optimization. It also shows that a strict gap
can occur already for $N=2$ and $M=1$.

\subsection{Nonlinear objectives}
\label{sec:nonlinear}

A nonlinear figure of merit must be specified carefully. There are two distinct classes.

\paragraph{Monotone transformations of one linear average.}
Let
\begin{equation}
 J(U)=g\!\left(\overline\Psucc(U)\right),
\end{equation}
where $g$ is strictly increasing and $\overline\Psucc(U)=\Tr[(\overline A\otimes\id_E)U\rho_NU^\dagger]$. Then
\begin{equation}
 \arg\max_UJ(U)=\arg\max_U\overline\Psucc(U).
\end{equation}
Hence the packing--alignment factorization survives unchanged. In particular, if the decimal reliability is formed from the \emph{average} success,
\begin{equation}
  \Rdec(U)=-\log_{10}[1-\overline\Psucc(U)],
\label{succc}  
\end{equation}
then maximizing $\Rdec$ is equivalent to maximizing $\overline\Psucc$.

\paragraph{Instance-wise nonlinear utilities.}
A genuinely nonlinear objective has the form
\begin{equation}
 J_u(U)
 =
 \sum_f\pi_f u(\Psucc_f(U)),
 \label{eq:instancewise-utility}
\end{equation}
with nonlinear $u$, or more generally depends on the complete vector $(\Psucc_f)_f$. Examples include
\begin{equation}
 \sum_f\pi_f\log\Psucc_f,
 \qquad
 \prod_f\Psucc_f^{\pi_f},
 \qquad
 \sum_f\pi_f[-\log(1-\Psucc_f)],
\end{equation}
as well as soft-min, conditional-value-at-risk, and multi-run recovery
probabilities. Mutual information provides another natural nonlinear
task utility because it depends on the complete conditional output
distribution rather than on one prior-averaged success operator. This
criterion has recently been used to formulate oracle problems as
communication tasks and to optimize fixed-query quantum
algorithms~\cite{TeeniEtAl2026}. Such objectives cannot generally be
expressed as the expectation value of one fixed Hermitian
operator. Risk-sensitive quantum decision criteria are known to favor
lower-tail performance rather than mean utility~\cite{ZhuSimeone2026}.

At fixed average success, a concave increasing utility favors more
equal success vectors, whereas a convex increasing utility favors more
dispersed ones, by Jensen's inequality. In the preprocessing problem
different strategies can change both the average and the dispersion,
so this observation is only a qualitative indication. It nevertheless
shows that the optimizer can require a retained spectrum different
from the Hamming-optimal block sums.

The distinction is particularly relevant for decimal reliability. The
quantity defined in Eq.~\eqref{succc} is merely a monotone
transformation of one linear average. By contrast, an instance-wise
quantity such as
\begin{equation}
 \sum_f\pi_f\{-\log_{10}[1-\Psucc_f]\}
\end{equation}
depends on the full vector of instance successes and is not covered by the
linear-average factorization theorem. The tetrahedral minimax problem of
Sec.~\ref{sec:tetrahedral-minimax} already illustrates the underlying geometric
mechanism: task-optimal preprocessing can favor equalization of incompatible
success criteria over increased purification.

\section{Two-query realization of the minimax separation}
\label{sec:two-query-realization}
Deterministic worst-case success is not an exotic figure of merit:
bounded-error quantum computation is defined by a success probability
guaranteed for every input, not on average over
inputs~\cite{BernsteinVazirani1997,NielsenChuang2010}. The separation
of Sec.~\ref{sec:tetrahedral-minimax} therefore shows that
packing-first preprocessing can fail precisely for the criterion by
which quantum algorithms are usually judged. It also clarifies the
role of the discarded qubits. Packing followed by a target alignment
chosen at random with private classical randomness would isotropize
the useful subspace as well, and would reach the least-favorable-prior
value of Sec.~\ref{sec:minimax}. Direct preprocessing reaches the same
value with a single fixed unitary, because entanglement with the
subsequently inaccessible discarded register produces the same
isotropic reduced statistics without classical randomization. These
statistics cannot be predicted even by an adversary who knows the
preprocessing circuit and chooses the instance accordingly, provided
the discarded qubits remain inaccessible. Not every algorithm is
affected. When the instances are related by a symmetry, as for the
marked items in Grover search (Appendix~\ref{app:grover-12-4}), the
deterministic and randomized values coincide. A separation requires
success tests that no single polarized retained state can serve
equally well, and the tetrahedral family in
Sec.~\ref{sec:tetrahedral-minimax} is the simplest such
case.

This geometry can be embedded in a concrete two-query discrimination
problem among four two-qubit phase oracles. In the computational
basis, 
take  
\begin{align}
 O_0&=\id,
 &O_1&=\operatorname{diag}(1,1,-1,1),\nonumber\\
 O_2&=\operatorname{diag}(1,-1,1,1),
 &O_3&=\operatorname{diag}(1,-1,-1,1).
 \label{eq:main-four-oracles}
\end{align}
The identification circuit applies
\begin{equation}
 \begin{gathered}
 O_j\longrightarrow R\longrightarrow O_j\longrightarrow H^{\otimes2},\\
 \text{then computational-basis measurement}.
 \end{gathered}
 \label{eq:main-two-query-circuit}
\end{equation}
The closed-form construction in Appendix~\ref{app:two-query-oracle} chooses the inter-query unitary $R$ so that the four pulled-back success projectors form a regular tetrahedral tight frame in a two-dimensional subspace $\mathcal S$:
\begin{equation}
 \Tr(A_iA_j)=\frac13\quad(i\neq j),
 \qquad
 \sum_{j=0}^{3}A_j=2\Pi_{\mathcal S}.
 \label{eq:main-oracle-tetra-frame}
\end{equation}

Now begin with four input qubits, retain the two query qubits, and
discard the other two. For the complete Hamming-optimal manifold,
including coherent representatives with entanglement between the
retained and the discarded qubits, the best deterministic worst-case
value is
\begin{equation}
 \Psucc_{\rm wc}^{{\rm best}\ \mathcal H{\rm +align}}
 =\frac{(1-P)^2(1+P)(1+2P)}{3}.
 \label{eq:main-oracle-passive}
\end{equation}
Direct preprocessing can instead map the eight largest global eigenvectors to an orthonormal basis of $\mathcal S\otimes\mathcal H_E$ whose elements are maximally entangled between $\mathcal S$ and two-dimensional subspaces of $\mathcal H_E$, isotropizing the useful target subspace. This gives
\begin{equation}
 \Psucc_{\rm wc}^{\rm dir}
 =\frac{(1-P)^2(1+2P)}{2}.
 \label{eq:main-oracle-direct}
\end{equation}
Consequently,
\begin{equation}
 \Delta_{\rm wc}^{(4,2)}(P)
 =\frac{(1-P)^2(1-4P^2)}{6} >0
 \label{eq:main-oracle-gap}
\end{equation}
for $0\leq P < 1/2$. This is a genuine deterministic-minimax separation from \emph{every}
Hamming-optimal preparation, rather than from a selected
symmetric representative. Appendix~\ref{app:two-query-oracle} supplies
the tetrahedral frame, the Gram-matrix construction of $R$, and the Ky
Fan bounds proving both optima. Together with the linear-average
theorem and the representative-restriction examples, this construction
completes the hierarchy of spectral, representative, and
decision-theoretic effects developed above.

\section{Discussion and outlook}
\label{sec:hierarchy}
We have provided a general formulation for the initialization of mixed
registers as spectral processing for quantum tasks rather than as a
purification procedure alone. We have shown that for every linear
prior average the optimum factorizes into a task-independent spectral
packing, which sets the order of the failure probability through shell
capacity, and a task-dependent algorithmic alignment: the input enters
only through its packed spectrum, and the algorithm only through the
ordered eigenspaces of its success operator. Since the optimal circuit
depends on the input only through its eigenbasis and eigenvalue
ordering (Corollary~\ref{cor:order-only}), one fixed unitary serves
identical input qubits for every $P<1/2$ and does not need to be
recalibrated if $P$ drifts. When some qubits can be discarded, packing
alone raises the order of the failure probability, from first to third
order in the input error in the Deutsch and Grover examples.

The criterion of Theorem~\ref{thm:trivial-alignment} establishes when
the algorithm should shape the preparation at all: for success
operators ordered by Hamming weight, as for phase oracles,
purification alone is optimal, whereas with a mixed oracle ancilla
alignment supplies a bounded gain. In Simon's
algorithm the unmeasured ancilla register absorbs the entropy of the
data register: by Theorem~\ref{thm:entropy-threshold}, the threshold
$P^*\simeq0.110$ is the point at which the entropy of the input equals
the capacity of the useful subspace singled out by the algorithm
(Table~\ref{tab:simon}). Other algorithms with unmeasured registers,
such as hidden-subgroup algorithms, are natural candidates for scaling
gains.

Two further levels lie beyond the unrestricted linear average. At the
representative level, an additional requirement such as equal
one-qubit marginals can reduce performance without changing the
optimal total Hamming weight; in the Bernstein--Vazirani example this
loss is of fifth order in $P$, two orders below the gain supplied by
alignment. At the decision level, deterministic minimax and nonlinear
instance-wise criteria can favor a genuinely different retained
spectrum. For rank-one qubit tests the regular tetrahedron yields an
exact $2\to1$ separation, and the two-query construction embeds the
same geometry in a finite discrimination task among four black-box
transformations, with a strict $4\to2$ advantage over every
Hamming-optimal representative.

The present framework is complementary to active
reset~\cite{Riste2012,Geerlings2013,Magnard2018}, in which a qubit is
initialized by measurement and feedback or by engineered dissipation
into a cold reservoir. Such nonunitary methods lower the excited-state
population of each qubit but leave a residual value $P$; our results
then describe the best use of qubits with that residual
population. In particular, algorithmic alignment requires no
additional qubits. It acts on the $M$ retained qubits alone, and can be
added to any reset scheme at the cost of one operation on the
algorithmic register. Unitary packing, in
turn, is relevant whenever reset is slow compared with the gates,
disturbs neighboring qubits, or is unavailable, as in ensemble spin
systems.

The unrestricted theory deliberately ignores implementation
complexity. In realistic architectures the admissible unitary set may
be restricted by locality, circuit depth, gate set, connectivity,
symmetry, energy conservation, or available ancillas. Writing this set
as $\mathcal U$, the relevant optimization becomes
\begin{equation}
 \overline\Psucc_{\mathcal U}^{\star}
 =\max_{U\in\mathcal U}
 \Tr[(\overline A\otimes\id_E)U\rho_NU^\dagger].
 \label{eq:constrained-algorithmic-preprocessing}
\end{equation}
Even for a linear average, such restrictions can obstruct the
packing-plus-alignment construction and create genuine
architecture-dependent gaps. This issue is pertinent because the
Hamming-symmetric representative can require a nontrivial
within-sector complex-Hadamard transformation~\cite{Reda2026}, while
current dynamic-cooling demonstrations emphasize the rapid growth of
circuit complexity and the usefulness of simpler suboptimal
protocols~\cite{Oftelie2024}. The alignment in Simon's algorithm is a
permutation of the computational basis that maps the low-weight
strings of the whole register onto strings with a clean data
register; it is closely related to classical and quantum data
compression, and determining efficient circuits for its execution is an
important practical question. A complementary formulation includes
implementation cost directly,
\begin{equation}
 \max_U\left[\overline\Psucc(U)-\eta C(U)\right],
 \label{eq:cost-aware-objective}
\end{equation}
where $C(U)$ may quantify depth, two-qubit gates, work, control
precision, or a hardware-specific error model. The optimizer of
Eq.~\eqref{eq:cost-aware-objective} is not necessarily Hamming optimal at an
intermediate stage and does not need to attain the unconstrained spectral
value.

In summary, we have shown that for a linear average the algorithm
enters only through the alignment, whose value is fixed by the
mismatch between the success operator and the Hamming ordering;
robustness, nonlinear utility, and implementation constraints can
instead demand a qualitatively different retained state.

\section*{Data Availability}
There are no publicly available research data or software supporting
this manuscript. Requests for further information or data should be
sent to the authors.

\section*{Disclosure of AI Use}
The ideas, methodology, proof strategies and the project scope were
designed by the authors. The authors used Claude Opus 5.5 to assist
with revision of text and proofs, symbolic and numerical verification,
and plotting code. All results were checked by the authors, who take
full responsibility for the content of the manuscript.

\appendix

\section{One-bit Deutsch algorithm with two retained qubits}
\label{app:deutsch}

This appendix compares five classes of preparation for the one-bit Deutsch problem using two retained qubits:
\begin{enumerate}
\item bare input;
\item parallel packing;
\item global Hamming-optimal packing;
\item global packing followed by optimal target alignment;
\item direct task-optimal $N\to2$ preprocessing.
\end{enumerate}
Classes 3 and 4 are each considered with and without Fourier
equalization of the one-qubit marginals, so that
Table~\ref{tab:five-protocols} lists seven rows.
After the pulled-back success operators, we treat the bare and parallel
inputs, formulate the direct optimum for general $N$
(Sec.~\ref{sec:deutsch-direct-general}), and then go through classes
3--5 for the explicit comparison between global and parallel
packing. Global packing applies one unitary to all $N=8$ input qubits
and retains two of them, whereas parallel packing applies two
independent $4\to1$ purifiers, each acting on its own block of four
qubits and retaining one qubit:
\begin{equation}
 8\to2
 \qquad\text{versus}\qquad
 2\times(4\to1).
\end{equation}

\subsection{Pulled-back success operators}
The standard one-bit Deutsch circuit uses a data qubit $D$ and an
ancilla $A$ \cite{NielsenChuang2010}. The oracle implements
\begin{equation}
 O_f\ket{x}\ket{y}
 =
 \ket{x}\ket{y\oplus f(x)}.
\end{equation}
The promise contains two constant and two balanced functions. Success
means measuring the data qubit as zero for a constant function and as
one for a balanced function. The ancilla is
not measured, so the full output success effects are
\begin{equation}
 \Pi_{\rm c}^{\rm out}=\proj{0}_D\otimes\id_A,
 \qquad
 \Pi_{\rm b}^{\rm out}=\proj{1}_D\otimes\id_A.
 \label{eq:deutsch-output-effects}
\end{equation}
Pulling these full effects backward through the complete standard circuit, including the initial $X$ on the ancilla, gives
\begin{equation}
 A_{\rm c}
 =
 \proj{00}+\proj{01}
 \label{eq:deutsch-constant-op}
\end{equation}
and
\begin{equation}
 A_{\rm b}
 =
 \proj{00}+\proj{11}.
 \label{eq:deutsch-balanced-op}
\end{equation}
For an equal prior over the two promise classes,
\begin{align}
 \overline A_{\rm D}
 &=\frac12(A_{\rm c}+A_{\rm b})
 \nonumber\\
 &=
 \proj{00}
 +\frac12\proj{01}
 +\frac12\proj{11}.
 \label{eq:deutsch-average-op}
\end{align}
Its eigenvalues are
\begin{equation}
 1,\quad\frac12,\quad\frac12,\quad0.
 \label{eq:deutsch-average-spectrum}
\end{equation}

For an arbitrary two-qubit state $\rho$, define
\begin{equation}
 \Psucc_{\rm c}(\rho)=\Tr(A_{\rm c}\rho),
 \qquad
 \Psucc_{\rm b}(\rho)=\Tr(A_{\rm b}\rho),
\end{equation}
and
\begin{equation}
 \overline\Psucc_{\rm D}(\rho)
 =
 \frac12
 \left(
 \Psucc_{\rm c}(\rho)
 +
 \Psucc_{\rm b}(\rho)
 \right).
 \label{eq:deutsch-average-success}
\end{equation}

\subsection{Bare input}

The bare two-qubit input is
\begin{equation}
 \rho_{\rm bare}=\tau_P\otimes\tau_P.
\end{equation}
Its diagonal populations on $\ket{00},\ket{01},\ket{10},\ket{11}$ are
$(1-P)^2$, $P(1-P)$, $P(1-P)$, and $P^2$. Using
Eqs.~\eqref{eq:deutsch-constant-op} and \eqref{eq:deutsch-balanced-op},
the constant and balanced success probabilities are
\begin{equation}
 \Psucc_{\rm c}^{\rm bare}=1-P,
 \label{eq:bare-constant}
\end{equation}
\begin{equation}
 \Psucc_{\rm b}^{\rm bare}
 =(1-P)^2+P^2.
 \label{eq:bare-balanced}
\end{equation}
Thus
\begin{equation}
 \overline\Psucc_{\rm D}^{\rm bare}
 =
 1-\frac32P+P^2.
 \label{eq:bare-average}
\end{equation}
For small $P$,
\begin{equation}
 1-\overline\Psucc_{\rm D}^{\rm bare}
 =
 \frac32P+O(P^2).
 \label{eq:bare-scaling}
\end{equation}

\subsection{Parallel packing}

Assume that $N$ is even and divide the resource into two groups of $N/2$ qubits. Let
\begin{equation}
 p_{N/2\to1}(P)
 \end{equation}
be the optimal excited population produced by each single-target
purifier. The optimal $n\to1$ purifier sets the retained qubit to the
majority value of the $n$ input bits, so that $p_{n\to1}$ is the
probability that the majority of $n$ independent bits is excited
\cite{Oftelie2024}. Writing $n=N/2$ and
$b_{n,k}(P)=\binom{n}{k}P^k(1-P)^{n-k}$, its exact value is the upper
half of the binomial distribution. For odd $n$,
\begin{subequations}
\label{eq:single-target-general}
\begin{equation}
 p_{n\to1}(P)=
 \sum_{k=(n+1)/2}^{n}b_{n,k}(P).
\end{equation}
For even $n$,
\begin{equation}
 p_{n\to1}(P)=
 \frac12b_{n,n/2}(P)+
 \sum_{k=n/2+1}^{n}b_{n,k}(P).
\end{equation}
\end{subequations}
where the first term in the even case accounts for half of the central
shell.

The retained state is
\begin{equation}
 \rho_{\rm par}
 =
 \tau_{p_{N/2\to1}}^{\otimes2}.
\end{equation}
Writing $p_{\rm par}=p_{N/2\to1}$,
\begin{equation}
 \Psucc_{\rm c}^{\rm par}=1-p_{\rm par},
 \label{eq:parallel-constant}
\end{equation}
\begin{equation}
 \Psucc_{\rm b}^{\rm par}
 =(1-p_{\rm par})^2+p_{\rm par}^2,
 \label{eq:parallel-balanced}
\end{equation}
and
\begin{equation}
 \overline\Psucc_{\rm D}^{\rm par}
 =
 1-\frac32p_{\rm par}+p_{\rm par}^2.
 \label{eq:parallel-average}
\end{equation}
For general even $N$, it is useful to distinguish two parallel
benchmarks. \emph{Raw parallel packing} feeds the product state
$\tau_{p_{N/2\to1}}^{\otimes2}$ directly into the standard Deutsch
circuit and therefore has the success probability in
Eq.~\eqref{eq:parallel-average}. By contrast, \emph{parallel packing
followed by target alignment} first produces the same two purified
qubits and then applies the optimal two-qubit unitary that aligns the
ordered product spectrum with the eigenspaces of $\overline A_{\rm
  D}$. The aligned value is
\begin{equation}
 \overline\Psucc_{\rm D}^{\rm par+align}
 =1-p_{N/2\to1}(P),
 \label{eq:parallel-aligned-general}
\end{equation}
which is never smaller than the raw value. The distinction isolates
two effects: independent packing determines the available spectrum,
whereas target alignment determines how that spectrum is assigned to
the algorithmic success sectors. It is therefore the aligned parallel
strategy, rather than the raw product input, that provides the clean
benchmark for cooperative global spectral packing.

For the explicit $N=8$ comparison, each machine is a $4\to1$
protocol. Its excited-population curve equals the $3\to1$ curve
\cite{Oftelie2024}, 
\begin{equation}
 p_{\rm par}(P)=3P^2-2P^3.
 \label{eq:four-to-one-population}
\end{equation}
Therefore,
\begin{equation}
 \overline\Psucc_{\rm D}^{\rm par}
 =
 1-\frac92P^2+3P^3+9P^4-12P^5+4P^6.
 \label{eq:parallel-average-expanded}
\end{equation}
For small $P$,
\begin{equation}
 1-\overline\Psucc_{\rm D}^{\rm par}
 =
 \frac92P^2+O(P^3).
 \label{eq:parallel-average-scaling}
\end{equation}

\subsection{Direct task-optimal $N\to2$ preprocessing and comparison with parallel packing}
\label{sec:deutsch-direct-general}

For $M=2$, the discarded dimension is $L\equiv d_E=2^{N-2}$. By
Theorem~\ref{thm:task-spectral},
\begin{equation}
 \overline\Psucc_{N\to2}^{\rm dir}
 =
 \sum_{j=1}^{L}\lambda_j
 +
 \frac12
 \sum_{j=L+1}^{3L}\lambda_j.
 \label{eq:deutsch-direct-general}
\end{equation}
Define
\begin{align}
 S_0&=\sum_{j=1}^{L}\lambda_j,
 \\
 S_1&=\sum_{j=L+1}^{3L}\lambda_j,
 \\
 S_2&=\sum_{j=3L+1}^{4L}\lambda_j.
 \label{eq:deutsch-sector-totals-general}
\end{align}
Then
\begin{equation}
 S_0+S_1+S_2=1
\end{equation}
and
\begin{equation}
 \overline\Psucc_{N\to2}^{\rm dir}
 =S_0+\frac12S_1.
 \label{eq:deutsch-direct-sector}
\end{equation}

The Hamming-optimal $N\to2$ assignment fills the target-weight
sectors, of global dimensions $L$, $2L$, and $L$, with consecutive
portions of the ordered input spectrum. It therefore assigns $S_0$
to $\ket{00}$, $S_1$ to the weight-one sector
$\operatorname{span}\{\ket{01},\ket{10}\}$, and $S_2$ to $\ket{11}$, so
that the mean Hamming weight of the retained register is
\begin{equation}
 \langle K_2\rangle=S_1+2S_2,
\end{equation}
with $K_2$ defined by Eq.~\eqref{eq:target-excitation}. This is the
minimum attainable value. Equalizing the two one-qubit marginals within
the weight-one sector splits this excitation evenly, so the minimum
common local excited population is
\begin{equation}
 p_\star^{(N,2)}
 =
 \frac12\langle K_2\rangle
 =
 \frac12S_1+S_2.
 \label{eq:deutsch-global-pop-general}
\end{equation}

Using normalization,
\begin{equation}
 S_0+\frac12S_1
 =
 1-p_\star^{(N,2)}.
 \label{eq:deutsch-direct-pop-relation}
\end{equation}
Therefore,
\begin{equation}
 \overline\Psucc_{N\to2}^{\rm dir}
 =1-p_\star^{(N,2)}.
 \label{eq:deutsch-direct-final-general}
\end{equation}

The reason is spectral. The multiplicities of the eigenvalues of $\overline A_{\rm D}$ are
\begin{equation}
 1,\quad2,\quad1,
\end{equation}
which coincide with those of the target excitation sectors. A
target-only unitary can map the packed spectral groups to the ordered
eigenspaces of $\overline A_{\rm D}$. Consequently,
\begin{equation}
 \Delta_{\mathcal H}=0
 \label{eq:deutsch-zero-task-gap}
\end{equation}
for the unrestricted one-bit Deutsch average objective:
Hamming-optimal packing followed by optimal target alignment already
attains direct task optimality.

Figure~\ref{fig:deutsch-generalN-reliability} summarizes the resulting
resource scaling.  By Eqs.~\eqref{eq:deutsch-global-pop-general} and
\eqref{eq:deutsch-direct-final-general}, the direct failure is
$1-\overline\Psucc_{N\to2}^{\rm dir}=S_1/2+S_2$. It is therefore
governed by the largest input eigenvalue excluded from $S_0$, namely
$\lambda_{L+1}$, which belongs to the shell of weight
\begin{equation}
 \alpha_N=\min\!\left\{k:\sum_{w=0}^{k}\binom Nw>2^{N-2}\right\}.
 \label{eq:deutsch-direct-exponent-general}
\end{equation}
Hence the direct Deutsch failure is $O(P^{\alpha_N})$, while the
aligned and raw parallel failures both have leading exponent $\lceil
N/4\rceil$, because each purifier acts on $n=N/2$ qubits and, being a majority
vote, Eq.~\eqref{eq:single-target-general}, produces an excited
retained qubit only if at least $\lceil n/2\rceil=\lceil N/4\rceil$ of
its input bits are excited; hence
$p_{N/2\to1}(P)=O(P^{\lceil N/4\rceil})$.  Raw and aligned parallel
packing therefore share the same small-$P$ exponent but differ in
their coefficient and finite-$P$ reliability. Direct and aligned
parallel processing coincide at $N=2$ and $N=6$, whereas $N=8$ is the
first case with a strict exponent advantage for global processing. At
$N=4$, direct processing is already strictly better at finite $P$, but
both failures remain first order, so there is no exponent separation.
The plateaus are discrete shell effects: $\alpha_N$ changes only when
the capacity $2^{N-2}$ crosses a cumulative binomial shell, whereas
the parallel exponent changes only when $N/2$ crosses the next
threshold of the majority vote in
Eq.~\eqref{eq:single-target-general}, where one more excitation is
needed to overturn it.

\subsection{Canonical Hamming-optimal $8\to2$ packing without Fourier equalization}
\label{sec:8to2-passive-no-fourier}
Here ``canonical'' denotes the diagonal Hamming-optimal representative
of Eq.~\eqref{eq:passive-block-state}, in which the ordered
eigenvalues assigned to each target Hamming-weight sector are
distributed in consecutive blocks of $d_E$: the largest ones fill the
first string of the sector, the next ones the second string, and so
on. Other Hamming-optimal representatives may redistribute
equal-weight blocks or create coherences within a degenerate target
sector.  Let
\begin{equation}
 q_k=(1-P)^{8-k}P^k.
\end{equation}
For $P<1/2$, the input eigenvalues decrease with the global Hamming
weight $k$ and occur with multiplicity $\binom{8}{k}$. The Hamming-optimal rearrangement assigns these eigenvalues sequentially to the target
sectors in increasing target Hamming weight $w=0,1,2$. Each sector is
filled to its capacity $\binom{2}{w}2^6$ before the next sector is
populated. This procedure gives the following target-weight
assignment:
\begin{align}
 w=0:\quad& q_0\times1,\ q_1\times8,\ q_2\times28,\ q_3\times27,
 \\
 w=1:\quad& q_3\times29,\ q_4\times70,\ q_5\times29,
 \\
 w=2:\quad& q_5\times27,\ q_6\times28,\ q_7\times8,\ q_8\times1.
 \label{eq:8to2-passive-assignment}
\end{align}
Choose the canonical subdivision of the weight-one sector
\begin{equation}
 \ket{01}:\quad q_3\times29,\ q_4\times35,
 \qquad
 \ket{10}:\quad q_4\times35,\ q_5\times29.
\end{equation}
Define
\begin{align}
 t_0&=q_0+8q_1+28q_2+27q_3,
 \\
 b_1&=29q_3+35q_4,
 \\
 b_2&=35q_4+29q_5,
 \\
 t_2&=27q_5+28q_6+8q_7+q_8.
 \label{eq:8to2-block-values}
\end{align}
Throughout this work, the step of equalizing the one-qubit marginals of the target qubits is implemented by the discrete Fourier matrix within
each fixed-Hamming-weight subspace. We therefore use the terms Fourier
equalization and Fourier-equalized representative. The Fourier matrix
is one convenient member of the broader class of normalized
complex-Hadamard matrices, any of which would produce the same
averaging of the diagonal ancillary blocks \cite{Reda2026}.

Without Fourier equalization, the retained state is diagonal:
\begin{equation}
 \rho_{\mathcal H}
 =
 \operatorname{diag}(t_0,b_1,b_2,t_2)
 \label{eq:8to2-passive-state}
\end{equation}
in the ordered basis $\{\ket{00},\ket{01},\ket{10},\ket{11}\}$, where the first qubit is the data qubit and the second is the Deutsch ancilla. Since
\begin{equation}
 b_1-b_2
 =
 29(q_3-q_5)>0
 \qquad
 (0<P<1/2),
 \label{eq:8to2-block-imbalance}
\end{equation}
the two local excited populations are unequal:
\begin{equation}
 p_D=b_2+t_2,
 \qquad
 p_A=b_1+t_2,
 \qquad
 p_D<p_A.
 \label{eq:8to2-unequal-marginals}
\end{equation}
Their mean nevertheless remains globally Hamming optimal:
\begin{equation}
 \frac{p_D+p_A}{2}
 =
 \frac{b_1+b_2}{2}+t_2
 =:
 p_{\rm glob}.
 \label{eq:8to2-global-pop}
\end{equation}
Explicitly,
\begin{equation}
 p_{\rm glob}(P)
 =
 \frac{P^3}{2}
 \left(
 29-75P+93P^2-63P^3+18P^4
 \right).
 \label{eq:8to2-global-polynomial}
\end{equation}
In the notation of Eq.~\eqref{eq:deutsch-sector-totals-general}, one
has $S_0=t_0$, $S_1=b_1+b_2$, and $S_2=t_2$, so that $p_{\rm glob}$
coincides with the general expression $p_\star^{(8,2)}$ of
Eq.~\eqref{eq:deutsch-global-pop-general}. Thus omitting Fourier
equalization preserves the minimum total Hamming weight but not the
equal-marginal condition.

For the Deutsch circuit,
\begin{equation}
 \Psucc_{\rm c}^{\mathcal H}=t_0+b_1,
 \qquad
 \Psucc_{\rm b}^{\mathcal H}=t_0+t_2,
 \label{eq:passive-raw-class-success}
\end{equation}
and therefore
\begin{equation}
 \overline\Psucc_{\rm D}^{\mathcal H}
 =
 t_0+\frac{b_1+t_2}{2}.
 \label{eq:passive-raw-average}
\end{equation}
The class-resolved expressions are
\begin{equation}
 \Psucc_{\rm c}^{\mathcal H}
 =
 1-35P^4+84P^5-70P^6+20P^7,
 \label{eq:passive-constant-polynomial}
\end{equation}
\begin{equation}
 \Psucc_{\rm b}^{\mathcal H}
 =
 1-29P^3+75P^4-39P^5-43P^6+48P^7-12P^8.
 \label{eq:passive-balanced-polynomial}
\end{equation}
Hence
\begin{align}
 1-\Psucc_{\rm c}^{\mathcal H}
 &=35P^4+O(P^5), \\
 1-\Psucc_{\rm b}^{\mathcal H}
 &=29P^3+O(P^4),
 \label{eq:passive-class-scalings}
\end{align}
and
\begin{equation}
 1-\overline\Psucc_{\rm D}^{\mathcal H}
 =
 \frac{29}{2}P^3-20P^4+O(P^5).
 \label{eq:passive-average-scaling}
\end{equation}
The especially small constant-oracle error reflects the favorable role
assignment: the purer target is used as the data qubit and the more mixed target as the phase-kickback ancilla. Interchanging the two target
labels changes the constant-oracle contribution while leaving the
balanced contribution unchanged. Thus the output of the canonical representative is role dependent.

\subsection{Fourier-equalized global packing}
\label{sec:8to2-fourier}
The Fourier transformation on the weight-one sector maps
\begin{align}
 &\begin{pmatrix}b_1&0\\0&b_2\end{pmatrix}
 \longmapsto
 \begin{pmatrix}s&c\\c&s\end{pmatrix},\nonumber\\
 &s=\frac{b_1+b_2}{2},
 \qquad
 c=\frac{b_1-b_2}{2}.
 \label{eq:8to2-fourier-block}
\end{align}
The resulting state is
\begin{equation}
 \rho_{\rm glob}^{F}
 =
 \begin{pmatrix}
 t_0&0&0&0\\
 0&s&c&0\\
 0&c&s&0\\
 0&0&0&t_2
 \end{pmatrix}.
 \label{eq:8to2-global-state}
\end{equation}
Both local populations now equal
\begin{equation}
 p_D=p_A=s+t_2=p_{\rm glob}.
\end{equation}
Because the pulled-back success operators in
Eqs.~\eqref{eq:deutsch-constant-op} and \eqref{eq:deutsch-balanced-op}
are diagonal, the coherence $c$ does not contribute directly to the
standard one-bit Deutsch success probability. One obtains
\begin{equation}
 \Psucc_{\rm c}^{F}=t_0+s=1-p_{\rm glob},
 \label{eq:global-constant}
\end{equation}
\begin{equation}
 \Psucc_{\rm b}^{F}=t_0+t_2,
 \label{eq:global-balanced}
\end{equation}
and
\begin{equation}
 \overline\Psucc_{\rm D}^{F}
 =
 t_0+\frac{s+t_2}{2}.
 \label{eq:global-raw-average}
\end{equation}
Its polynomial form is
\begin{equation}
 \begin{aligned}
 \overline\Psucc_{\rm D}^{F}
 ={}&1
 -\frac{87}{4}P^3
 +\frac{225}{4}P^4
 -\frac{171}{4}P^5
 \\
 &-\frac{23}{4}P^6
 +\frac{39}{2}P^7
 -6P^8.
 \end{aligned}
 \label{eq:global-raw-polynomial}
\end{equation}
Therefore,
\begin{equation}
 1-\overline\Psucc_{\rm D}^{F}
 =
 \frac{87}{4}P^3+O(P^4).
 \label{eq:global-raw-scaling}
\end{equation}

Before task-specific alignment, the unequal canonical state is better on average than the Fourier-equalized state:
\begin{equation}
 \overline\Psucc_{\rm D}^{\mathcal H}
 -
 \overline\Psucc_{\rm D}^{F}
 =
 \frac{b_1-b_2}{4}
 =
 \frac{c}{2}>0.
 \label{eq:passive-beats-fourier-raw}
\end{equation}
Indeed, Fourier equalization leaves the balanced success unchanged but reduces the constant success from $t_0+b_1$ to $t_0+s$. This explicitly shows that a common one-qubit marginal is not, by itself, the task-optimal way to distribute a fixed amount of purification across qubits with different algorithmic roles.

\subsection{Packing plus target alignment}
\label{sec:8to2-alignment}
Apply $V_\star=\operatorname{CNOT}_{D\to A}$, which exchanges $\ket{10}$ and $\ket{11}$.

\paragraph{Canonical state without Fourier equalization.}
Acting directly on Eq.~\eqref{eq:8to2-passive-state}, the CNOT gives
\begin{equation}
 V_\star\rho_{\mathcal H}V_\star^\dagger
 =
 \operatorname{diag}(t_0,b_1,t_2,b_2).
 \label{eq:passive-cnot-state}
\end{equation}
Thus
\begin{equation}
 \Psucc_{\rm c}^{\mathcal H+{\rm CNOT}}=t_0+b_1,
 \qquad
 \Psucc_{\rm b}^{\mathcal H+{\rm CNOT}}=t_0+b_2,
 \label{eq:passive-cnot-class-success}
\end{equation}
and
\begin{align}
 \overline\Psucc_{\rm D}^{\mathcal H+{\rm CNOT}}
 &=t_0+\frac{b_1+b_2}{2}
 \nonumber\\
 &=t_0+s
 =1-p_{\rm glob}.
 \label{eq:passive-cnot-average}
\end{align}
Therefore, Fourier equalization is not required to attain the direct average optimum.

However, the class-resolved probabilities remain unequal. Since $b_1>b_2$,
\begin{equation}
 \Psucc_{\rm c}^{\mathcal H+{\rm CNOT}}
 >
 \Psucc_{\rm b}^{\mathcal H+{\rm CNOT}},
\end{equation}
and the worst-case success is
\begin{equation}
 \Psucc_{\rm wc}^{\mathcal H+{\rm CNOT}}=t_0+b_2.
 \label{eq:passive-cnot-worst}
\end{equation}

\paragraph{Fourier-equalized state.}
Acting on $\rho_{\rm glob}^{F}$ in
Eq.~\eqref{eq:8to2-global-state}, the same CNOT gives identical diagonal weights in the two promise-success sectors. Consequently,
\begin{equation}
 \Psucc_{\rm c}^{F+\rm CNOT}
 =
 \Psucc_{\rm b}^{F+\rm CNOT}
 =
 \overline\Psucc_{\rm D}^{F+\rm CNOT}
 =
 1-p_{\rm glob}.
 \label{eq:cool-align-success}
\end{equation}
Using Eq.~\eqref{eq:8to2-global-polynomial},
\begin{align}
 \overline\Psucc_{\rm D}^{F+\rm CNOT}
 ={}&1-\frac{P^3}{2}
 \bigl(29-75P+93P^2\nonumber\\
 &\hspace{2.0cm}-63P^3+18P^4\bigr).
 \label{eq:cool-align-polynomial}
\end{align}
For small $P$,
\begin{equation}
 1-\overline\Psucc_{\rm D}^{F+\rm CNOT}
 =
 \frac{29}{2}P^3+O(P^4).
 \label{eq:cool-align-scaling}
\end{equation}
Moreover,
\begin{equation}
 \Psucc_{\rm wc}^{F+\rm CNOT}
 =1-p_{\rm glob}
 >t_0+b_2
 =\Psucc_{\rm wc}^{\mathcal H+{\rm CNOT}}.
 \label{eq:fourier-minimax-improvement}
\end{equation}
Thus Fourier equalization is unnecessary for average-optimal Deutsch performance, but it converts an average-optimal, promise-dependent preparation into an equalizer strategy that is simultaneously average optimal and minimax optimal.

The same alignment also illustrates why algorithmic preprocessing is broader than purification. Before the CNOT, the Fourier-equalized state has coherence $\langle01|\rho_{\rm glob}^{F}|10\rangle=c$ entirely inside the weight-one sector and equal local populations $p_D=p_A=s+t_2$. Since $\ket{10}\mapsto\ket{11}$, after alignment one has
\begin{equation}
 \langle01|V_\star\rho_{\rm glob}^{F}V_\star^\dagger|11\rangle=c,
 \label{eq:deutsch-cross-sector-coherence}
\end{equation}
which is coherence between the weight-one and weight-two sectors. Moreover,
\begin{equation}
 \Delta\langle K_2\rangle
 =\Tr[K_2(V_\star\rho_{\rm glob}^{F}V_\star^\dagger-\rho_{\rm glob}^{F})]
 =s-t_2>0,
 \label{eq:deutsch-alignment-heating}
\end{equation}
where $K_2$ is the two-target excitation operator defined by
Eq.~\eqref{eq:target-excitation} for $M=2$.  The data
population remains $p_D=s+t_2$, whereas the ancilla population
increases to $p_A=2s$. Thus the average-optimal alignment increases the mean Hamming weight of the retained register, destroys the equality of the one-qubit marginals, and
converts within-sector coherence into cross-Hamming-sector coherence.

\subsection{Direct task-optimal $8\to2$ preprocessing}

For $N=8$, one has $d_E=2^{8-2}=64$. The direct task optimum is
\begin{equation}
 \overline\Psucc_{8\to2}^{\rm dir}
 =
 \sum_{j=1}^{64}\lambda_j
 +
 \frac12
 \sum_{j=65}^{192}\lambda_j.
 \label{eq:8to2-direct-spectral}
\end{equation}
The first 64 eigenvalues are the $w=0$ sector of the Hamming-optimal
assignment, and the next 128 eigenvalues are its $w=1$
sector. Therefore,
\begin{equation}
 \overline\Psucc_{8\to2}^{\rm dir}
 =
 t_0+\frac{b_1+b_2}{2}
 =
 1-p_{\rm glob}.
 \label{eq:8to2-direct-equals-align}
\end{equation}
Consequently,
\begin{equation}
 \overline\Psucc_{8\to2}^{\rm dir}
 =
 \overline\Psucc_{\rm D}^{\mathcal H+{\rm CNOT}}
 =
 \overline\Psucc_{\rm D}^{F+\rm CNOT}.
 \label{eq:8to2-zero-gap}
\end{equation}
There is no direct task-adaptation advantage beyond Hamming-optimal packing followed by target alignment for the equal-prior average objective.

The distinction appears only when one also asks for robustness across
the promise classes. Canonical packing plus CNOT is average optimal but
not an equalizer. Fourier equalization plus CNOT attains the same
average while making the constant and balanced success probabilities
equal, and is therefore minimax optimal as well.

This equality is not automatic for arbitrary algorithms. It follows
because the direct Deutsch success spectrum has multiplicities
$1,2,1$, matching the $M=2$ target Hamming multiplicities. Packing creates the correct ordered spectral groups, and the subsequent target
operations orient and, when desired, equalize them within the
algorithmic success sectors.

\subsection{Summary of the preparation hierarchy}
For the $8\to2$ versus $2\times(4\to1)$ comparison, the equal-prior Deutsch averages are summarized in Table~\ref{tab:five-protocols}.
\begin{table*}[t]
\centering
\small
\begin{tabular}{lll}
\toprule
Preparation
& Average success
& Low-$P$ failure
\\
\midrule
Bare
& $1-3P/2+P^2$
& $3P/2+O(P^2)$
\\
Parallel $2\times(4\to1)$
& $1-3p_{\rm par}/2+p_{\rm par}^2$
& $9P^2/2+O(P^3)$
\\
Canonical $8\to2$, no Fourier
& Eq.~\eqref{eq:passive-raw-average}
& $29P^3/2+O(P^4)$
\\
Fourier-equalized $8\to2$, unaligned
& $t_0+(b_1+b_2)/4+t_2/2$
& $87P^3/4+O(P^4)$
\\
Canonical packing plus CNOT
& $1-p_{\rm glob}$
& $29P^3/2+O(P^4)$
\\
Fourier equalization plus CNOT
& $1-p_{\rm glob}$
& $29P^3/2+O(P^4)$
\\
Direct task optimum
& $1-p_{\rm glob}$
& $29P^3/2+O(P^4)$
\\
\bottomrule
\end{tabular}
\caption{One-bit Deutsch average performance for the preparation hierarchy. Here $p_{\rm par}=3P^2-2P^3$, while $p_{\rm glob}$ is given in Eq.~\eqref{eq:8to2-global-polynomial}. The two CNOT-aligned packing protocols and the direct task optimum have the same average success, but only the Fourier-equalized route also equalizes the constant and balanced success probabilities.}
\label{tab:five-protocols}
\end{table*}

The average-success hierarchy is
\begin{align}
 \overline\Psucc_{8\to2}^{\rm dir}
 &=\overline\Psucc_{\rm D}^{\mathcal H+{\rm CNOT}}
 =\overline\Psucc_{\rm D}^{F+\rm CNOT}\nonumber\\
 & > \overline\Psucc_{\rm D}^{\mathcal H}
  > \overline\Psucc_{\rm D}^{F}  > \overline\Psucc_{\rm D}^{\rm par}
 > \overline\Psucc_{\rm D}^{\rm bare}
 \label{eq:five-protocol-ordering}
\end{align}
throughout the interval $0< P< 1/2$ for the canonical
assignments considered here. The first three average-success values
coincide identically, although the corresponding retained states need
not coincide. Every subsequent inequality is strict for
$0<P<1/2$. At $P=0$, all listed preparations reduce to the ideal
retained input $\proj{00}$ and have unit average success; at $P=1/2$,
they all reduce to the maximally mixed retained state $\id_4/4$ and
have average success $1/2$. The Fourier-equalized and non-equalized
CNOT routes differ only in their class-resolved and worst-case
performance.

\paragraph{Reliability.}
For the optimized protocols the average failure equals $p_{\rm glob}$,
so
\begin{equation}
 \Rdec^{\rm dir}=\Rdec^{F+\rm CNOT}
 =3\log_{10}\frac1P-\log_{10}\frac{29}{2}+o(1).
 \label{eq:deutsch-optimal-reliability-asymptotic}
\end{equation}
The raw parallel benchmark instead has slope two,
$\Rdec^{\rm par}=2\log_{10}(1/P)-\log_{10}(9/2)+o(1)$.
Thus global processing gains one additional decimal-reliability unit per
decade of reduction in the original excited-state population.

\subsection{Lessons of the Deutsch case}
The comparison separates four effects. Global spectral packing raises
the failure exponent and outperforms independent purifiers; before
equalization, assigning the purer target to the data role improves the
raw average; target alignment is required for average optimality; and
Fourier equalization, although unnecessary for that average optimum,
turns the aligned preparation into an equalizer and hence a minimax
strategy. Thus equal local marginals and optimal average computation are
distinct requirements. The direct linear-average gap relative to the
complete Hamming-optimal manifold remains zero, as guaranteed generally
by Eq.~\eqref{eq:task-gap-definition}.

\section{Two-bit Deutsch--Jozsa problem}\label{app:deutsch-m3}

This appendix studies the first case in which the multiplicities of
the prior-averaged algorithmic success operator need not match the
target Hamming-weight multiplicities. The algorithm uses two data
qubits and one oracle ancilla \cite{NielsenChuang2010}, so that
$M=3$. We specialize to $N=9$ initial input qubits and compare direct
task-optimal $9\to3$ preprocessing with global packing followed by
target-only alignment. We first derive the success operators of the
phase-oracle model used in Sec.~\ref{sec:class-trivial}, which needs
no oracle ancilla, and then turn to the Boolean oracle with one oracle
ancilla.

\subsection{Phase-oracle model}
\label{sec:dj-phase}
For two data bits, the promised family contains two constant functions
and six balanced functions. Success means measuring $00$ on the data
register for a constant function and any nonzero data string for a
balanced function. There are two natural priors:
\begin{enumerate}
\item the \emph{uniform-function prior}, assigning probability $1/8$ to each of the eight promised functions, and hence class probabilities $1/4$ and $3/4$;
\item the \emph{class-balanced prior}, assigning probability $1/2$ to the constant class and $1/2$ to the balanced class, with a uniform distribution within each class.
\end{enumerate}
In the phase-oracle model the oracle acts on the data register alone,
$O_f^{\rm ph}\ket{x}=(-1)^{f(x)}\ket{x}$, and one run applies
$H^{\otimes2}O_f^{\rm ph}H^{\otimes2}$ and measures the data register. For
two bits every balanced function is affine, $f(x)=s\cdot x\oplus b$
with $s\neq00$ and $b\in\{0,1\}$, and the constant functions are
$f(x)=b$, which corresponds to $s=00$. Since
$H^{\otimes2}\ket{x}=\frac12\sum_z(-1)^{x\cdot z}\ket{z}$, the circuit
maps
\begin{equation}
 \ket{x}\mapsto(-1)^b\ket{x\oplus s}.
 \label{eq:dj-phase-circuit}
\end{equation}
A constant function therefore succeeds if and only if $x=00$, and a
balanced function with string $s$ if and only if $x\oplus s\neq00$, that
is, $x\neq s$. The pulled-back effects are
\begin{equation}
 A_{\rm c}^{\rm ph}=\proj{00},
 \qquad
 A_s^{\rm ph}=\id-\proj{s}\quad(s\neq00).
 \label{eq:dj-phase-effects}
\end{equation}
Each nonzero $s$ corresponds to two balanced functions, with $b=0,1$,
so that both priors are uniform over the three nonzero $s$ within the
balanced class, and
$\frac13\sum_{s\neq00}(\id-\proj{s})=\frac13(2\id+\proj{00})$. The
uniform-function prior and the class-balanced prior then give
\begin{align}
 \overline A_{\rm DJ,\,fun}^{\rm phase}
 &=\frac14\proj{00}+\frac14\left(2\id+\proj{00}\right),
 \\
 \overline A_{\rm DJ,\,class}^{\rm phase}
 &=\frac12\proj{00}+\frac16\left(2\id+\proj{00}\right),
 \label{eq:dj-phase-average}
\end{align}
which simplify to Eq.~\eqref{eq:dj-phase}. Both operators are diagonal with
their largest eigenvalue on $\ket{00}$, so that
Theorem~\ref{thm:trivial-alignment} applies.

\subsection{Boolean oracle with a mixed ancilla}
With a Boolean oracle, the success criteria are the same, and the
oracle ancilla is not measured. Accordingly,
the full three-qubit output effects are
\begin{align}
 \Pi_{\rm c}^{\rm out}
 &=\proj{00}_D\otimes\id_A, \\
 \Pi_{\rm b}^{\rm out}
 &=\left(\id_D-\proj{00}_D\right)\otimes\id_A.
 \label{eq:dj-output-effects}
\end{align}
The identity on the ancilla is retained when these effects are pulled
backward through the complete circuit.

For a prior $\pi$, let
\begin{equation}
 \overline A_\pi
 =
 \sum_f\pi(f)A_f
 \label{eq:m3-prior-operator}
\end{equation}
be the corresponding pulled-back average success operator. To evaluate
Eq.~\eqref{eq:m3-prior-operator}, write every promised function as
$f_{s,b}(z)=s\cdot z\oplus b$, where $s\in\{0,1\}^2$ and
$b\in\{0,1\}$. The choices $s=00$ give the two constant functions,
whereas $s\neq00$ gives the six balanced functions.

The complete circuit $W_{f_{s,b}}$ includes the initial $X$ on the
ancilla and all Hadamard gates. Its action on a computational-basis
input is
\begin{align}
 W_{f_{s,b}}\ket{x}_D\ket{0}_A
 &=(-1)^b\ket{x\oplus s}_D\ket{-}_A, \nonumber \\
 W_{f_{s,b}}\ket{x}_D\ket{1}_A
 &=\ket{x}_D\ket{+}_A.
\end{align}
Indeed, the initial ancillary gates send $\ket{0}_A$ to $\ket{-}_A$
and $\ket{1}_A$ to $\ket{+}_A$. In the first branch, phase kickback
contributes $(-1)^{s\cdot z\oplus b}$, and the final data Hadamards
send $\ket{x}$ to $\ket{x\oplus s}$, up to the global phase
$(-1)^b$. In the second branch, the oracle acts trivially because
$X\ket{+}=\ket{+}$, and the two data-Hadamard layers cancel.

Let $P_{00}=\proj{00}_D$. For balanced functions, averaging uniformly
within the class is equivalent to averaging over the three nonzero
values of $s$, since $b$ affects only a global phase. In the input
branch $\ket{0}_A$, the output data string is $x\oplus s$: if $x=00$
it is always nonzero, whereas if $x\neq00$ it vanishes for exactly one
of the three values of $s$. The averaged success operator in this
branch is therefore $P_{00}+\frac23(\id_4-P_{00})$. In the input branch
$\ket{1}_A$, the data output is $x$, so the success operator is
$\id_4-P_{00}$. Using $A_f=W_f^\dagger\Pi_f^{\rm out}W_f$ as in
Eq.~\eqref{eq:pulled-back-operator}, the class-averaged operators are
thus
\begin{align}
 A_{\rm b}
 &=P_{00}\otimes\proj{0}_A
 +(\id_4-P_{00})\otimes
 \left(\frac23\proj{0}_A+\proj{1}_A\right), \nonumber \\
 A_{\rm c}
 &=P_{00}\otimes\id_A.
\end{align}
Here $\proj{0}_A$ and $\proj{1}_A$ label the input ancilla branches;
the corresponding output states are $\ket{-}_A$ and $\ket{+}_A$.
Consequently,
\begin{align}
 &\overline A_{\rm fun}
 =\frac14A_{\rm c}+\frac34A_{\rm b}
 \nonumber\\
 &=P_{00}\otimes\operatorname{diag}\left(1,\frac14\right)
 +(\id_4-P_{00})\otimes
 \operatorname{diag}\left(\frac12,\frac34\right),
 \\
 &\overline A_{\rm class}
 =\frac12A_{\rm c}+\frac12A_{\rm b}
 \nonumber\\
 &=P_{00}\otimes\operatorname{diag}\left(1,\frac12\right)
 +(\id_4-P_{00})\otimes
 \operatorname{diag}\left(\frac13,\frac12\right).
\end{align}
Since $P_{00}$ and $\id_4-P_{00}$ have ranks one and three,
respectively, the corresponding spectra are
\begin{equation}
 \operatorname{spec}(\overline A_{\rm fun})
 =
 \left\{
 1^{\times1},
 \left(\frac34\right)^{\times3},
 \left(\frac12\right)^{\times3},
 \left(\frac14\right)^{\times1}
 \right\},
 \label{eq:m3-uniform-function-spectrum}
\end{equation}
and
\begin{equation}
 \operatorname{spec}(\overline A_{\rm class})
 =
 \left\{
 1^{\times1},
 \left(\frac12\right)^{\times4},
 \left(\frac13\right)^{\times3}
 \right\}.
 \label{eq:m3-class-balanced-spectrum}
\end{equation}
The first spectrum has multiplicities $1,3,3,1$, matching the
target Hamming-weight multiplicities for three qubits. The
class-balanced spectrum has multiplicities $1,4,3$ and is therefore
incompatible with the Hamming-sector structure of the symmetric representative.

\subsection{Hamming-symmetric global $9\to3$ packing}

Let
\begin{equation}
 q_k=(1-P)^{9-k}P^k,
 \qquad k=0,\ldots,9.
 \label{eq:m3-shell-eigenvalues}
\end{equation}
The Hamming-symmetric output has one probability for every target string of a given weight:
\begin{align}
 t_0&=q_0+9q_1+36q_2+18q_3,
 \\
 t_1&=22q_3+42q_4,
 \\
 t_2&=42q_5+22q_6,
 \\
 t_3&=18q_6+36q_7+9q_8+q_9.
 \label{eq:m3-cooled-string-probabilities}
\end{align}
The spectrum of the retained state is consequently
\begin{equation}
 \operatorname{spec}(\rho_{\rm sym}^{(9,3)})
 =
 \left\{
 t_0^{\times1},
 t_1^{\times3},
 t_2^{\times3},
 t_3^{\times1}
 \right\}.
 \label{eq:m3-Hamming-symmetric-spectrum}
\end{equation}
For $0<P<1/2$, these values are ordered as
\begin{equation}
 t_0>t_1>t_2>t_3.
\end{equation}
A target-only alignment arranges them in decreasing order against the eigenvalues of the relevant prior-averaged success operator.

For the uniform-function prior, Eqs.~\eqref{eq:m3-uniform-function-spectrum} and \eqref{eq:m3-Hamming-symmetric-spectrum} have the same multiplicity pattern. Therefore,
\begin{equation}
 \overline\Psucc_{\rm fun}^{\rm sym+align}
 =
 t_0+\frac94t_1+\frac32t_2+\frac14t_3
 =
 \overline\Psucc_{\rm fun}^{\rm dir}.
 \label{eq:m3-uniform-zero-gap}
\end{equation}
The task-adaptation gap vanishes for a prior uniform over the eight promised functions.

For the class-balanced prior, target alignment gives
\begin{equation}
 \overline\Psucc_{\rm class}^{\rm sym+align}
 =
 t_0
 +\frac12(3t_1+t_2)
 +\frac13(2t_2+t_3).
 \label{eq:m3-class-cooling-alignment}
\end{equation}
The fourth eigenvector receiving algorithmic value $1/2$ must be supplied by one of the three degenerate weight-two populations $t_2$.

\subsection{Direct task-optimal $9\to3$ preprocessing}

For $N=9$ and $M=3$, the discarded subsystem has dimension
$d_E=2^{9-3}=64$. Under the class-balanced prior, the spectral theorem
assigns:
\begin{itemize}
\item the largest $64$ input eigenvalues to the eigenvalue-$1$ direction;
\item the next $4\times64=256$ eigenvalues to the four eigenvalue-$1/2$ directions;
\item the remaining $3\times64=192$ eigenvalues to the three eigenvalue-$1/3$ directions.
\end{itemize}
The first block is the complete weight-zero target sector and has total probability $t_0$. The next three blocks form the complete weight-one target sector and have total probability $3t_1$. The fourth block required by the eigenvalue-$1/2$ eigenspace is the largest $64$-dimensional portion of the weight-two sector of the Hamming-optimal assignment. It consists entirely of shell-five eigenvalues and has probability
\begin{equation}
 U=64q_5.
 \label{eq:m3-promoted-block}
\end{equation}
Therefore,
\begin{equation}
 \overline\Psucc_{\rm class}^{\rm dir}
 =
 t_0
 +\frac12(3t_1+U)
 +\frac13(3t_2+t_3-U).
 \label{eq:m3-direct-optimum}
\end{equation}

\subsection{Strict gap relative to Hamming-symmetric packing}

Subtracting Eq.~\eqref{eq:m3-class-cooling-alignment} from Eq.~\eqref{eq:m3-direct-optimum} gives
\begin{align}
 \Delta_{\rm sym}^{\rm DJ}
 &=
 \overline\Psucc_{\rm class}^{\rm dir}
 -
 \overline\Psucc_{\rm class}^{\rm sym+align}
 \nonumber\\
 &=
 \left(\frac12-\frac13\right)(U-t_2).
 \label{eq:m3-gap-intermediate}
\end{align}
Since
\begin{equation}
 U-t_2
 =
 64q_5-(42q_5+22q_6)
 =
 22(q_5-q_6),
\end{equation}
we obtain 
\begin{equation}
 \Delta_{\rm sym}^{\rm DJ}(P)
 =
 \frac{11}{3}(q_5-q_6)
 =
 \frac{11}{3}P^5(1-P)^3(1-2P)>0
 \label{eq:m3-strict-gap}
\end{equation}
for every $0<P<1/2$.

Thus direct task optimization strictly outperforms Hamming-symmetric global packing followed by the best target-only alignment for the class-balanced prior. The gap is caused by a multiplicity mismatch: Hamming-symmetric packing forces the three weight-two blocks to have equal probability $t_2$, whereas the direct task optimizer assigns the particularly large block $U=64q_5$ to the fourth algorithmic eigendirection of value $1/2$.

\subsection{Small-$P$ behavior and numerical size}

The class-balanced packing-plus-alignment failure has the expansion
\begin{align}
 1-\overline\Psucc_{\rm class}^{\rm sym+align}
 ={}&
 33P^3-135P^4+257P^5
 \nonumber\\
 &-\frac{857}{3}P^6+194P^7+O(P^8),
 \label{eq:m3-cooling-expansion}
\end{align}
whereas the direct-task failure is
\begin{align}
 1-\overline\Psucc_{\rm class}^{\rm dir}
 ={}&
 33P^3-135P^4+\frac{760}{3}P^5
 \nonumber\\
 &-\frac{802}{3}P^6+161P^7+O(P^8).
 \label{eq:m3-direct-expansion}
\end{align}
The leading failure exponent remains three for both strategies. The strict direct advantage begins at fifth order:
\begin{equation}
 \Delta_{\rm sym}^{\rm DJ}
 =
 \frac{11}{3}P^5+O(P^6).
 \label{eq:m3-gap-expansion}
\end{equation}
Consequently, the decimal-reliability difference behaves as
\begin{equation}
 \Rdec^{\rm dir}-\Rdec^{\rm sym+align}
 =
 \frac{P^2}{9\ln10}+O(P^3).
 \label{eq:m3-reliability-gap}
\end{equation}
The gap is therefore strict for every $0<P<1/2$ but vanishes in the limit $P\to0$.

Representative values are shown in Table~\ref{tab:m3-numerics}.
\begin{table}[t]
\centering
\small
\begin{tabular}{cccc}
\toprule
$P$
& $\overline\Psucc_{\rm class}^{\rm sym+align}$
& $\overline\Psucc_{\rm class}^{\rm dir}$
& $\Delta_{\rm sym}^{\rm DJ}$
\\
\midrule
$0.05$ & $0.99664275$ & $0.99664364$ & $8.84\times10^{-7}$ \\
$0.10$ & $0.97819701$ & $0.97821840$ & $2.14\times10^{-5}$ \\
$0.20$ & $0.88574720$ & $0.88610765$ & $3.60\times10^{-4}$ \\
$0.30$ & $0.74853712$ & $0.74975957$ & $1.22\times10^{-3}$ \\
$0.40$ & $0.61087317$ & $0.61249519$ & $1.62\times10^{-3}$ \\
\bottomrule
\end{tabular}
\caption{Class-balanced two-bit Deutsch--Jozsa success for Hamming-symmetric $9\to3$ packing followed by target alignment and for direct task-optimal preprocessing.}
\label{tab:m3-numerics}
\end{table}

\subsection{Comparison with the complete Hamming-optimal manifold}

The strict gap in Eq.~\eqref{eq:m3-strict-gap} is relative to the Hamming-symmetric representative. It does not imply a gap relative to every Hamming-weight-minimizing unitary.

Within the Hamming-weight sectors, choose an asymmetric diagonal representative whose eight target-block probabilities are the consecutive spectral chunks
\begin{align}
 g_0&=t_0,
 \\
 g_1&=64q_3,
 \\
 g_2&=2q_3+62q_4,
 \\
 g_3&=64q_4,
 \\
 g_4&=64q_5,
 \\
 g_5&=62q_5+2q_6,
 \\
 g_6&=64q_6,
 \\
 g_7&=t_3.
 \label{eq:m3-asymmetric-passive-blocks}
\end{align}
Each $g_k$ is a sum of $64$ consecutive ordered input eigenvalues,
and the blocks are assigned to the target strings in order of
increasing Hamming weight: $g_0$ to the weight-zero string,
$g_1,g_2,g_3$ to the three weight-one strings, $g_4,g_5,g_6$ to the
three weight-two strings, and $g_7$ to the weight-three string. Every
target sector therefore receives the same set of eigenvalues
as in the Hamming-symmetric representative, only distributed
differently among its strings:
\begin{align}
 g_1+g_2+g_3&=66q_3+126q_4=3t_1, \\
 g_4+g_5+g_6&=126q_5+66q_6=3t_2.
 \label{eq:m3-asymmetric-sector-totals}
\end{align}
The representative thus has the same sector totals and hence
the same minimum total Hamming weight, but it does not have equal
one-qubit marginals. A target-only unitary can align $g_0$ with the
eigenvalue-$1$ direction, $g_1,g_2,g_3,g_4$ with the four
eigenvalue-$1/2$ directions, and $g_5,g_6,g_7$ with the three
eigenvalue-$1/3$ directions. Since
\begin{align}
 g_1+g_2+g_3+g_4&=3t_1+U, \\
 g_5+g_6+g_7&=62q_5+66q_6+t_3=3t_2+t_3-U,
\end{align}
with $U=64q_5$, the resulting success
$g_0+\frac12(g_1+\cdots+g_4)+\frac13(g_5+g_6+g_7)$ coincides with
Eq.~\eqref{eq:m3-direct-optimum}. This is no accident: the blocks
$g_0,\ldots,g_7$ are precisely the packed blocks
$\Lambda_1,\ldots,\Lambda_8$ of Eq.~\eqref{eq:compressed-blocks}, so
this construction is an explicit instance of
Theorem~\ref{thm:factorization}.

Therefore,
\begin{align}
 \overline\Psucc_{\rm class}^{\rm dir}
 &>\overline\Psucc_{\rm class}^{\rm sym+align}, \\
 \overline\Psucc_{\rm class}^{\rm dir}
 &=\overline\Psucc_{\rm class}^{{\rm best}\ \mathcal H{\rm +align}}.
 \label{eq:m3-refined-conclusion}
\end{align}
The loss is caused by imposing a common one-qubit marginal, not by minimizing the total Hamming weight itself.

\subsection{Lessons of the three-target example}
The $9\to3$ Deutsch--Jozsa example shows that compatibility depends on
both the prior and the allowed representative class. The symmetric
representative is compatible with the uniform-function prior but not
with the class-balanced prior, whose multiplicities are $1,4,3$.
The resulting restriction changes a fifth-order coefficient, not the
leading cubic exponent. The asymmetric construction above confirms the
general factorization theorem: the complete Hamming-optimal manifold
still reaches the direct linear-average optimum.

\section{Bernstein--Vazirani problem}
\label{app:bv-9-3}
This is the Deutsch--Jozsa circuit restricted to linear Boolean
functions~\cite{CleveEtAl1998}. For $n$ data bits the promised
functions are
\begin{equation}
 f_s(x)=s\cdot x\pmod 2,
 \qquad s\in\{0,1\}^{n},
\end{equation}
and success means measuring the hidden string $s$ on the data
register. We first derive the success operators for a phase oracle and
for a Boolean oracle with a mixed oracle ancilla, which are used in
Secs.~\ref{sec:class-trivial} and \ref{sec:class-bounded}, and then
study the case $n=2$ with a $9\to3$ resource.

\subsection{Phase oracle}
\label{sec:bv-phase}
The phase oracle acts on the data register alone,
$O_s^{\rm ph}\ket{x}=(-1)^{s\cdot x}\ket{x}$, and one run applies
$H^{\otimes n}O_s^{\rm ph}H^{\otimes n}$ and measures the data
register. Since $H^{\otimes n}\ket{x}=2^{-n/2}\sum_z(-1)^{x\cdot
z}\ket{z}$, the circuit maps
\begin{equation}
 \ket{x}\mapsto\ket{x\oplus s}.
\end{equation}
The outcome equals $s$ if and only if $x=0$, so that every hidden
string has the same pulled-back effect,
\begin{equation}
 A_s^{\rm ph}=\proj{0}^{\otimes n},
 \label{eq:bv-phase-effect}
\end{equation}
and Eq.~\eqref{eq:bv-phase} holds for every prior.

\subsection{Boolean oracle with a mixed ancilla}
\label{sec:bv-boolean-n}
With one oracle ancilla $A$, the standard reversible oracle acts as
\begin{equation}
 O_s\ket{x}_D\ket{y}_A
 =\ket{x}_D\ket{y\oplus s\cdot x}_A.
 \label{eq:bv9-reversible-oracle}
\end{equation}
Include the fixed $X$ and Hadamard gates preparing the ancilla in the
algorithmic circuit, and consider a computational data input
$\ket{x}_D$. The input branch $\ket{0}_A$ is mapped to $\ket{-}_A$ and
gives the phase kickback $(-1)^{s\cdot z}$; after the final data
Hadamards it returns $\ket{x\oplus s}_D$. The input branch $\ket{1}_A$
is mapped to $\ket{+}_A$, on which the oracle acts trivially, so the
two data-Hadamard layers cancel and the branch returns $\ket{x}_D$
independently of $s$. This is the same branch structure used for
Deutsch--Jozsa in Appendix~\ref{app:deutsch-m3}. Only the data register
is measured, so the output effect is
\begin{equation}
 \Pi_s^{\rm out}=\proj{s}_D\otimes\id_A.
 \label{eq:bv9-output-effect}
\end{equation}
In the first branch the output equals $s$ if and only if $x=0$; in the
second branch it equals $s$ if and only if $x=s$. With
$P_0=\proj{0}^{\otimes n}_D$, the pulled-back effects are therefore
\begin{equation}
 A_s=P_0\otimes\proj{0}_A+\proj{s}_D\otimes\proj{1}_A,
 \label{eq:bv-n-effect}
\end{equation}
which for the zero string reduces to $A_0=P_0\otimes\id_A$. The
$2^n$ effects share the correct-branch component
$P_0\otimes\proj{0}_A$ but differ in the incorrect-branch
component. For the uniform prior,
$2^{-n}\sum_s\proj{s}_D=2^{-n}\id_D$, which gives
Eq.~\eqref{eq:bv-n-average} with the spectrum of
Eq.~\eqref{eq:main-bv-spectrum-n}. The incorrect ancillary branch is
thus not worthless: it reproduces the data input, which is a correct
random guess with probability $2^{-n}$.

\subsection{Two data bits and a $9\to3$ resource}
For $n=2$, with $P_{00}=\proj{00}_D$, the average of
Eq.~\eqref{eq:bv-n-average} becomes
\begin{equation}
 \overline A_{\rm BV}
 =P_{00}\otimes\proj{0}_A
 +\frac14\,\id_D\otimes\proj{1}_A,
 \label{eq:bv9-average-operator}
\end{equation}
with spectrum $\{1,(1/4)^{\times4},0^{\times3}\}$.
The multiplicity pattern $1,4,3$ coincides with that of the
class-balanced Deutsch--Jozsa operator in
Eq.~\eqref{eq:m3-class-balanced-spectrum}, but here it arises for a
uniform prior. We compare bare initialization, three parallel $3\to1$
purifiers, the Hamming-symmetric $9\to3$ representative without and
with alignment, and unrestricted direct preprocessing. This is the
example used in Sec.~\ref{sec:representative-restrictions} to separate
the gain due to alignment from the loss due to the representative
restriction; it uses the same $9\to3$ resource, and hence the same
string populations, as Appendix~\ref{app:deutsch-m3}.

\subsection{Bare and parallel preparations}
For the bare input $\tau_P^{\otimes3}$ the all-zero string has
population $(1-P)^3$ and the incorrect ancillary branch has total
population $P$, so
\begin{equation}
 \overline\Psucc_{\rm BV}^{\rm bare}
 =(1-P)^3+\frac{P}{4}.
 \label{eq:bv9-bare}
\end{equation}
Hence
\begin{equation}
 1-\overline\Psucc_{\rm BV}^{\rm bare}
 =\frac{11}{4}P-3P^2+O(P^3).
 \label{eq:bv9-bare-scaling}
\end{equation}
For three independent $3\to1$ purifiers \cite{Oftelie2024}, let
$p_3=3P^2-2P^3$. Then
\begin{equation}
 \overline\Psucc_{\rm BV}^{\rm par}
 =(1-p_3)^3+\frac{p_3}{4},
 \label{eq:bv9-parallel}
\end{equation}
and
\begin{equation}
 1-\overline\Psucc_{\rm BV}^{\rm par}
 =\frac{33}{4}P^2-\frac{11}{2}P^3+O(P^4).
 \label{eq:bv9-parallel-scaling}
\end{equation}

\subsection{Direct task-optimal $9\to3$ preprocessing}
For $N=9$ and $M=3$, the discarded subsystem has dimension
$d_E=2^{9-3}=64$. Write
\begin{equation}
 q_w=(1-P)^{9-w}P^w.
\end{equation}
The first five packed blocks are
\begin{align}
 \Lambda_1&=q_0+9q_1+36q_2+18q_3,
 \\
 \Lambda_2&=64q_3,\qquad
 \Lambda_3=2q_3+62q_4,
 \\
 \Lambda_4&=64q_4,\qquad
 \Lambda_5=64q_5.
 \label{eq:bv9-lambdas}
\end{align}
The spectral theorem assigns $\Lambda_1$ to the value-one direction and
$\Lambda_2,\ldots,\Lambda_5$ to the four value-$1/4$ directions. The input resource is the same $9\to3$ resource as in the
Deutsch--Jozsa example, so we use the Hamming-symmetric string
populations of Eq.~\eqref{eq:m3-cooled-string-probabilities},
\begin{align}
& t_0=q_0+9q_1+36q_2+18q_3,  \\& 
 t_1=22q_3+42q_4,  \\& 
 t_2=42q_5+22q_6,
 \label{eq:bv9-t-recall}
\end{align}
which depend only on the resource and not on the algorithm. Since
$\Lambda_1=t_0$ and $\Lambda_2+\Lambda_3+\Lambda_4=66q_3+126q_4=3t_1$,
\begin{equation}
 \overline\Psucc_{\rm BV}^{\rm dir}
 =t_0+\frac14\left(3t_1+U\right),
 \qquad U=64q_5.
 \label{eq:bv9-direct}
\end{equation}
Its small-$P$ failure is
\begin{equation}
 1-\overline\Psucc_{\rm BV}^{\rm dir}
 =\frac{99}{2}P^3-\frac{405}{2}P^4+380P^5+O(P^6).
 \label{eq:bv9-direct-scaling}
\end{equation}
By Theorem~\ref{thm:factorization}, the same value is attained by a
suitable Hamming-optimal representative followed by target alignment;
an explicit one is given in Sec.~\ref{sec:bv9-complete-manifold}.

\subsection{Hamming-symmetric $9\to3$ packing without alignment}
It is useful to separate the effect of symmetric spectral packing from
that of the subsequent task-dependent alignment. Feed the
Hamming-symmetric representative directly into the standard
Bernstein--Vazirani circuit, with the two data qubits and the oracle
ancilla kept in their standard roles. The uniform-prior operator
$\overline A_{\rm BV}$ in Eq.~\eqref{eq:bv9-average-operator} is
diagonal in the computational basis, so that the within-sector Fourier
coherences do not contribute, and the diagonal populations of this
representative depend only on the Hamming weight of the string. Because only these diagonal populations contribute and they depend only
on total Hamming weight, relabeling the retained qubits does not change
this unaligned average success.

The value-one direction $\ket{000}$ carries population $t_0$. The four
value-$1/4$ directions with ancillary bit one are
$\ket{001},\ket{011},\ket{101},\ket{111}$, with populations
$t_1,t_2,t_2,t_3$, respectively. Therefore
\begin{equation}
 \overline\Psucc_{\rm BV}^{\rm sym}
 =t_0+\frac14\left(t_1+2t_2+t_3\right).
 \label{eq:bv9-sym-unaligned}
\end{equation}
In polynomial form,
\begin{align}
 \overline\Psucc_{\rm BV}^{\rm sym}
 ={}&1-\frac{121}{2}P^3+\frac{495}{2}P^4-435P^5
 \nonumber\\
 &+\frac{813}{2}P^6-204P^7+\frac{189}{4}P^8-\frac52P^9,
 \label{eq:bv9-sym-unaligned-polynomial}
\end{align}
so that
\begin{equation}
 1-\overline\Psucc_{\rm BV}^{\rm sym}
 =\frac{121}{2}P^3-\frac{495}{2}P^4+435P^5+O(P^6).
 \label{eq:bv9-sym-unaligned-scaling}
\end{equation}

The best target-only alignment improves this value by
\begin{align}
 \Delta_{\rm align}^{\rm BV}
 &\equiv
 \overline\Psucc_{\rm BV}^{\rm sym+align}
 -\overline\Psucc_{\rm BV}^{\rm sym}
 \nonumber\\
 &=\frac14\left(2t_1-t_2-t_3\right)>0,
 \label{eq:bv9-alignment-gain}
\end{align}
for $0<P<1/2$, since $t_1>t_2>t_3$. Its low-$P$ expansion is
\begin{equation}
 \Delta_{\rm align}^{\rm BV}
 =11P^3-45P^4+\frac{99}{2}P^5+O(P^6).
 \label{eq:bv9-alignment-gain-scaling}
\end{equation}
Thus alignment changes the leading cubic failure coefficient from
$121/2$ to $99/2$. This is a leading-order effect, unlike the further
direct advantage over the aligned Hamming-symmetric representative,
which begins at order $P^5$.
\begin{table*}[t]
\centering
\small
\begin{tabular}{cccccc}
\toprule
$P$
& $\overline\Psucc_{\rm BV}^{\rm sym}$
& $\overline\Psucc_{\rm BV}^{\rm sym+align}$
& $\overline\Psucc_{\rm BV}^{\rm dir}$
& $\Delta_{\rm align}^{\rm BV}$
& $\Delta_{\rm sym}^{\rm BV}$
\\
\midrule
$0.05$ & $0.99385463$ & $0.99496413$ & $0.99496545$ & $1.11\times10^{-3}$ & $1.33\times10^{-6}$ \\
$0.10$ & $0.96028657$ & $0.96729552$ & $0.96732760$ & $7.01\times10^{-3}$ & $3.21\times10^{-5}$ \\
$0.20$ & $0.79632448$ & $0.82862080$ & $0.82916147$ & $3.23\times10^{-2}$ & $5.41\times10^{-4}$ \\
$0.30$ & $0.56897457$ & $0.62280568$ & $0.62463936$ & $5.38\times10^{-2}$ & $1.83\times10^{-3}$ \\
$0.40$ & $0.37070080$ & $0.41630976$ & $0.41874278$ & $4.56\times10^{-2}$ & $2.43\times10^{-3}$ \\
\bottomrule
\end{tabular}
\caption{Uniform-prior two-bit Bernstein--Vazirani success for the
Hamming-symmetric $9\to3$ representative without alignment, the same
representative followed by optimal target alignment, and direct
task-optimal preprocessing. Here
$\Delta_{\rm align}^{\rm BV}=\overline\Psucc_{\rm BV}^{\rm sym+align}-\overline\Psucc_{\rm BV}^{\rm sym}$
and
$\Delta_{\rm sym}^{\rm BV}=\overline\Psucc_{\rm BV}^{\rm dir}-\overline\Psucc_{\rm BV}^{\rm sym+align}$.
Alignment supplies the dominant improvement, already at order $P^3$;
the remaining restriction-induced gap begins at order $P^5$.}
\label{tab:bv9-numerics}
\end{table*}

\subsection{Hamming-symmetric $9\to3$ packing followed by alignment}
The target Hamming-weight sectors have capacities
\begin{equation}
 64,\qquad192,\qquad192,\qquad64,
\end{equation}
and the Hamming-symmetric string populations are those of
Eq.~\eqref{eq:m3-cooled-string-probabilities}. The best target alignment assigns $t_0$ to the value-one direction and
the four largest remaining eigenvalues, $t_1^{\times3}$ and one copy of
$t_2$, to the four value-$1/4$ directions:
\begin{equation}
 \overline\Psucc_{\rm BV}^{\rm sym+align}
 =t_0+\frac14\left(3t_1+t_2\right).
 \label{eq:bv9-equalT}
\end{equation}
Its small-$P$ failure is
\begin{equation}
 1-\overline\Psucc_{\rm BV}^{\rm sym+align}
 =\frac{99}{2}P^3-\frac{405}{2}P^4+\frac{771}{2}P^5+O(P^6).
 \label{eq:bv9-equalT-scaling}
\end{equation}
The restriction-induced gap is
\begin{align}
 \Delta_{\rm sym}^{\rm BV}
 &=\overline\Psucc_{\rm BV}^{\rm dir}
 -\overline\Psucc_{\rm BV}^{\rm sym+align}\nonumber\\
 &=\frac14(U-t_2)
 =\frac{11}{2}(q_5-q_6)\nonumber\\
 &=
 \frac{11}{2}P^5(1-P)^3(1-2P)
 >0
 \label{eq:bv9-equalT-gap}
\end{align}
for $0<P<1/2$. Both strategies have the same cubic and quartic failure
coefficients; the direct advantage begins at fifth order,
$\Delta_{\rm sym}^{\rm BV}=\frac{11}{2}P^5+O(P^6)$, and the
decimal-reliability difference is
\begin{equation}
 \Rdec^{\rm dir}-\Rdec^{\rm sym+align}
 =\frac{P^2}{9\ln10}+O(P^3).
 \label{eq:bv9-reliability-gap}
\end{equation}
This leading reliability difference coincides with the one found for
class-balanced Deutsch--Jozsa, Eq.~\eqref{eq:m3-reliability-gap},
although the success gaps themselves differ by a factor $3/2$. The
reason is that $\Delta\Rdec\simeq\Delta/[(1-\overline\Psucc)\ln10]$
at leading order, and the ratio of gap to failure is the same in both
examples.

Representative values are listed in Table~\ref{tab:bv9-numerics}. The
unaligned column makes clear that most of the finite-$P$ improvement of
the direct strategy over the raw symmetric preparation is supplied by
target alignment, rather than by abandoning the symmetric
representative.

The two gains have different mechanisms. Alignment first places all
three large weight-one populations $t_1$ in value-$1/4$
eigendirections, replacing the raw assignment $t_1,t_2,t_2,t_3$ by
$t_1,t_1,t_1,t_2$. Direct preprocessing then improves only the fourth
of these directions. Since the success spectrum has four
eigendirections of value $1/4$, one more than the number of
weight-one target strings, direct preprocessing supplies the fourth
with the largest available next block, $U=64q_5$, whereas
Hamming-symmetric packing can offer only the diluted weight-two
population $t_2=42q_5+22q_6$.

\subsection{Complete Hamming-optimal manifold and reliability comparison}
  \label{sec:bv9-complete-manifold}
The positive gap in Eq.~\eqref{eq:bv9-equalT-gap} is only relative to
the Hamming-symmetric representative. The consecutive target-block
populations $g_0,\ldots,g_7$ of
Eq.~\eqref{eq:m3-asymmetric-passive-blocks} form an asymmetric
Hamming-optimal representative. Aligning $g_0$ with the value-one
direction and $g_1,\ldots,g_4$ with the four value-$1/4$ directions
reproduces Eq.~\eqref{eq:bv9-direct}, and hence
\begin{equation}
 \overline\Psucc_{\rm BV}^{\rm dir}
 >\overline\Psucc_{\rm BV}^{\rm sym+align},
 \qquad
 \overline\Psucc_{\rm BV}^{\rm dir}
 =\overline\Psucc_{\rm BV}^{{\rm best}\ \mathcal H{\rm +align}}.
 \label{eq:bv9-refined-conclusion}
\end{equation}
Thus the loss comes from imposing equal one-qubit marginals, not from
Hamming-weight minimization. Figure~\ref{fig:bv9-reliability} compares
the decimal reliabilities and displays the first-, second-, and
third-order suppression obtained by bare, parallel, and global
preprocessing.

\section{Simon's algorithm with mixed registers}
\label{app:simon}
This appendix derives the success operator of Simon's
algorithm~\cite{Simon1997} for arbitrary inputs, the aligned
optimum for identical input qubits, and the entropy threshold quoted
in Sec.~\ref{sec:simon-main}.
\subsection{Pulled-back success operators}
Let $D$ denote the $n$ data qubits and $A$ the $n$ ancilla qubits. The
promised functions $f:\{0,1\}^n\to\{0,1\}^n$ are two-to-one with a
hidden period: there is a string $s\neq0$ such that $f(u)=f(u')$ if
and only if $u'\in\{u,u\oplus s\}$. The oracle writes the value of $f$
into the ancilla register,
\begin{equation}
 O_f\ket{u}_D\ket{y}_A=\ket{u}_D\ket{y\oplus f(u)}_A.
 \label{eq:simon-oracle}
\end{equation}
One run of the algorithm applies Hadamard gates to the data register
before and after the oracle,
\begin{equation}
 W_f=(H^{\otimes n}\otimes\id_A)\,O_f\,(H^{\otimes n}\otimes\id_A),
\end{equation}
and then measures the data register in the computational basis. In
the ideal algorithm every outcome $z$ satisfies $z\cdot s=0$, and each
such outcome provides one linear equation for the hidden string. We
therefore call an outcome consistent if $z\cdot s=0$, and take as the
output effect of a run the projector onto the consistent data strings,
\begin{equation}
 \Pi_s^{\rm out}
 =\sum_{z:\,z\cdot s=0}\proj{z}_D\otimes\id_A .
\end{equation}
The ancilla register is not measured, and therefore carries the
identity. This projector can be written compactly in terms of the
operator
\begin{equation}
 Z^s=\bigotimes_{k=1}^{n}Z^{s_k},
\end{equation}
which applies a Pauli $Z$ to each data qubit with $s_k=1$ and the
identity to the others. Since $Z\ket{b}=(-1)^b\ket{b}$ for a single
qubit, $Z^s$ is diagonal in the computational basis,
\begin{equation}
 Z^s\ket{z}=\prod_{k:\,s_k=1}(-1)^{z_k}\ket{z}=(-1)^{z\cdot s}\ket{z},
\end{equation}
with eigenvalue $+1$ on the consistent strings and $-1$ on the others.
Consequently,
\begin{equation}
 \frac{\id_D+Z^s}{2}
 =\sum_z\frac{1+(-1)^{z\cdot s}}{2}\proj{z}_D
 =\sum_{z:\,z\cdot s=0}\proj{z}_D,
\end{equation}
so that
\begin{equation}
 \Pi_s^{\rm out}=\frac{\id_D+Z^s}{2}\otimes\id_A .
\end{equation}
The compact form is convenient because the Hadamard gates map $Z^s$ to
the bit-flip operator $X^s=\bigotimes_kX^{s_k}$, which commutes with
the oracle by virtue of the promise, as shown next.

Since $H^{\otimes n}Z^sH^{\otimes n}=X^s$ with
$X^s=\bigotimes_kX^{s_k}$,
\begin{align}
&A_s
 =W_f^\dagger\Pi_s^{\rm out}W_f
 \nonumber\\
 &=(H^{\otimes n}\otimes\id_A)\,
 O_f^\dagger\Bigl(\frac{\id_D+X^s}{2}\otimes\id_A\Bigr)
 O_f\,(H^{\otimes n}\otimes\id_A).
\end{align}
The promise $f(u\oplus s)=f(u)$ implies that $O_f$ commutes with
$X^s\otimes\id_A$:
\begin{align}
 O_f(X^s\otimes\id_A)\ket{u}\ket{y}
 &=\ket{u\oplus s}\ket{y\oplus f(u\oplus s)}
 \nonumber\\&
 =(X^s\otimes\id_A)O_f\ket{u}\ket{y}.
\end{align}
Therefore the oracle drops out, and
\begin{equation}
 A_s
 =\frac{\id_D+Z^s}{2}\otimes\id_A
 =\sum_{x:\,x\cdot s=0}\proj{x}_D\otimes\id_A.
 \label{eq:simon-effect}
\end{equation}
Remarkably, $A_s$ coincides with the output effect itself: the circuit
commutes with $\Pi_s^{\rm out}$, so that the parity $x\cdot s$ of the
data input is conserved, and a run is consistent exactly when its data
input is.  The effect depends on the function only through its hidden
string, is diagonal in the computational basis, and acts trivially on
the ancilla register. Hence the probability of the consistency event
$z\cdot s=0$ depends only on the reduced data state. This does not
imply that the complete output distribution is independent of coherent
ancilla or data--ancilla structure.

All effects $A_s$ are diagonal in the computational basis, so their
uniform-prior average is diagonal as well, and the coefficient of
$\proj{x}_D$ is the fraction of nonzero hidden strings for which $x$
is consistent. The clean string $x=0$ is consistent with all of
them. For $x\neq0$, flipping a bit of $s$ at a position where $x_k=1$
changes the parity $x\cdot s$, so that exactly half of all $2^n$
strings satisfy $x\cdot s=0$; excluding $s=0$, this leaves $2^{n-1}-1$
of the $2^n-1$ nonzero hidden strings. Hence
\begin{equation}
 \overline A_{\rm S}
 =\bigl[P_0+c_n(\id_D-P_0)\bigr]\otimes\id_A,
 \qquad
 c_n=\frac{2^{n-1}-1}{2^n-1},
 \label{eq:simon-average}
\end{equation}
with $P_0=\proj{0}^{\otimes n}_D$ and spectrum
\begin{equation}
 \operatorname{spec}(\overline A_{\rm S})
 =\left\{1^{\times2^n},\;c_n^{\times(2^{2n}-2^n)}\right\}.
 \label{eq:simon-spectrum}
\end{equation}
Equivalently,
\begin{equation}
  \overline A_{\rm S}=c_n\id+(1-c_n)P_0\otimes\id_A,
\end{equation}
where $P_0\otimes\id_A$ is a projector of rank $2^n$ and
$1-c_n=2^{n-1}/(2^n-1)$.

\subsection{Bare and aligned values for $N=M=2n$}
\label{sec:simon-values}
For the input $\tau_P^{\otimes2n}$ the data register is clean with
probability $(1-P)^n$, which gives the bare failure of
Eq.~\eqref{eq:main-simon-bare}. By Theorem~\ref{thm:task-spectral} with
$d_E=1$, the optimum assigns the $2^n$ largest input eigenvalues to the
eigenvalue-one eigenspace, which gives the first line of
Eq.~\eqref{eq:main-simon-aligned}. It is attained by any permutation of
the computational basis that maps the $2^n$ strings of lowest Hamming
weight of the $2n$-qubit register onto the strings
$\ket{0}^{\otimes n}_D\ket{y}_A$. This permutation does not depend on
$P$. Because no qubit is discarded, the Hamming-optimal packing is
trivial, and the whole improvement is an alignment gain,
\begin{equation}
 \Delta_{\rm align}^{\rm S}
 =(1-c_n)\Bigl[\sum_{\ell=1}^{2^n}\lambda_\ell-(1-P)^n\Bigr].
 \label{eq:simon-gain}
\end{equation}

\subsection{Outcome distribution}
\label{sec:simon-distribution}
The effect $A_s$ records only whether the outcome is consistent with
the hidden string. For inputs in the computational basis the complete
outcome distribution can be obtained as well. For the input
$\ket{x}_D\ket{y}_A$, the state after the circuit $W_f$ is
\begin{equation}
 W_f\ket{x}\ket{y}
 =\frac{1}{2^n}\sum_{z,u}(-1)^{(x\oplus z)\cdot u}\ket{z}\ket{y\oplus f(u)}.
\end{equation}
The two preimages $u$ and $u\oplus s$ for each output value of $f$ contribute
to the same ancillary state, with total amplitude
$2^{-n}(-1)^{(x\oplus z)\cdot u}[1+(-1)^{(x\oplus z)\cdot s}]$. Summing the
squared amplitudes over the $2^{n-1}$ values of $f$ gives
\begin{equation}
 \Pr[z\,|\,x,y]
 =\begin{cases}
 2^{-(n-1)}, & z\cdot s=x\cdot s,\\
 0, & \text{otherwise},
 \end{cases}
 \label{eq:simon-distribution}
\end{equation}
independently of $y$ and of the function $f$ with hidden string
$s$. For an input $\rho$ that is diagonal in the computational basis,
let
\begin{equation}
 r(x)=\sum_y\bra{x,y}\rho\ket{x,y}
 \label{eq:simon-data-marginal}
\end{equation}
be the probability of finding the data string $x$ in the prepared
input. By Eq.~\eqref{eq:simon-distribution}, each component
$\ket{x}\ket{y}$ yields an outcome uniformly distributed over the
strings $z$ with $z\cdot s=x\cdot s$. Consequently, one run returns a
uniformly distributed element of the solution space
$\{z:z\cdot s=0\}$ with probability $1-\epsilon_s$, as in the
ideal algorithm, and a uniformly distributed inconsistent string with
probability
\begin{equation}
 \epsilon_s=\sum_{x:\,x\cdot s=1}r(x).
 \label{eq:simon-eps}
\end{equation}
The restriction to diagonal inputs matters. The linear objective is
also maximized by inputs with a coherent ancilla register, such as
$\ket{0}^{\otimes n}_D\ket{+}^{\otimes n}_A$, on which the oracle acts
trivially and which return $z=0$ with certainty. Such optima are
useless for the reconstruction of $s$, and the linear criterion does
not exclude them; the permutation alignment of
Sec.~\ref{sec:simon-values} does.

For any data marginal, a nonzero data string $x$ is inconsistent with
exactly $2^{n-1}$ of the $2^n-1$ nonzero hidden strings, whereas the
clean string $x=0$ is consistent with all of them. Averaging
Eq.~\eqref{eq:simon-eps} over $s$ therefore gives
\begin{equation}
 \frac{1}{2^n-1}\sum_{s\neq0}\epsilon_s
 =\frac{2^{n-1}}{2^n-1}\bigl[1-r(0)\bigr]
 =(1-c_n)\bigl[1-r(0)\bigr].
 \label{eq:simon-eps-average}
\end{equation}
For the bare input the $n$ data qubits are independent, each excited
with probability $P$, so that
\begin{equation}
 r^{\rm bare}(x)=(1-P)^{n-|x|}P^{|x|}.
\end{equation}
Since $x\cdot s=\sum_{k:\,s_k=1}x_k\pmod 2$, only the $|s|$ data bits
on the support of $s$ matter, and the run is inconsistent  when
an odd number of them are excited. To evaluate this probability we use
the variable $(-1)^{x\cdot s}$, which equals $+1$ for even and $-1$
for odd parity, so that
$\mathbb E[(-1)^{x\cdot s}]=1-2\epsilon_s^{\rm bare}$. Since
$(-1)^{x\cdot s}=\prod_{i:\,s_i=1}(-1)^{x_i}$ and the bits are
independent, the average factorizes, each factor being
$\mathbb E[(-1)^{x_i}]=1-2P$. Hence
\begin{equation}
 \epsilon_s^{\rm bare}
 =\frac{1-\mathbb E[(-1)^{x\cdot s}]}{2}
 =\frac{1-(1-2P)^{|s|}}{2}.
 \label{eq:simon-eps-bare}
\end{equation}
For fixed $|s|$ this is $|s|P+O(P^2)$, about one chance $P$ of error
for each relevant bit. A typical nonzero hidden string, however, has
$|s|\simeq n/2$, so that $(1-2P)^{|s|}$ decays exponentially in $n$ and
$\epsilon_s^{\rm bare}\to1/2$ at every fixed $P>0$: with many relevant
bits, odd and even numbers of excitations become equally likely.
Finally, with $r^{\rm bare}(0)=(1-P)^n$,
Eq.~\eqref{eq:simon-eps-average} reproduces the bare failure of
Eq.~\eqref{eq:main-simon-bare}.

For the aligned input
the $2^n$ largest eigenvalues sit on strings with a clean data
register, so that $r(0)=\sum_{\ell\leq2^n}\lambda_\ell$. Since the clean
string is consistent with every hidden string,
Eq.~\eqref{eq:simon-eps} gives $\epsilon_s\leq1-r(0)$, that is,
\begin{equation}
 \epsilon_s^{\rm dir}\leq1-\sum_{\ell=1}^{2^n}\lambda_\ell
 \label{eq:simon-eps-bound}
\end{equation}
for every hidden string, while Eq.~\eqref{eq:simon-eps-average}
reproduces the aligned failure of Eq.~\eqref{eq:main-simon-aligned}. 

\begin{theorem}[Uniform Simon-sampling guarantee]
\label{thm:simon-uniform-guarantee}
Choose the optimal alignment as a computational-basis permutation that
maps the $2^n$ largest eigenvalues of $\tau_P^{\otimes2n}$ onto
$\ket{0}^{\otimes n}_D\otimes\mathcal H_A$. Then, for every nonzero
hidden string $s$, one run returns a uniformly distributed element of
$s^\perp=\{z:\,z\cdot s=0\}$ with probability $1-\epsilon_s$ and a uniformly distributed
element of its complementary affine hyperplane with probability
$\epsilon_s$, where
\begin{equation}
 \epsilon_s\leq1-\sum_{\ell=1}^{2^n}\lambda_\ell.
\end{equation}
For $P<P^*=h^{-1}(1/2)$, this gives the uniform bound
\begin{equation}
 \epsilon_s\leq e^{-2nD(P^*\Vert P)}
\end{equation}
for every hidden string.
\end{theorem}

\begin{proof}
The outcome distribution follows from Eq.~\eqref{eq:simon-distribution}
and Eq.~\eqref{eq:simon-eps}, the first bound from
Eq.~\eqref{eq:simon-eps-bound}, and the second from
Theorem~\ref{thm:entropy-threshold} with $N=2n$ and $K=2^n$.
\end{proof}

For $P>P^*$ the converse part of
Theorem~\ref{thm:entropy-threshold} shows that the aligned failure also
tends to $1-c_n\to1/2$, although it remains below the bare failure at
every finite $n$. The reconstruction of the hidden string from
repeated runs is discussed in Sec.~\ref{sec:simon-main}.

\section{Three-bit Grover search with one oracle ancilla and a $12\to4$ input resource}
\label{app:grover-12-4}
This appendix studies Grover search with three data qubits and one
oracle ancilla. The database contains eight elements, while the
retained algorithmic register has $M=4$ qubits. We compare bare
initialization, four parallel $3\to1$ purifiers, a Hamming-symmetric
global $12\to4$ representative, unrestricted direct average
optimization, and deterministic minimax optimization over the marked
item, together with the exact phase-matched variant of
Sec.~\ref{sec:grover-exact}.

\subsection{Grover amplitudes and ancillary branches}

Let $m\in\{0,1\}^3$ be the unique marked item. Only the three-qubit
data register is measured; the oracle ancilla is ignored at
readout. The full four-qubit output success effect is
\begin{equation}
 \Pi_m^{\rm out}=\proj{m}_D\otimes\id_A.
 \label{eq:grover-output-effect}
\end{equation}
The Boolean oracle acts as
\begin{equation}
 O_m\ket{x}\ket{y}=\ket{x}\ket{y\oplus\delta_{x,m}}.
 \label{eq:grover-boolean-oracle}
\end{equation}
The standard ancillary preparation maps the input $\ket{0}_A$ to
$\ket{-}_A$ and the input $\ket{1}_A$ to $\ket{+}_A$. The first branch
gives the marked-state phase oracle, whereas in the second branch the
Boolean oracle acts trivially and the data measurement is uniform. For one marked item among eight entries, the standard
two-dimensional amplitude-amplification analysis gives
\cite{Grover1997,NielsenChuang2010}
\begin{equation}
 \theta=\arcsin\frac1{\sqrt8},
\end{equation}
where $\sin\theta=\langle m|s\rangle$ is the overlap of the marked
state with the uniform superposition $\ket{s}=H^{\otimes3}\ket{000}$.
Each Grover iteration rotates the state by $2\theta$ in the plane
spanned by $\ket{m}$ and $\ket{s}$, so that after $J$ iterations the
marked-state amplitude is $\sin[(2J+1)\theta]$. Two Grover iterations
therefore give
\begin{equation}
 \alpha=\sin^2(5\theta)=\frac{121}{128},
 \qquad
 \beta=\frac{1-\alpha}{7}=\frac1{128},
 \label{eq:grover-a-beta}
\end{equation}
\begin{equation}
 \gamma=\alpha-\beta=\frac{15}{16}.
 \label{eq:grover-gamma}
\end{equation}
In the correct phase-kickback branch, the pulled-back marked-item
projector has overlap $\alpha$ with $\ket{0}^{\otimes3}$ and equal overlap
$\beta$ with each of the seven other computational-basis inputs.  Its uniform marked-item average is therefore
$\beta\id_8+\gamma \proj{0} ^{\otimes3}$.  In the incorrect
$\ket{+}$ ancillary branch the oracle is trivial. The data register then
leaves the circuit in the state $H^{\otimes3}\ket{x}$ for every
computational-basis input $\ket{x}$, so every marked item is obtained
with probability $1/8$. This holds for every input diagonal in the
computational basis; for inputs with coherences in this branch, the
value $1/8$ holds on average over the uniformly distributed marked
item.  Pulling both branches back through
the fixed ancillary preparation gives
\begin{equation}
 \overline A_{\rm G}
 =\left(\beta\id_8+\gamma \proj{0} ^{\otimes 3}\right)\otimes\proj{0}_A
 +\frac18\id_8\otimes\proj{1}_A.
 \label{eq:grover-average-operator}
\end{equation}
Its spectrum is
\begin{equation}
 \operatorname{spec}(\overline A_{\rm G})
 =\left\{\alpha^{\times1},\left(\frac18\right)^{\times8},
 \beta^{\times7}\right\},
 \label{eq:grover-average-spectrum}
\end{equation}
with $\alpha>1/8>\beta$. The $P$-independent two-iteration error is
\begin{equation}
 \epsilon_{\rm G}=1-\alpha=\frac7{128}.
 \label{eq:grover-intrinsic-error}
\end{equation}
\subsection{Bare and parallel preparations}

For the bare state $\tau_P^{\otimes4}$,
\begin{equation}
 \Psucc_{\rm G}^{\rm bare}
 =(1-P)\left[\beta+\gamma(1-P)^3\right]+\frac P8.
 \label{eq:grover-bare}
\end{equation}
For small $P$,
\begin{equation}
 1-\Psucc_{\rm G}^{\rm bare}
 =\epsilon_{\rm G}\left(1+\frac{465}{7}P\right)+O(P^2).
 \label{eq:grover-bare-expansion}
\end{equation}
For four independent $3\to1$ purifiers, let $p_3=3P^2-2P^3$. Then
\begin{equation}
 \Psucc_{\rm G}^{\rm par}
 =(1-p_3)\left[\beta+\gamma(1-p_3)^3\right]+\frac{p_3}{8}.
 \label{eq:grover-parallel}
\end{equation}
Its small-$P$ expansion is
\begin{equation}
 1-\Psucc_{\rm G}^{\rm par}
 =\epsilon_{\rm G}\left(1+\frac{1395}{7}P^2\right)+O(P^3).
 \label{eq:grover-parallel-expansion}
\end{equation}

\subsection{Hamming-symmetric, Fourier-equalized global $12\to4$ packing}

We next select a symmetric representative from the Hamming-optimal
$12\to4$ manifold. Hamming-optimal rearrangement first fixes the total
population assigned to each target Hamming-weight sector. Within every
such sector, we then apply a discrete Fourier matrix as a normalized
complex-Hadamard equalizer. This makes the diagonal target blocks
identical for all computational strings of the same total Hamming
weight, while preserving the sector populations and hence the total Hamming weight. We refer to the resulting state as the
Hamming-symmetric, or Fourier-equalized, representative. It has
identical diagonal one-qubit marginals although the joint
state need not be diagonal or factorized and may contain correlations
and coherences within fixed-weight sectors.

Let $q_w=(1-P)^{12-w}P^w$ and let $T_r$ denote the total population
assigned by the Hamming-optimal rearrangement to target Hamming weight $r$. The sector
capacity is $\binom{4}{r}2^8$. Sequentially filling the sectors in
increasing Hamming weight with the globally ordered input spectrum
gives
\begin{align}
 T_0={}&q_0+12q_1+66q_2+177q_3, \\
 T_1={}&43q_3+495q_4+486q_5, \\
 T_2={}&306q_5+924q_6+306q_7,\\
 T_3={}&486q_7+495q_8+43q_9,\\
 T_4={}&177q_9+66q_{10}+12q_{11}+q_{12}.
 \label{eq:grover-target-sectors}
\end{align}

Because the diagonal blocks are uniform within each sector, the
fraction of the weight-$r$ population carried by strings whose
oracle ancillary bit is one is determined purely combinatorially. Among the
$\binom{4}{r}$ strings of total weight $r$, exactly
$\binom{3}{r-1}$ have the oracle bit equal to one, the incorrect value, and hence
\begin{equation}
 \frac{\binom{3}{r-1}}{\binom{4}{r}}=\frac r4.
\end{equation}
The total diagonal population of the incorrect ancillary branch is
therefore
\begin{equation}
 Q_A=\sum_{r=1}^{4}\frac r4T_r.
 \label{eq:grover-QA-sector}
\end{equation}

The input-ancilla value $\ket{0}_A$ is mapped by the fixed preparation
gates to the correct phase-kickback state $\ket{-}_A$, whereas
$\ket{1}_A$ is mapped to $\ket{+}_A$, on which the Boolean oracle acts
trivially. Hence the correct and incorrect ancillary branches have
populations $1-Q_A$ and $Q_A$, respectively. Within the correct branch,
the complete input $\ket{000}_D\ket{0}_A$ has average success
eigenvalue $\alpha=\beta+\gamma$, while the other seven data-register
directions all have the smaller common eigenvalue $\beta$. Since the all-zero
four-qubit string has population $T_0$, the correct branch contributes
\begin{equation}
 \alpha T_0+\beta(1-Q_A-T_0).
\end{equation}
The incorrect branch contains no marked-item information and therefore
contributes the random-guess value $Q_A/8$. Combining the two branches
gives
\begin{align}
 \Psucc_{\rm G}^{12\to4}
 &=\alpha T_0+\beta(1-Q_A-T_0)+\frac18Q_A
 \nonumber\\
 &=\beta+\gamma T_0
 +\left(\frac18-\beta\right)Q_A.
 \label{eq:grover-global}
\end{align}
Its failure begins at third order beyond the intrinsic floor:
\begin{equation}
 1-\Psucc_{\rm G}^{12\to4}
 =\epsilon_{\rm G}\left(1+\frac{19995}{28}P^3\right)+O(P^4).
 \label{eq:grover-global-expansion}
\end{equation}

\subsection{Direct average optimum}

The dimension of the discarded register is $2^8=256$. The largest packed block is
\begin{equation}
 \Lambda_1=T_0.
\end{equation}
Let $C_9$ denote the sum of the largest nine blocks. Since $9\cdot256=2304$ and $\sum_{w=0}^{5}\binom{12}{w}=1586$,
\begin{equation}
 C_9=\sum_{w=0}^{5}\binom{12}{w}q_w+718q_6.
 \label{eq:grover-C9}
\end{equation}
The spectral theorem assigns $\Lambda_1$ to the unique eigenvalue-$\alpha$
direction, the next eight blocks to the eigenvalue-$1/8$ space, and
the remaining seven blocks to the eigenvalue-$\beta$ space.  Hence,
writing the spectral sum as
$\alpha\Lambda_1+(1/8)(C_9-\Lambda_1)+\beta(1-C_9)$ and using
$\alpha=\beta+\gamma$,
\begin{equation}
 \overline\Psucc_{\rm G}^{\rm dir}
 =\beta+\gamma\Lambda_1
 +\left(\frac18-\beta\right)(C_9-\Lambda_1).
 \label{eq:grover-direct}
\end{equation}
The corresponding expansion is
\begin{equation}
 1-\overline\Psucc_{\rm G}^{\rm dir}
 =\epsilon_{\rm G}\left(1+645P^3\right)+O(P^4).
 \label{eq:grover-direct-expansion}
\end{equation}
The direct value is no smaller than Eq.~\eqref{eq:grover-global}, because the latter is a member of the unrestricted feasible set. The cubic difference is
\begin{equation}
 \overline\Psucc_{\rm G}^{\rm dir}-\Psucc_{\rm G}^{12\to4}
 =\frac{1935}{28}\,\epsilon_{\rm G}P^3+O(P^4).
 \label{eq:grover-gap-expansion}
\end{equation}

\subsection{Deterministic minimax value}

For every deterministic preprocessing,
\begin{equation}
 \min_m\Psucc_m
 \leq\frac18\sum_m\Psucc_m
 \leq\overline\Psucc_{\rm G}^{\rm dir}.
 \label{eq:grover-minimax-upper}
\end{equation}
The upper bound is attainable. The Boolean oracles in Eq.~\eqref{eq:grover-boolean-oracle} satisfy
\begin{equation}
O_m=(X^m\otimes\id_A)O_0(X^m\otimes\id_A), 
\end{equation}
where $X^m=\bigotimes_kX^{m_k}$. The reflection about $\ket{s}$ commutes
with $X^m$, and 
\begin{equation}
  X^mH^{\otimes3}=H^{\otimes3}Z^m
\end{equation}
with $Z^m=\bigotimes_kZ^{m_k}$. Consequently, the pulled-back effects obey
\begin{equation}
 A_m=(Z^m\otimes\id_A)\,A_0\,(Z^m\otimes\id_A):
 \label{eq:grover-phase-covariance}
\end{equation}
in the input picture, the translation covariance of the marked items
appears as phase-flip covariance. The same relation holds for the
exact variant of Sec.~\ref{sec:grover-exact} below. Because
$\overline A_{\rm G}$ is diagonal in the computational basis, the
direct spectral optimum can be realized with a retained state
$\rho_\star$ that is diagonal in that basis, and hence commutes with
every $Z^m$. Then
$\Psucc_m(\rho_\star)=\Tr[A_0Z^m\rho_\star Z^m]=\Psucc_0(\rho_\star)$
for every $m$. The diagonal direct optimizer is therefore already an
equalizer, and no additional change of basis within degenerate
eigenspaces is required. Therefore,
\begin{equation}
 \Psucc_{\rm G}^{\rm minimax}=\overline\Psucc_{\rm G}^{\rm dir}.
 \label{eq:grover-minimax-equals-direct}
\end{equation}
Thus this symmetric Grover family has no average-versus-minimax separation, although direct optimization outperforms the specified Hamming-symmetric, Fourier-equalized representative.
\begin{table*}[t]
\centering
\small
\begin{tabular}{ccccc}
\toprule
$P$ & Bare & Parallel & Global $12\to4$ & Direct $=$ minimax\\
\midrule
$0.01$ & $0.909543$ & $0.944230$ & $0.945273$ & $0.945276$\\
$0.05$ & $0.777271$ & $0.919269$ & $0.940207$ & $0.940699$\\
$0.10$ & $0.634625$ & $0.847922$ & $0.906958$ & $0.910597$\\
$0.20$ & $0.415250$ & $0.624231$ & $0.718055$ & $0.738058$\\
$0.30$ & $0.268062$ & $0.387314$ & $0.447953$ & $0.483991$\\
$0.40$ & $0.176187$ & $0.214362$ & $0.232821$ & $0.263943$\\
\bottomrule
\end{tabular}
\caption{Grover marked-item success with three data qubits and one oracle ancilla. ``Global'' denotes the Hamming-symmetric, Fourier-equalized $12\to4$ representative.}
\label{tab:grover-12-4}
\end{table*}
\subsection{Comparison and decimal reliability}
\begin{figure}[t]
\centering
\includegraphics[width=\linewidth]{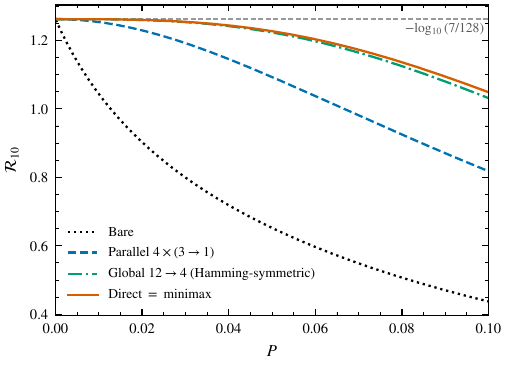}
\caption{Decimal reliability for three-bit Grover search with one oracle ancilla and a $12\to4$ input resource. Direct average optimization and deterministic minimax optimization coincide. All curves approach the finite value $-\log_{10}(7/128)$ (thin dashed line) as $P\to0$ because two standard Grover iterations have a nonzero intrinsic error.}
\label{fig:grover-reliability-12-4}
\end{figure}

For $0<P<1/2$, the numerical comparison has the hierarchy
\begin{equation}
 \Psucc_{\rm G}^{\rm minimax}
 =\overline\Psucc_{\rm G}^{\rm dir}
 > \Psucc_{\rm G}^{12\to4}
 >\Psucc_{\rm G}^{\rm par}
 >\Psucc_{\rm G}^{\rm bare}.
 \label{eq:grover-hierarchy}
\end{equation}
Representative values are shown in Table~\ref{tab:grover-12-4}. Figure~\ref{fig:grover-reliability-12-4} plots $\Rdec=-\log_{10}(1-\Psucc_{\rm G})$ on linear axes over $0<P<0.1$.

The input-induced corrections begin at orders $P$, $P^2$, and $P^3$
for bare, parallel, and global/direct preprocessing,
respectively. Writing the expansions in units of $\epsilon_{\rm G}$
shows directly where the leading input-induced correction becomes
comparable to the intrinsic error, namely where $cP^k\simeq1$ for an
expansion $\epsilon_{\rm G}(1+cP^k)$: at $P\simeq7/465\simeq0.015$ for
bare input, $P\simeq(7/1395)^{1/2}\simeq0.071$ for parallel packing,
$P\simeq(28/19995)^{1/3}\simeq0.112$ for the global representative,
and $P\simeq645^{-1/3}\simeq0.116$ for direct preprocessing. The exact
crossings, where the full failure equals $2\epsilon_{\rm G}$, are at
$P\simeq0.015$, $0.074$, $0.114$, and $0.118$,
respectively. Nevertheless, all decimal reliabilities saturate at
\begin{equation}
 \Rdec(0)=-\log_{10}\frac7{128}\simeq1.2621,
\end{equation}
because packing cannot remove the finite-iteration Grover error.

\subsection{Exact phase-matched variant}
\label{sec:grover-exact}
The finite-iteration floor of the standard protocol is not fundamental
to the search problem. Exact variants replace the standard phase
inversions by phase rotations chosen so that the marked-state
amplitude reaches unity~\cite{Long2001}. In Long's construction with
$J$ iterations, both the oracle reflection and the reflection about
the uniform superposition $\ket{s}=H^{\otimes3}\ket{000}$ are replaced
by rotations through the same angle $\varphi$,
\begin{align}
  & I_m(\varphi)=\id-(1-e^{i\varphi})\proj{m},
  \\&
 D(\varphi)=-\left[\id-(1-e^{i\varphi})\proj{s}\right],
 \label{eq:grover-long-gates}
\end{align}
and unit success requires
$\sin\bigl(\pi/(4J+2)\bigr)=\sin\theta\,\sin(\varphi/2)$. For eight
items, $\sin\theta=1/\sqrt8$ and $J=2$, so
\begin{equation}
 \varphi_{\rm ex}=2\arcsin\!\left(\sqrt8\,\sin\frac{\pi}{10}\right)
 \simeq2.1269.
 \label{eq:grover-long-angle}
\end{equation}
The exact protocol therefore uses the same two queries as the standard
two-iteration search.

The oracle ancilla requires one further specification. A Boolean
oracle with the ancilla in $\ket{-}_A$ kicks back only the phase
$\pi$, so it cannot implement $I_m(\varphi)$ for
$\varphi\neq\pi$. We therefore assume access to the fractional Boolean
query
\begin{align}
& O_m(\varphi)\ket{x}_D\ket{y}_A
 =\ket{x}_D\,V_\varphi^{\delta_{x,m}}\ket{y}_A,
\\& 
 V_\varphi=\proj{+}+e^{i\varphi}\proj{-},
 \label{eq:grover-fractional-query}
\end{align}
which reduces to the standard Boolean oracle at $\varphi=\pi$, where
$V_\pi=X$. This is an assumption on the oracle model, and it preserves
the branch structure used above. The ancillary input $\ket{0}_A$,
prepared as $\ket{-}_A$, produces the phase oracle $I_m(\varphi)$. The
input $\ket{1}_A$, prepared as $\ket{+}_A$, sees a trivial oracle; the
data register is then acted on only by the reflections $D(\varphi)$,
which leave $H^{\otimes3}\ket{x}\perp\ket{s}$ invariant up to sign for
$x\neq000$ and multiply $\ket{s}$ by a phase for $x=000$. The output
is thus $H^{\otimes3}\ket{x}$ up to a phase, all of whose
computational amplitudes have modulus $1/\sqrt8$. For every
computational-basis input, every marked item is therefore again found
with probability $1/8$ in this branch. For arbitrary inputs the
uniform-prior average is $1/8$, because
$\frac18\sum_m\proj{m}=\frac18\id$.

Denote the spectral parameters of the correct ancillary branch by
$\alpha_{\rm ex}$, $\beta_{\rm ex}$, and $\gamma_{\rm ex}$. Exact phase
matching gives unit success from the ideal input, so
$W_m^\dagger\ket{m}$ coincides with $\ket{000}_D$ up to a phase in the
correct branch. The correct-branch effect is then
$\proj{000}_D$ for every $m$, so $\alpha_{\rm ex}=1$, $\beta_{\rm ex}=0$,
and $\gamma_{\rm ex}=1$. Hence the uniform-prior average operator
has spectrum
\begin{equation}
 \operatorname{spec}(\overline A_{\rm G}^{\rm ex})
 =\left\{1^{\times1},\left(\frac18\right)^{\times8},0^{\times7}\right\}.
 \label{eq:grover-exact-spectrum}
\end{equation}
Substituting $(\alpha,\beta,\gamma)=(1,0,1)$ into the bare, parallel,
Hamming-symmetric global, and direct formulas derived above yields
\begin{align}
 \Psucc_{\rm G,ex}^{\rm bare}
 &= (1-P)^4+\frac P8,
 \\
 \Psucc_{\rm G,ex}^{\rm par}
 &= (1-p_3)^4+\frac{p_3}{8},
 \\
 \Psucc_{\rm G,ex}^{12\to4}
 &= T_0+\frac{Q_A}{8},
 \\
 \overline\Psucc_{\rm G,ex}^{\rm dir}
 &= T_0+\frac{C_9-T_0}{8}.
 \label{eq:grover-exact-four-protocols}
\end{align}
Unlike standard Grover, the corresponding reliabilities diverge as $P\to0$
because the ideal-input failure vanishes. Their small-$P$ slopes
are one, two, and three for bare, parallel, and global/direct
preprocessing, respectively.

\begin{figure}[t]
\centering
\includegraphics[width=\linewidth]{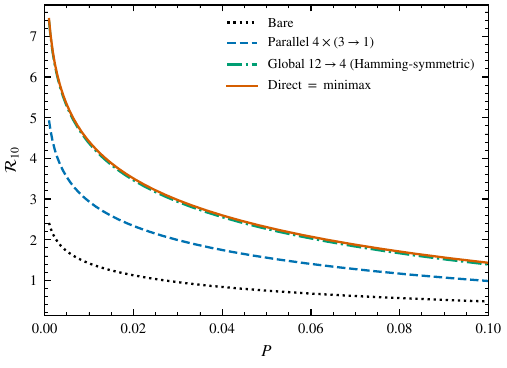}
\caption{Decimal reliability for exact phase-matched three-bit Grover
  search with one oracle ancilla and a $12\to4$ input resource. Long's
  phase-matched protocol uses the same two queries as the standard
  eight-item search, with the fractional Boolean query of
  Eq.~\eqref{eq:grover-fractional-query}. The plotted interval starts
  at $P=10^{-3}$ because all reliabilities diverge as $P\to0$. Direct
  average optimization and deterministic minimax optimization
  coincide.}
\label{fig:grover-exact-reliability-12-4}
\end{figure}

Figure~\ref{fig:grover-exact-reliability-12-4} shows the exact phase-matched analogue of Fig.~\ref{fig:grover-reliability-12-4}. The removal of the intrinsic floor exposes the shell exponents directly.

\subsection{Resource scaling at fixed algorithmic size}
\label{sec:grover-fixed-M}
\begin{figure*}[t]
\centering
\includegraphics[width=\textwidth]{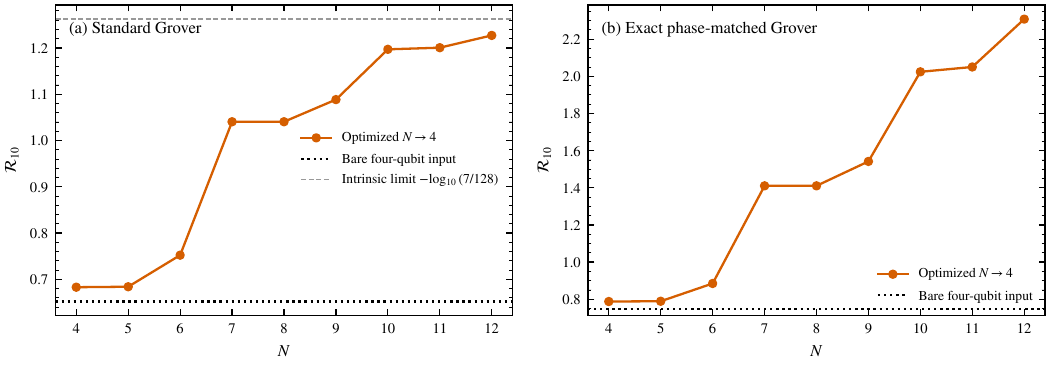}
\caption{Decimal reliability at fixed algorithmic size $M=4$ and fixed $P=0.05$ as the available input resource increases from $N=4$ to $N=12$. (a) Standard two-iteration Grover search; the thin dashed line marks the intrinsic limit $-\log_{10}(7/128)$. (b) Exact phase-matched (Long) Grover search with the same two queries. The horizontal dotted lines are the bare four-qubit benchmarks. The optimized $N\to4$ curves rise because the additional $N-4$ qubits can absorb entropy before being discarded. The visible plateaus and jumps are shell filling effects, not numerical artifacts.}
\label{fig:grover-fixed-M-resource}
\end{figure*}

A complementary comparison fixes the algorithmic register at $M=4$ and the initial population at $P=0.05$, while increasing the available resource from $N=4$ to $N=12$. Let $d_E=2^{N-4}$, let $L_1^{(N)}$ be the sum of the largest $d_E$ input eigenvalues, and let $C_9^{(N)}$ be the sum of the largest $9d_E$ eigenvalues. For either Grover variant,
\begin{equation}
 \Psucc_{\rm G}^{N\to4}
 =\beta+(\alpha-\beta)L_1^{(N)}
 +\left(\frac18-\beta\right)\left(C_9^{(N)}-L_1^{(N)}\right).
 \label{eq:grover-general-N-to-4}
\end{equation}
The standard protocol uses $(\alpha,\beta)=(121/128,1/128)$, whereas
the exact phase-matched protocol of Ref.~\cite{Long2001}, implemented
with the fractional Boolean query of Sec.~\ref{sec:grover-exact}, uses
$(\alpha,\beta)=(1,0)$. In accordance with
Theorem~\ref{thm:entropy-threshold}, the input-induced error decreases
as the resource grows at fixed $M$, whereas the intrinsic error of the
standard protocol remains. The bare four-qubit benchmark is
independent of $N$. Figure~\ref{fig:grover-fixed-M-resource} therefore
isolates the value of additional discardable input qubits.

For standard Grover, increasing $N$ eventually gives diminishing
reliability gains because the success remains bounded by
$\alpha=121/128$. Exact phase matching removes this algorithmic ceiling, so
the same spectral packing produces a much larger reliability
increase. The comparison separates two resources cleanly: phase
control removes the ideal-algorithm error, whereas increasing $N-M$
suppresses initialization error.

The shell-filling steps arise because the capacities $d_E$ and
$9d_E$ in Eq.~\eqref{eq:grover-general-N-to-4} are integers, whereas
the ordered input spectrum comes in degenerate Hamming shells of
sizes $\binom{N}{w}$.  Increasing $N$ does not change the composition of
$L_1^{(N)}$ or $C_9^{(N)}$ smoothly: a new resource qubit can leave the
same boundary shell only partially filled, producing a plateau, while
the next value of $N$ may cross a cumulative shell boundary and produce
a visible jump.

\section{Two-query quantum hypothesis identification with a strict minimax gap}
\label{app:two-query-oracle}
This appendix supplies the closed-form frame, inter-query unitary, and
Hamming-optimal-manifold bounds used in
Sec.~\ref{sec:two-query-realization}. Its success geometry is  
the regular tetrahedron of Sec.~\ref{sec:tetrahedral-minimax}. The
task may be interpreted either as discrimination among four possible
black-box transformations or, through the explicit realization below,
as identification of one of four Boolean phase oracles. State,
channel, and minimax channel discrimination are standard settings for
quantum decision
theory~\cite{Helstrom1976,Chefles2000,DArianoSacchiKahn2005,DArianoSacchiPauli2005}; the
particular Boolean family is used here as an analytically solvable
testbed for deterministic minimax preprocessing. Unlike the
abstract $2\to1$ example, this realization uses a genuine $4\to2$
input resource and two queries. Direct preprocessing then strictly
outperforms every Hamming-optimal preparation followed by
arbitrary target-only alignment. Both strategy classes start from the
same four input qubits and allow global preprocessing, discarding of the same two qubits, and the same two-query readout
circuit. They differ only in whether the preprocessing is required
first to minimize the mean Hamming weight of the retained register. In particular, entanglement between the retained and the discarded
qubits is not excluded from the Hamming-optimal benchmark. This comparison is therefore different from
channel-discrimination studies that compare entangled and unentangled
probes by adding or withholding a side ancilla that bypasses the
unknown process~\cite{Sacchi2005,Sacchi2025,entb}.

\subsection{Black-box hypotheses and their phase-oracle realization}

Order the two-qubit computational basis as
\begin{equation}
 \{\ket{00},\ket{01},\ket{10},\ket{11}\}.
\end{equation}
Consider the Boolean functions
\begin{align}
 f_0(x_1,x_2)&=0,
 \\
 f_1(x_1,x_2)&=x_1(1-x_2),
 \\
 f_2(x_1,x_2)&=(1-x_1)x_2,
 \\
 f_3(x_1,x_2)&=x_1\oplus x_2.
 \label{eq:oracle-four-functions}
\end{align}
Their phase oracles $O_j\ket{x}=(-1)^{f_j(x)}\ket{x}$ are
\begin{align}
 O_0&=\id,
 \\
 O_1&=\operatorname{diag}(1,1,-1,1),
 \\
 O_2&=\operatorname{diag}(1,-1,1,1),
 \\
 O_3&=\operatorname{diag}(1,-1,-1,1).
 \label{eq:oracle-four-matrices}
\end{align}
Write
\begin{equation}
 D:=O_3,
 \qquad
 H_2:=H^{\otimes2},
 \qquad
 \ket{h_j}:=H_2\ket{j}.
\end{equation}
Both query qubits are measured in this hypothesis-identification circuit, so there is no ignored algorithmic ancilla and the output effect for declared answer $j$ is $\Pi_j^{\rm out}=\proj{j}$. The two qubits discarded in the later $4\to2$ comparison belong instead to the discarded register and enter the global success observable through $A_j\otimes\id_E$.

The algorithm applies
\begin{equation}
 \begin{gathered}
 O_j\longrightarrow R\longrightarrow O_j\longrightarrow H_2,\\
 \text{then computational-basis measurement},
 \end{gathered}
 \label{eq:two-query-oracle-circuit}
\end{equation}
and associates outcome $j$ with hypothesis $O_j$. The pulled-back success vector and projector are
\begin{equation}
 \ket{\phi_j}=O_jR^\dagger O_jH_2\ket{j},
 \qquad
 A_j=\proj{\phi_j}.
 \label{eq:two-query-pulled-back}
\end{equation}
We now construct a closed-form $R$ for which the four $A_j$ form a tetrahedral tight frame in a two-dimensional subspace.

\subsection{Closed-form tetrahedral frame}
Define
\begin{equation}
 \kappa_\pm=
 \sqrt{\frac{1\pm1/\sqrt3}{2}},
\qquad  \nu_\pm=
 \sqrt{\frac{1\pm1/\sqrt2}{2}},
 \label{eq:oracle-p-q}
\end{equation}
so that $\nu_+=\cos(\pi/8)$ and $\nu_-=\sin(\pi/8)$,
and
\begin{equation}
 \eta=-\sqrt{\frac23}+\frac{i}{\sqrt3}.
 \label{eq:oracle-eta}
\end{equation}
Let
\begin{equation}
 \ket{e_+}=\ket{00},
 \qquad
 \ket{e_-}=\nu_+\ket{01}+\nu_-\ket{10}.
 \label{eq:oracle-e-pm}
\end{equation}
Then
\begin{equation}
 D\ket{e_+}=\ket{e_+},
 \qquad
 D\ket{e_-}=-\ket{e_-}.
\end{equation}
Set
\begin{equation}
 \ket{a}=\kappa_+\ket{e_+}+\kappa_-\ket{e_-},
 \label{eq:oracle-a}
\end{equation}
\begin{equation}
 \ket{b}=\eta
 \left(
 \kappa_-\ket{e_+}+i\kappa_+\ket{e_-}
 \right).
 \label{eq:oracle-b}
\end{equation}
The four vectors
\begin{equation}
 \ket{v_0}=\ket{a},
 \quad
 \ket{v_1}=\ket{b},
 \quad
 \ket{v_2}=D\ket{b},
 \quad
 \ket{v_3}=D\ket{a}
 \label{eq:oracle-tetra-vectors}
\end{equation}
lie in
\begin{equation}
 \mathcal S=\operatorname{span}\{\ket{e_+},\ket{e_-}\}
\end{equation}
and satisfy
\begin{equation}
 |\langle v_i|v_j\rangle|^2=\frac13
 \qquad(i\neq j),
 \label{eq:oracle-tetra-overlaps}
\end{equation}
\begin{equation}
 \sum_{j=0}^{3}\proj{v_j}=2\Pi_{\mathcal S},
 \label{eq:oracle-tight-frame}
\end{equation}
where
$\Pi_{\mathcal S}=\proj{e_+}+\proj{e_-}$
is the orthogonal projector onto $\mathcal S$.
Indeed, $\kappa_+^2+\kappa_-^2=1$, $\kappa_+^2-\kappa_-^2=1/\sqrt3$, and $2\kappa_+\kappa_-=\sqrt{2/3}$. These identities give
\begin{equation}
|\langle v_0 | v_3\rangle |^2 = |\langle a|D |a\rangle|^2
 =
 |\kappa_+^2-\kappa_-^2|^2
 =\frac13,
\end{equation}
and the remaining overlaps follow directly from
Eqs.~\eqref{eq:oracle-b} and \eqref{eq:oracle-eta}. The tight-frame
identity in Eq.~\eqref{eq:oracle-tight-frame} follows by summing
the four projectors in the basis $\{\ket{e_+},\ket{e_-}\}$.

\subsection{Gram-matrix construction of the inter-query unitary}
The signed Hadamard vectors required by the circuit reduce to
\begin{equation}
 O_0\ket{h_0}
 =O_3\ket{h_3}
 =:\ket{u}
 =\frac12
 \begin{pmatrix}1\\1\\1\\1\end{pmatrix},
 \label{eq:oracle-u}
\end{equation}
and
\begin{equation}
 O_1\ket{h_1}
 =O_2\ket{h_2}
 =:\ket{w}
 =\frac12
 \begin{pmatrix}1\\-1\\-1\\-1\end{pmatrix}.
 \label{eq:oracle-w}
\end{equation}
Their overlap is
\begin{equation}
\langle u|w\rangle=-\frac12 . 
\label{eq:oracle-uw-overlap}
\end{equation}
Define $ \ket{c}=O_1\ket{b}$. Using $\kappa_+\kappa_-=1/\sqrt6$ and $\nu_+^2-\nu_-^2=1/\sqrt2$,
one finds
\begin{equation}
 \langle a|c\rangle
 =
 \eta\kappa_+\kappa_-
 \left(1+\frac{i}{\sqrt2}\right)
=-\frac12.
 \label{eq:oracle-ac-overlap}
\end{equation}
Since $\ket a,\ket c,\ket u,\ket w$ are normalized,
Eqs.~\eqref{eq:oracle-uw-overlap} and~\eqref{eq:oracle-ac-overlap}
show that the ordered pairs $(\ket a,\ket c)$ and
$(\ket u,\ket w)$ have the same Gram matrix. Therefore the map
\begin{equation}
 \ket a\longmapsto\ket u,
 \qquad
 \ket c\longmapsto\ket w
 \label{eq:oracle-isometry-map}
\end{equation}
defines an isometry between their two-dimensional spans. Every
isometry between subspaces of finite-dimensional inner-product spaces
extends to a unitary after orthonormal bases of the complementary
subspaces are chosen~\cite{Axler2024}. Hence there exists a unitary $R$
on the full two-qubit space satisfying
\begin{equation}
 R\ket a=\ket u,
 \qquad
 R\ket c=\ket w.
 \label{eq:oracle-R-action}
\end{equation}

For completeness, a constructive family of such extensions is obtained
by introducing
\begin{align}
 \ket{a_\perp}
 &=\frac{2}{\sqrt3}
 \left(\ket c+\frac12\ket a\right),\\
 \ket{u_\perp}
 &=\frac{2}{\sqrt3}
 \left(\ket w+\frac12\ket u\right).
 \label{eq:oracle-orthogonal-pairs}
\end{align}
The pairs $(\ket a,\ket{a_\perp})$ and
$(\ket u,\ket{u_\perp})$ are orthonormal. Thus one may take
\begin{equation}
 R
 =
 \ket u\bra a
 +\ket{u_\perp}\bra{a_\perp}
 +R_\perp,
 \label{eq:oracle-R-simple}
\end{equation}
where $R_\perp$ is any unitary map from
$\operatorname{span}\{\ket a,\ket{a_\perp}\}^{\perp}$ onto
$\operatorname{span}\{\ket u,\ket{u_\perp}\}^{\perp}$.
The freedom in $R_\perp$ is immaterial to the circuit, which probes
only the action in Eq.~\eqref{eq:oracle-R-action}. Equivalently,
\begin{equation}
 R^\dagger\ket u=\ket a,
 \qquad
 R^\dagger\ket w=\ket c.
 \label{eq:oracle-R-required-action}
\end{equation}

The pulled-back vectors generated by the two-query circuit are therefore
\begin{align}
 \ket{\phi_0}
 &=R^\dagger\ket u=\ket a,
 \\
 \ket{\phi_1}
 &=O_1R^\dagger\ket w
 =O_1\ket c=\ket b,
 \\
 \ket{\phi_2}
 &=O_2R^\dagger\ket w
 =O_2O_1\ket b=D\ket b,
 \\
 \ket{\phi_3}
 &=O_3R^\dagger\ket u=D\ket a.
 \label{eq:oracle-pulled-back-tetra}
\end{align}
Hence $\ket{\phi_j}=\ket{v_j}$ for $j=0,1,2,3$, and the
pulled-back success operators satisfy 
\begin{equation}
 \Tr(A_iA_j)=\frac13
 \quad(i\neq j),
 \qquad
 \sum_{j=0}^{3}A_j=2\Pi_{\mathcal S}.
 \label{eq:oracle-exact-tetra-result}
\end{equation}
\subsection{Best Hamming-optimal $4\to2$ strategy}
\label{sec:oracle-passive}
Take four initial input qubits and retain the two-qubit algorithmic
register, so that the discarded register has dimension
$d_E=4$. Let
\begin{equation}
 q_w=(1-P)^{4-w}P^w,
\end{equation}
so that the ordered global eigenvalues are
$\lambda_1=q_0$, $\lambda_2=\cdots=\lambda_5=q_1$,
$\lambda_6=\cdots=\lambda_{11}=q_2$,
$\lambda_{12}=\cdots=\lambda_{15}=q_3$, and $\lambda_{16}=q_4$. For
$0\leq P<1/2$, Hamming optimality assigns the four largest global
eigenvalues to target weight zero, the next eight to target weight
one, and the four smallest to target weight two. The diagonal
consecutive-block representative has the two leading reduced
populations
\begin{align}
 \Lambda_1&=q_0+3q_1
 =(1-P)^3(1+2P),
 \\
 \Lambda_2&=q_1+3q_2
 =P(1-P)^2(1+2P).
 \label{eq:oracle-passive-top-two}
\end{align}
Coherent Hamming-optimal representatives need not have the same
reduced spectrum: unitaries acting within the degenerate
target-weight-one sector may create entanglement between the retained and the
discarded qubits and change the two eigenvalues contributed by that sector. The Hamming-optimal benchmark below includes all such representatives. We show that
$\Lambda_1$ and $\Lambda_2$ nevertheless bound the two leading
reduced eigenvalues of every Hamming-optimal representative, and then
evaluate the best worst-case success.

\paragraph*{Two spectral tools.}
The argument uses two standard eigenvalue inequalities for Hermitian
matrices~\cite{Fan1951,HornJohnson2013}.

\begin{lemma}[Ky Fan maximum principle]
\label{lem:ky-fan}
Let $C$ be a Hermitian operator with ordered eigenvalues
$x_1\geq x_2\geq\cdots$, and let $Q$ be a projector of rank $k$. Then
\begin{equation}
 \Tr(QC)\leq\sum_{j=1}^{k}x_j.
 \label{eq:ky-fan-general}
\end{equation}
Equality holds if and only if the range of $Q$ is spanned by
eigenvectors of $C$ belonging to its $k$ largest eigenvalues. When
$x_k=x_{k+1}$, any choice within the degenerate eigenspace is
allowed. In particular, equality implies that the range of $Q$ is an
invariant subspace of $C$, that is, $[Q,C]=0$.
\end{lemma}

\begin{lemma}[Cauchy interlacing for compressions]
\label{lem:interlacing}
Let $C$ be a Hermitian operator with ordered eigenvalues
$x_1\geq x_2\geq\cdots$, and let $\Pi$ be a projector of rank
$k$. Then the ordered eigenvalues $y_1\geq\cdots\geq y_k$ of
$\Pi C\Pi$ restricted to the range of $\Pi$ satisfy $y_j\leq x_j$ for
$j=1,\ldots,k$.
\end{lemma}

\paragraph*{Step 1: specialization of the general Hamming-optimal structure.}
Let $N_w$ denote the population of the target Hamming-weight sector
$\mathcal H_w$ of the two retained qubits, with
$\mathcal H_0=\operatorname{span}\{\ket{00}\}$,
$\mathcal H_1=\operatorname{span}\{\ket{01},\ket{10}\}$, and
$\mathcal H_2=\operatorname{span}\{\ket{11}\}$. The cumulative-projector
argument in
Eqs.~\eqref{eq:hamming-cumulative-decomposition}--\eqref{eq:cumulative-deficits}
shows that every Hamming-optimal state is block diagonal in target
Hamming weight and saturates the cumulative Ky Fan bounds. Here the
weight-zero and weight-at-most-one projectors have global ranks four and
twelve. Therefore their populations are
\begin{equation}
 N_0=\sum_{\ell=1}^{4}\lambda_\ell=\Lambda_1,
 \qquad
 N_0+N_1=\sum_{\ell=1}^{12}\lambda_\ell,
 \label{eq:oracle-sector-ky-fan}
\end{equation}
and the weight-one block has eigenvalues
$\lambda_5,\ldots,\lambda_{12}$, namely $q_1$, six copies of $q_2$,
and $q_3$. The weight-two block has population
$N_2=3q_3+q_4$. Since the weight-zero and weight-two target sectors are
one dimensional, every Hamming-optimal retained state has the form
\begin{equation}
 \rho_S^{\mathcal H}
 =\Lambda_1\proj{00}
 \oplus\Tr_E(\rho_1)
 \oplus N_2\proj{11},
 \label{eq:oracle-passive-block-structure}
\end{equation}
where $\rho_1$ is the block of the processed global state on
$\mathcal H_1\otimes\mathcal H_E$, with trace $N_1$ and the spectrum
just listed.
\paragraph*{Step 2: bounds on the two leading reduced eigenvalues.}
Denote the ordered eigenvalues of $\rho_S^{\mathcal H}$ by
$r_1\geq r_2\geq r_3\geq r_4$, and those of the $2\times2$ block
$\Tr_E(\rho_1)$ by $\mu_1\geq\mu_2$. For a normalized target vector
$\ket{\xi}\in\mathcal H_1$, the operator $\proj{\xi}\otimes\id_E$ is a
projector of rank four acting within
$\mathcal H_1\otimes\mathcal H_E$. Lemma~\ref{lem:ky-fan}, applied to
$\rho_1$, bounds its expectation by the sum of the four largest
eigenvalues $q_1+3q_2=\Lambda_2$ of $\rho_1$. Maximizing over
$\ket\xi$ gives
\begin{equation}
 \mu_1
 =\max_{\ket{\xi}\in\mathcal H_1}
 \Tr\!\left[
 (\proj{\xi}\otimes\id_E)\rho_1
 \right]
 \leq\Lambda_2.
 \label{eq:oracle-weight-one-ky-fan}
\end{equation}
By Eq.~\eqref{eq:oracle-passive-block-structure}, the reduced spectrum
is $\{\Lambda_1,\mu_1,\mu_2,N_2\}$. Moreover,
\begin{align}
 \Lambda_1-\Lambda_2&=(1-P)^2(1-4P^2)\geq0, \\
 \Lambda_2-N_2&=(q_1-q_4)+3(q_2-q_3)\geq0
\end{align}
for $0\leq P\leq1/2$. Hence
\begin{equation}
 r_1=\Lambda_1,
 \qquad
 r_2=\max(\mu_1,N_2)\leq\Lambda_2.
 \label{eq:oracle-passive-reduced-bounds}
\end{equation}
For the diagonal consecutive-block representative, also
$r_2=\Lambda_2$. Its ground target block has population $\Lambda_1$,
and one weight-one target string carries the next four
globally ordered eigenvalues, with population $\Lambda_2$. The
corresponding eigenvectors are $\ket{00}$ and that weight-one string.

\paragraph*{Step 3: alignment and compression to $\mathcal S$.}
Now allow an arbitrary target-only alignment $V$. Since every
$A_j=\proj{v_j}$ is supported on $\mathcal S$, one has
$A_j=\Pi_{\mathcal S}A_j\Pi_{\mathcal S}$, and the success
probabilities depend only on the compression
\begin{align}
 B&=\Pi_{\mathcal S}V\rho_S^{\mathcal H}V^\dagger\Pi_{\mathcal S},\\
 \Psucc_j&=\Tr\!\left(A_jV\rho_S^{\mathcal H}V^\dagger\right)=\Tr(A_jB).
 \label{eq:oracle-success-compression}
\end{align}
Let $b_1\geq b_2\geq0$ be the eigenvalues of $B$ on $\mathcal S$. Since
$V\rho_S^{\mathcal H}V^\dagger$ has the same spectrum as
$\rho_S^{\mathcal H}$, Lemma~\ref{lem:interlacing} and
Eq.~\eqref{eq:oracle-passive-reduced-bounds} give
\begin{equation}
 b_1\leq r_1\leq\Lambda_1,
 \qquad
 b_2\leq r_2\leq\Lambda_2.
 \label{eq:oracle-compression-bound}
\end{equation}

\paragraph*{Step 4: tetrahedral evaluation.}
Inside the two-dimensional subspace $\mathcal S$ we use Pauli
operators $\bm\sigma$ defined with respect to the basis
$\{\ket{e_+},\ket{e_-}\}$ and write
\begin{align}
 B&=\frac{b_1+b_2}{2}\id_{\mathcal S}
 +\frac{b_1-b_2}{2}\,\bm u\cdot\bm\sigma,\\
 A_j&=\frac12\left(\id_{\mathcal S}+\bm n_j\cdot\bm\sigma\right),
 \label{eq:oracle-bloch-forms}
\end{align}
where $\bm u$ is the unit Bloch vector of the leading eigenvector of
$B$ and $\bm n_j$ is the unit Bloch vector of $\ket{v_j}$. Since
$|\langle v_i|v_j\rangle|^2=(1+\bm n_i\cdot\bm n_j)/2$,
Eq.~\eqref{eq:oracle-tetra-overlaps} gives
$\bm n_i\cdot\bm n_j=-1/3$ for $i\neq j$: the four Bloch vectors form
the regular tetrahedron of Sec.~\ref{sec:tetrahedral-minimax}.
Consequently,
\begin{equation}
 \Tr(A_jB)=\frac{b_1+b_2}{2}+\frac{b_1-b_2}{2}\,\bm n_j\cdot\bm u,
\end{equation}
and, using
$\max_{\|\bm u\|=1}\min_j\bm n_j\cdot\bm u=-1/3$,
\begin{align}
 \max_{\bm u}\min_j\Tr(A_jB)
 &=\frac{b_1+b_2}{2}-\frac{b_1-b_2}{6}\nonumber\\
 &=\frac{b_1+2b_2}{3}.
 \label{eq:oracle-tetra-compression-value}
\end{align}
The right-hand side is increasing in both $b_1$ and $b_2$. Therefore
Eqs.~\eqref{eq:oracle-compression-bound} and
\eqref{eq:oracle-tetra-compression-value} give, for every
Hamming-optimal preprocessing and every target alignment $V$,
\begin{equation}
 \min_j\Psucc_j
 \leq\frac{\Lambda_1+2\Lambda_2}{3}.
 \label{eq:oracle-passive-upper}
\end{equation}

\paragraph{Attainability.}
Take the diagonal consecutive-block representative, for which
$r_1=\Lambda_1$ and $r_2=\Lambda_2$ (Step 2). Choose $V$ so that it maps
the two corresponding eigenvectors onto an orthonormal basis of
$\mathcal S$ whose first element has Bloch vector $\bm u=\bm n_k$ for
one vertex $k$. No population is then lost in the compression,
$b_1=\Lambda_1$ and $b_2=\Lambda_2$, and the tetrahedral value in
Eq.~\eqref{eq:oracle-tetra-compression-value} is reached.
Consequently,
\begin{align}
 \Psucc_{\rm wc}^{{\rm best}\ \mathcal H{\rm +align}}
 &=\frac{\Lambda_1+2\Lambda_2}{3}\nonumber\\
 &=\frac{(1-P)^2(1+P)(1+2P)}{3}.
 \label{eq:oracle-passive-minimax}
\end{align}
This optimization is over the complete Hamming-optimal manifold,
including coherent representatives with entanglement between the
retained and the discarded qubits, and not only over a diagonal or Hamming-symmetric packing construction.

\subsection{Direct minimax optimum and strict gap}

The common support of the four success projectors is $\mathcal S$. On
the global four-qubit space, the useful subspace is $\mathcal
S\otimes\mathcal H_E$, which has dimension eight. The sum of the eight
largest eigenvalues of $\tau_P^{\otimes4}$ is
\begin{align}
 Q_8
 &=q_0+4q_1+3q_2
 \nonumber\\
 &=(1-P)^2(1+2P).
 \label{eq:oracle-Q8}
\end{align}
Choose an orthonormal basis of $\mathcal S\otimes\mathcal H_E$ whose
elements are maximally entangled between the qubit $\mathcal S$ and a
two-dimensional subspace of the four-dimensional discarded register,
and map the eight leading global eigenvectors to it.  Such a basis can be constructed as
follows. Decompose the space of the discarded qubits as two orthogonal qubit
subspaces,
$\mathcal H_E=\mathcal E_0\oplus\mathcal E_1$.  Choosing bases
$\{\ket{0}_S,\ket{1}_S\}$ for $\mathcal S$ and
$\{\ket{r,0}_E,\ket{r,1}_E\}$ for $\mathcal E_r$, the vectors
\begin{align}
 \ket{\Phi_{r,\mu,\nu}}
 =\frac{1}{\sqrt2}\bigl(&\ket{0}_S\ket{r,\nu}_E
 \nonumber\\
 &+(-1)^\mu\ket{1}_S\ket{r,1\oplus\nu}_E\bigr)
 \label{eq:oracle-eight-maxent}
\end{align}
for $r,\mu,\nu\in\{0,1\}$ form eight orthonormal maximally
entangled states.  Each basis vector
has reduced target state
$\Pi_{\mathcal S}/2$. Map the remaining eight global eigenvectors to
$\mathcal S^\perp\otimes\mathcal H_E$. The resulting retained state
satisfies
\begin{equation}
 \Pi_{\mathcal S}\rho_S\Pi_{\mathcal S}
 =\frac{Q_8}{2}\Pi_{\mathcal S},
\end{equation}
and consequently
\begin{equation}
 \Psucc_j=\Tr(A_j\rho_S)=\frac{Q_8}{2}
\end{equation}
for every oracle instance.

This value is optimal. Indeed, Eq.~\eqref{eq:oracle-tight-frame} gives
\begin{equation}
 \frac14\sum_{j=0}^{3}\Psucc_j
 =\frac12\Tr(\Pi_{\mathcal S}\rho_S).
\end{equation}
The global operator $\Pi_{\mathcal S}\otimes\id_E$ has rank eight. By the Ky Fan maximum principle, Lemma~\ref{lem:ky-fan}, its population is bounded by the sum $Q_8$ of the eight largest global eigenvalues. Hence
\begin{equation}
 \min_j\Psucc_j
 \leq\frac14\sum_j\Psucc_j
 \leq\frac{Q_8}{2}.
\end{equation}
The construction saturates both inequalities, and therefore
\begin{equation}
 \Psucc_{\rm wc}^{\rm dir}
 =\frac{Q_8}{2}
 =\frac{(1-P)^2(1+2P)}{2}.
 \label{eq:oracle-direct-minimax}
\end{equation}
Subtracting Eq.~\eqref{eq:oracle-passive-minimax} gives
\begin{align}
 \Delta_{\rm wc}^{(4,2)}(P)
 &=
 \Psucc_{\rm wc}^{\rm dir}
 -\Psucc_{\rm wc}^{{\rm best}\ \mathcal H{\rm +align}}
 \nonumber\\
 &=\frac{\Lambda_1-\Lambda_2}{6}
 \nonumber\\
 &=
 \frac{(1-P)^2(1-4P^2)}{6}
 .
 \label{eq:oracle-strict-minimax-gap}
\end{align}
Thus
\begin{equation}
 \Delta_{\rm wc}^{(4,2)}(P)>0
 \qquad
 (0\leq P<1/2).
\end{equation}
At $P=0.1$, for example,
\begin{equation}
 \Psucc_{\rm wc}^{{\rm best}\ \mathcal H{\rm +align}}=0.3564,
 \qquad
 \Psucc_{\rm wc}^{\rm dir}=0.4860,
\end{equation}
so the gap is $0.1296$.

This example establishes a strict deterministic-minimax advantage over
\emph{every} Hamming-optimal strategy in a fully specified finite
quantum-discrimination problem. The separation persists at $P=0$ and
therefore does not originate from input mixedness. At $P=0$, a pure
four-qubit input can be processed either into a
Hamming-weight-minimizing retained state, whose polarization
necessarily disfavors at least one tetrahedral test, or into a state
entangled between the retained and the discarded qubits, with an
isotropic retained marginal. The latter sacrifices target purity in
order to equalize the four discrimination constraints. Both strategy
classes allow global entanglement between the retained and the
discarded qubits before the same qubits are discarded. The distinction
is therefore not the availability of side entanglement, but the
intermediate Hamming-weight constraint. A Hamming-optimal preparation
must preserve the Hamming-optimal allocation of the global spectrum
among target Hamming-weight sectors, leading to the Ky Fan bounds in
Eqs.~\eqref{eq:oracle-passive-reduced-bounds}
and~\eqref{eq:oracle-compression-bound}. Direct minimax processing is
not subject to this intermediate requirement and can instead allocate
the spectrum so as to isotropize the task-relevant subspace and
equalize the four active constraints. The Boolean phase-oracle
construction thus realizes the tetrahedral minimax geometry in a
two-query quantum-discrimination protocol. It demonstrates, through an
explicit closed-form two-query unitary construction and a strict
analytic separation, that task-directed spectral processing can
outperform every Hamming-optimal preparation when performance is
evaluated by deterministic worst-case success.

\end{document}